\documentclass[aps,prl,reprint,superscriptaddress,floatfix]{revtex4-2}
\usepackage[T1]{fontenc}
\usepackage{amsmath,amssymb,graphicx}
\usepackage{xcolor}
\usepackage{alltt}
\usepackage{amsthm,booktabs,mathrsfs,mathtools}
\usepackage{tikz}\usetikzlibrary{arrows.meta,positioning}  % no array package: revtex4-2 clashes with array v2.6 (TeX Live 2024+)
\usepackage{tcolorbox}
\definecolor{leankw}{RGB}{0,0,0}\definecolor{leanname}{RGB}{0,0,0}
\definecolor{leanhyp}{RGB}{0,0,0}\definecolor{leanid}{RGB}{0,0,0}
\usepackage[hidelinks]{hyperref}
\newcommand{\dd}{\mathrm{d}}
\newcommand{\x}{\mathbf{x}}
\newcommand{\y}{\mathbf{y}}
\newcommand{\z}{\mathbf{z}}
\newcommand{\rr}{\mathbf{r}}
\newcommand{\CLO}{C_{\rm LO}}
\newcommand{\Var}{\operatorname{Var}}
\newcommand{\EM}{End Matter}
\newcommand{\TabRule}{\noalign{\hrule height\arrayrulewidth}}
\newcommand{\TabDoubleRule}{\noalign{\hrule height\arrayrulewidth\vskip\doublerulesep\hrule height\arrayrulewidth}}
\newif\ifarxiv\arxivtrue % submissions/build_bundles.py sets \arxivtrue in the arXiv version, which carries the AI Use Disclosure; for PRL the disclosure goes in the submission form

\begin{document}

\title{The Lieb--Oxford Constant Lies Below the Ion-Sphere Value}

\author{Gunnar K. P\'alsson}
\email[Contact author: ]{gunnar.palsson@physics.uu.se}
\affiliation{Division of Materials Physics, Department of Physics and Astronomy, Uppsala University, Box 516, SE-751 20 Uppsala, Sweden}

\begin{abstract}
The Lieb--Oxford inequality is a bound on how far electron repulsion in any quantum state in three dimensions can fall below the electrostatic energy of the density. The constant $\CLO$ in this bound is at least $1.4442$, from Wigner's electron crystal. For 47 years, upper bounds for general densities exceeded $C_0\simeq1.4508$, the value for an electron centred in a uniform neutralizing sphere. We first prove $\CLO\le C_0$. Such spheres must overlap or vary in size to fill space; including the overlap energy and the density variation, we prove $\CLO<C_0$. The upper bound now lies within $0.5\%$ of the crystal value.
\end{abstract}

\maketitle

In the simplest estimate of the Coulomb repulsion between electrons, the electrons are replaced by their density $\rho(\rr)$, treated as a continuous distribution of charge $-e\rho(\rr)$ with the electrostatic (Hartree) energy $D[\rho]$. The mean repulsion $V_{ee}$ between the electrons themselves can be lower than $D[\rho]$, because $D[\rho]$ contains the repulsion of the charge of each electron with itself and because the positions of the electrons are correlated: electrons repel each other, and two electrons of the same spin are never at the same point (Pauli principle). In a state of $N$ electrons, the density of the other $N-1$ electrons around an electron contains, in total, one electron less than $\rho$. In atoms, molecules and solids, this missing charge lies mainly within a distance of the order of $r_s=[3/(4\pi\rho)]^{1/3}$, the radius of a sphere that contains one electron at a uniform density $\rho$, so the reduction $D[\rho]-V_{ee}$ is of the order of $e^2/(4\pi\varepsilon_0r_s)\propto\rho^{1/3}$ per electron and of $(e^2/4\pi\varepsilon_0)\int\rho^{4/3}\dd^3r$ in total, where $\varepsilon_0$ is the vacuum permittivity.

Lieb proved in 1979 that, for every state of any number of electrons, the reduction is at most a constant times $\int\rho^{4/3}\dd^3r$, and Lieb and Oxford lowered the constant to $1.68$ in 1981~\cite{Lieb1979,LiebOxford1981}. The smallest such constant is the Lieb--Oxford constant $\CLO$. In three dimensions and in atomic units ($e^2/4\pi\varepsilon_0=1$, lengths in Bohr radii),
\begin{equation}
W_{xc}\ \ge\ -\CLO\, I[\rho] ,
\label{eq:LO}
\end{equation}
where $W_{xc}=V_{ee}-D[\rho]$ is the indirect Coulomb energy, $I[\rho]=\int\rho^{4/3}\dd^3r$ and $D[\rho]=\frac12\iint\rho(\rr)\rho(\rr')|\rr-\rr'|^{-1}\dd^3r\,\dd^3r'$. The smallest constant for $N$ electrons grows strictly with $N$, and $\CLO$ is the limit of this constant for infinitely many electrons~\cite{Rosenzweig2026}.

\begin{figure}[!t]
\includegraphics[width=0.95\columnwidth]{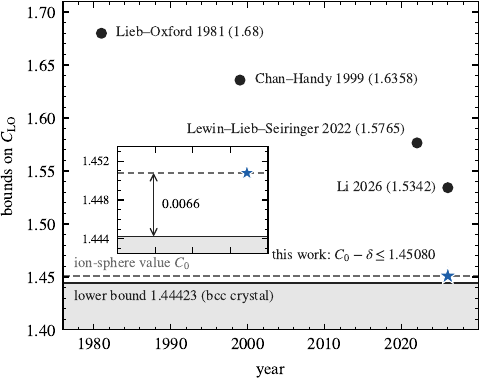}
\caption{Previously reported upper bounds on $\CLO$ (filled circles)~\cite{LiebOxford1981,ChanHandy1999,Lewin2022,Li2026} and Eq.~\eqref{eq:main} (star). The inset is an enlargement of the interval between the crystal lower bound (solid line) and the ion-sphere value $C_0$ (dashed line); the gap $\delta{>}4.83597\times10^{-23}$ below $C_0$ is too small to resolve.}
\label{fig:one}
\end{figure}

In density-functional theory~\cite{Hohenberg1964,Kohn1965}, the exchange--correlation energy $E_{xc}[\rho]$ is the one part of the ground-state energy that is not known exactly. The exchange--correlation energy is the sum of the indirect Coulomb energy of the ground state and a nonnegative correlation part of the kinetic energy~\cite{LevyPerdew1993,Rasanen2009}, so $E_{xc}[\rho]\ge-\CLO I[\rho]$. Nonempirical approximations to $E_{xc}$ are built by imposing exact constraints of this kind~\cite{Perdew2014,PerdewSun2022}.

In this Letter, we prove that $\CLO$ is at most $C_0=\frac{9}{10}(4\pi/3)^{1/3}\simeq1.4508$, the value for an electron at the centre of a neutralizing sphere, and that $\CLO$ lies strictly below $C_0$. Upper bounds for general densities had decreased from $1.68$ in 1981~\cite{LiebOxford1981} to $1.5342$ in 2026~\cite{Lewin2022,Li2026} but remained far above $C_0$ (Fig.~\ref{fig:one}).

\begin{figure}[!t]
\includegraphics[width=\columnwidth]{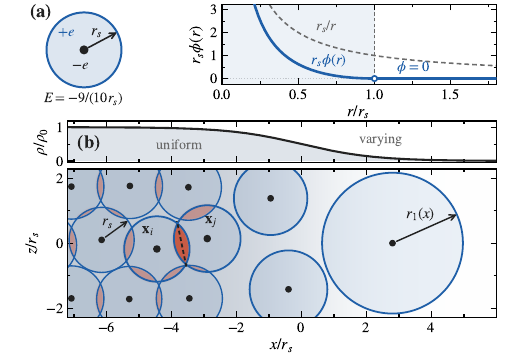}
\caption{(a)~Left: an electron at the centre of its ion sphere of radius $r_s$. Right: the potential $\phi(r)$ of the electron and its ion sphere (solid line) and the bare potential $1/r$ (dashed line). (b)~Top: a density $\rho(x)$, uniform on the left and falling towards vacuum on the right. Bottom: a schematic cross section through the spheres that each enclose nearly one electron on average, drawn about electrons (dots). In the uniform region the spheres have radius $r_s$, overlap (red regions) and leave gaps; the dashed line bisects the overlap of the spheres centred on $\x_i$ and $\x_j$.}
\label{fig:two}
\end{figure}

For a uniform density, we surround each electron with a sphere of radius $r_s$ carrying a uniform positive charge equal and opposite to its own, called its ion sphere. By Newton's shell theorem~\cite{Newton1687} (outside a uniformly charged spherical shell, the potential is that of a point charge at its centre; inside, the potential is constant), the potential of the electron and its ion sphere vanishes outside the sphere [Fig.~\ref{fig:two}(a)]. The energy of an ion sphere is the attraction $-3/(2r_s)$ between the electron and the positive charge plus the self-energy $3/(5r_s)$ of the positive charge~\cite{Jackson1999}, a total of $-9/(10r_s)$. If ion spheres filled space without overlap, the ion spheres would not interact, and $-W_{xc}$ would be $9/(10r_s)$ per electron, $C_0I[\rho]$ in total. Equal spheres, however, cannot be used to fill space without overlap. The body-centred-cubic Wigner crystal (a crystal without ions in which the electrons themselves form a lattice)~\cite{Wigner1934} is the arrangement of lowest known energy; the region nearest to each electron is a truncated octahedron, and $-W_{xc}/I[\rho]$ approaches $1.44423$ in the limit of infinitely many electrons~\cite{Lewin2019,CotarPetrache2019,Lewin2022}. Lieb and Narnhofer proved that electrons in a uniform neutralizing background cannot have a lower energy per electron than $-9/(10r_s)$~\cite{LiebNarnhofer1975}, so for a uniform density the largest ratio $-W_{xc}/I[\rho]$ lies between $1.44423$ and $C_0$, $0.45\%$ higher, and $\CLO\ge1.44423$. By our first result, the ratio is at most $C_0$ for every density, so $\CLO$ lies in an interval of width $0.0066$, about fourteen times narrower than before~\cite{Li2026}.

Ion spheres of equal radii about all electrons must overlap, and spheres of different radii are possible only for a varying density, for which our lower bound on $W_{xc}$ contains a further positive term. We prove that the overlap energy and this density-variation term together are at least a fixed fraction of $I[\rho]$, for any number of electrons. Our proof contains two new elements. First, we consider, about each point of space, the sphere that contains nearly one electron on average [Fig.~\ref{fig:two}(b)]. Where the density varies, these spheres can have different sizes, and spheres of different sizes can be used to fill space almost completely, as in an Apollonian packing~\cite{Borkovec1994}; for a varying density, we obtain a decrease below $C_0I[\rho]$ from the density variation, without using packing. Second, in a uniform bulk, the spheres have equal radii, and some spheres must contain two electrons. If no sphere contained two electrons, the electrons would be at least a sphere diameter apart, and the spheres about the electrons would not overlap. Blichfeldt proved that nonoverlapping equal spheres fill at most $88.4\%$ of space~\cite{Blichfeldt1929}, whereas these spheres, one per electron, have the total volume of the system. Where a sphere contains two electrons, its centre lies inside the ion spheres of both electrons, so the two ion spheres overlap, and our bound on $-W_{xc}$ is lower by part of the field energy in the overlap regions.

\emph{Main result.}---We prove that, for every quantum state of any number $N$ of electrons in three dimensions,
\begin{equation}
D[\rho]\ \le\ V_{ee}+(C_0-\delta)\,I[\rho] ,
\label{eq:main}
\end{equation}
with $\delta>4.83597\times10^{-23}$. Equation~\eqref{eq:main} with $\delta=0$ is our Theorem~1, and Eq.~\eqref{eq:main} with this value of $\delta$ is our Theorem~2. Because $\delta$ does not depend on $N$ or $\rho$, the strict inequality holds also in the limit of infinitely many electrons, $\CLO\le C_0-\delta<C_0$.

Because $V_{ee}$ is the average of the classical Coulomb energy $\sum_{i<j}|\rr_i-\rr_j|^{-1}$ over the joint probability density of the positions (by Born's rule, $|\Psi|^2$ summed over spins), we prove Eq.~\eqref{eq:main} for every probability distribution of $N$ positions, so the bound holds for pure and mixed states of any spin and any kinetic energy, zero-point motion included, for fermions and bosons alike.

\emph{Outline of the proof.}---The derivations are in the Supplemental Material~\cite{SM}, and the precise statements are in the \EM. The formal proofs of both theorems use only Lean's three standard axioms and have been checked with Lean~4~\cite{deMoura2021} and three further proof checkers~\cite{BaileyNanoda,Carneiro2024,BreitnerConLeche} (\EM~D).

To bound $W_{xc}$ from below, we place the electrons in a background of positive charge with density $\rho$. In each configuration, the energy of electrons and background is the repulsion of the electrons, minus their attraction to the background, plus the self-energy $D[\rho]$ of the background. Averaged over the configurations, the repulsion is $V_{ee}$ and the attraction is $2D[\rho]$, so the mean energy is $V_{ee}-2D[\rho]+D[\rho]=W_{xc}$. A lower bound on the energy of every configuration is therefore a lower bound on $W_{xc}$.

Lieb and Oxford, following Onsager~\cite{Onsager1939}, obtained such a lower bound by spreading the charge of each electron uniformly over a sphere centred on the electron. By the shell theorem, a charge spread over a sphere repels a charge outside the sphere as before and a charge inside the sphere less. Spreading the electrons one at a time therefore does not increase their repulsion, and the energy of each configuration is at least a sum of one-electron terms plus the nonnegative field energy of all spread charges together with the background. The mean of the one-electron terms depends on $\rho$ alone, however strongly the positions are correlated. Lieb and Oxford dropped the field energy and, with radii proportional to $\rho^{-1/3}$ at the electron, obtained $1.68$~\cite{LiebOxford1981,Lewin2022}. For a uniform density, the best radius is $r_s$, and each one-electron term is then the ion-sphere energy.

Our proof differs from that of Lieb and Oxford in two ways. First, for a varying density, we subtract from the potential of each electron a screening potential that is at most the potential of the electron, stays finite at the electron and depends on $\rho$ alone. In place of the background of density $\rho$, we use a positive background of density $b$, chosen so that the Coulomb potential of $b$ equals the mean of the summed screening potentials. For any background $b$, the mean energy of the electrons and the background is $W_{xc}+D[\rho-b]$, with $D[\rho-b]\ge0$; for our background, $D[\rho-b]$ depends on $\rho$ alone, and with this screening we obtain a bound $C_0I[\rho]$ on the reduction for every density (Theorem~1). Second, we keep the overlap energy, the part of the dropped field energy where the potentials of two screened electrons overlap, and combine the overlap energy with part of the decrease below $C_0$ found for Theorem~1 (Theorem~2).

\emph{Spheres adapted to a varying density.}---We construct the screening potential $w_{\x}(\y)$ of an electron at $\x$. We write potentials per unit of $-e$, so that the electron has the potential $1/d$ at a point $\y$, with $d=|\x-\y|$. For a uniform density, $w_{\x}(\y)$ is the potential of the charge of the electron spread uniformly over its ion sphere, $(3s^{1/3}-s)/(2d)$ inside the sphere and $1/d$ outside~\cite{Jackson1999}, where $s=(d/r_s)^3$ is the mean number of electrons within distance $d$ of the electron. The residual potential $1/d-w_{\x}(\y)$, the potential of the electron together with its ion sphere, has the singularity $1/d$ of the electron and vanishes outside the ion sphere [Fig.~\ref{fig:two}(a)].

For a uniform density, the sphere of radius $d$ about $\y$ encloses the same charge $s$ as the sphere of radius $d$ about the electron. For a varying density, we take the charge of the sphere that is centred on $\y$, which we call the observation point, and reaches the electron. With the enclosed charge $Q(\y,t)=\int_{|\rr-\y|<t}\rho(\rr)\,\dd^3r$, the mean number of electrons inside the sphere of radius $t$ about $\y$, we replace $s$ by $Q=Q(\y,d)$ and obtain
\begin{equation}
w_{\x}(\y)=\frac{3Q^{1/3}-Q}{2d}\ \ (Q<1),\qquad w_{\x}(\y)=\frac1d\ \ (Q\ge1).
\label{eq:w}
\end{equation}
The residual potential of electron $i$ at $\x_i$, $\phi_i(\y)=|\y-\x_i|^{-1}-w_{\x_i}(\y)$, is nonnegative because the factor $(3Q^{1/3}-Q)/2$ increases from $0$ at $Q=0$ to $1$ at $Q=1$. By Eq.~\eqref{eq:w}, the residual potential vanishes wherever $Q\ge1$.

We centre the sphere on $\y$ because averages over the positions of the electrons then depend on $\rho$ only through $Q(\y,t)$. At fixed $\y$, $w_{\rr}(\y)$ depends on the electron position $\rr$ only through $t=|\rr-\y|$ and $Q(\y,t)$, so all points of the thin shell between radii $t$ and $t+\dd t$ about $\y$ have the same screening potential at $\y$, however unevenly $\rho$ is spread over the shell. The mean screening potential at $\y$ is therefore a sum over shells, each of mean charge $\partial_tQ\,\dd t$~\cite[Sec.~S1.1]{SM}.

\emph{An exact energy identity.}---We now write the energy of each configuration exactly as a sum of three parts: one-electron terms, each the energy of one electron screened independently of the others; the overlap energy, nonzero only where the screening regions of two electrons overlap; and a remaining field energy, which includes the field in the gaps between the screening regions. For a uniform density, the one-electron terms have the ion-sphere value, and the overlap energy and the remaining field energy are the energies of the frustration discussed in the Outlook. Let $E(X)$ be the energy of the electrons and the background $b$ in a configuration $X=(\x_1,\ldots,\x_N)$, defined as above for the background $\rho$; the mean of $E(X)$ is $W_{xc}+D[\rho-b]$. Let $V$ be the potential of the electrons and the background. The field energy $(8\pi)^{-1}\int|\nabla V|^2\,\dd^3y$ is $E(X)$ plus the infinite self-energies of the point charges.

To separate the infinite self-energies, we subtract from $V$ a potential with the singularity $1/|\y-\x_i|$ at every electron. The sum $\sum_i\phi_i$ has these singularities, but in an overlap region the field energy of the sum contains products of the fields of two electrons. These products can be negative, and their mean depends on the probability of finding two electrons at given positions, not on $\rho$ alone. We avoid these products by keeping at each point $\y$ only the largest residual potential, $p(\y)=\max_i\phi_i(\y)$, and call the region where $\phi_i$ is the largest the cell $A_i$ of electron $i$. For a uniform density, $\phi_i$ decreases with distance from $\x_i$, so where two cells meet in an overlap region, the cell boundary lies on the perpendicular bisector of the two electron positions [Fig.~\ref{fig:two}(b)].

Because $p$ equals one residual potential at each point, the field energy of $p$ and the interactions of $p$ with the electrons and the background are sums of terms, each containing the residual potential of one electron in the cell of that electron. We write each integral over a cell $A_i$ as the integral over all space minus the integral over the cells of the other electrons. The integrals over all space add up, for each electron, to a one-electron energy $E_1(\x_i)$ that depends on the position of that electron alone~\cite[Lemma~S3]{SM}. The integrals over the cells of the other electrons form the overlap energy,
\begin{equation}
L(X)=\sum_i\int_{\y\notin A_i}\Big[b\,\phi_i+\frac{|\nabla\phi_i|^2}{8\pi}\Big]\dd^3y\ \ge\ 0 ,
\label{eq:L}
\end{equation}
the interaction of each residual potential with the background plus its field energy. For distinct positions, the remaining field energy $R(X)$, the field energy of $V-p$, is nonnegative and finite, because $p$ has the same singularity as $V$ at every electron. The infinite self-energies cancel~\cite[Lemma~S3]{SM}, and in every such configuration
\begin{equation}
E(X)=\sum_iE_1(\x_i)+L(X)+R(X).
\label{eq:config}
\end{equation}

The mean of $\sum_iE_1(\x_i)$ is $\int\rho E_1\,\dd^3r$. Averaging Eq.~\eqref{eq:config} over the configurations, we obtain, for a smooth, strictly positive, rapidly decreasing density and finite $V_{ee}$~\cite[Lemma~S3]{SM},
\begin{equation}
D[\rho]-V_{ee}=U[\rho]-\langle L\rangle-\langle R\rangle ,
\label{eq:split}
\end{equation}
with $U[\rho]=D[\rho-b]-\int\rho E_1\,\dd^3r$. In a uniform bulk, $b=\rho$ and $E_1=-9/(10r_s)$, so $U[\rho]$ per electron is the ion-sphere value $9/(10r_s)=C_0\rho^{1/3}$.

\emph{Reaching the ion-sphere value (Theorem~1).}---Because $\langle L\rangle$ and $\langle R\rangle$ are nonnegative, $D[\rho]-V_{ee}\le U[\rho]$ by Eq.~\eqref{eq:split}, so Theorem~1 follows once we show $U[\rho]\le C_0I[\rho]$ for smooth, strictly positive, rapidly decreasing densities; the extension to all densities and states is in~\cite[Sec.~S2.8]{SM}. For a varying density, we prove~\cite[Sec.~S1.1]{SM}
\begin{equation}
U[\rho]\ \le\ C_0I[\rho]\;-\;\mathcal A[\rho]\;+\;\mathcal S[\rho] ,
\label{eq:compete}
\end{equation}
where $\mathcal A$ and $\mathcal S$ are nonnegative and vanish in a uniform bulk. The factor $(3Q^{1/3}-Q)/2$ in Eq.~\eqref{eq:w} is a weighted average over charge levels $u$ between $0$ and $1$: at level $u$, the electron is screened at $\y$ if the electron lies outside the sphere about $\y$ that encloses the mean charge $u$, of radius $r_u(\y)$. The decrease $\mathcal A$ comes from averaging: the charge enclosed by a sphere is the volume of the sphere times the mean density inside the sphere, and because the ion-sphere energy per unit volume, $C_0\rho^{4/3}$, grows faster than linearly in $\rho$, an energy computed from the mean densities of the spheres lies below the energy computed from the local density. The increase $\mathcal S$ comes from the differences between the levels: for a varying density, the field at level $u$, the gradient of the potential at $\y$ of the charge inside the sphere of radius $r_u(\y)$, differs from one level to another, and $\mathcal S$ is proportional to the variance of these fields over the levels, integrated over all observation points.

To prove Theorem~1, we show that the increase $\mathcal S$ is at most $199/200$ of the decrease $\mathcal A$, using two facts about $Q(\y,t)$. First, moving the centre of a sphere by a small distance changes the enclosed charge by at most the charge added by enlarging the radius by the same distance, because the moved sphere lies inside the enlarged sphere and $\rho\ge0$; hence $|\nabla_{\y}Q|\le\partial_tQ$~\cite[Sec.~S1.1]{SM}. Second, the mean of $\rho$ over the spherical surface of radius $t$ about $\y$, multiplied by $t$, satisfies the wave equation in $\y$ with $t$ in the role of time (Kirchhoff's formula~\cite{Evans2010}). From these two facts we obtain a balance equation for $Q$ with a nonnegative source, and integrating the balance equation over the spheres that enclose charge up to $u$, we bound the contribution of level $u$ to the averaged self-energy of the screening potentials by a function $B(u)$, an integral of a convex function of $Q$~\cite[Lemma~S2]{SM}. By Jensen's inequality (a convex function of an average is at most the average of the function), $B(u)\le u^{2/3}I[\rho]$, the value in a uniform bulk, and the weighted integral of the difference over $u$ is $\mathcal A$. Both $\mathcal A$ (from below) and $\mathcal S$ (from above) can be bounded by integrals of the curvature of $B(u)^{3/2}$ as a function of $u$, which vanishes in a uniform bulk, and comparing the two bounds we obtain $\mathcal S\le\frac{199}{200}\mathcal A$~\cite[Lemmas~S4--S7, Prop.~S8]{SM}.

With this inequality in Eq.~\eqref{eq:compete}, we obtain $U[\rho]\le C_0I[\rho]-\mathcal A[\rho]/200$, and Theorem~1 follows.

\emph{Going below the ion-sphere value (Theorem~2).}---To prove Theorem~2, we show that the part $\mathcal A/200$ left over in Theorem~1 and the overlap energy $\langle L\rangle$ add up to at least $\delta I[\rho]$ for every smooth positive density. Neither term suffices alone: in a uniform bulk $\mathcal A=0$, and for a single electron $L=0$. We use the overlap energy where the screening radii vary little and the averaging decrease where they vary more.

We first bound $\langle L\rangle$ by counting electrons in spheres. Fix a charge $u$ just below one, and let $K(\y)$ be the number of electrons inside the sphere of radius $r_u(\y)$ about $\y$; the mean of $K(\y)$ is the enclosed mean charge $u$ at every point and in every state. Where $K(\y)\ge2$, at most one of these electrons has its cell at $\y$, and the field energy at $\y$ of each of the others is part of $L$ [Eq.~\eqref{eq:L}]. Because the sphere about $\y$ that reaches such an electron encloses less than $u$, and the enclosed charge $Q$ cannot decrease as $\y$ moves away from the electron ($|\nabla_{\y}Q|\le\partial_tQ$), the residual potential of the electron falls off at least as fast as $g(u)/d$, and the magnitude of the field of this residual potential at $\y$ is at least $g(u)/r_u(\y)^2$, where $g(u)=1-\frac12(3u^{1/3}-u)$ is the unscreened fraction of the bare potential at $Q=u$. Hence $\langle L\rangle$ is at least the integral over $\y$ of $g(u)^2/[8\pi r_u(\y)^4]$ times the mean excess occupation $\langle(K-1)_+\rangle$, where $(K-1)_+=\max(K-1,0)$ is the number of electrons beyond the first~\cite[Lemma~S10]{SM}; because $r_u^{-4}\propto\rho^{4/3}$ for a uniform density, this bound is of the order of $I[\rho]$ if the mean excess occupation is not small.

Where $r_u$ varies little over a few radii, we make the packing argument of the introduction quantitative with a weight introduced by Blichfeldt~\cite{Blichfeldt1929}. The weight is at most one at every point if the electrons are at least a sphere diameter apart, whereas its mean depends on $\rho$ alone and, for a uniform density, exceeds one when $u$ is above Blichfeldt's fraction $5/(4\sqrt2)\simeq0.884$. For $u$ in a window just below one, we therefore bound the integral of $r_u^{-4}$ over all space by a combination of $\langle L\rangle$ and the integral of $r_u^{-4}$ over the region where $r_u$ varies more~\cite[Lemmas~S11, S12, S14]{SM}.

In that region, part of $\mathcal A/200$ is at least a weighted integral over $u$ of $\int|\nabla(1/r_u)|^2\,\dd^3y$~\cite[Sec.~S2.1]{SM}. Integrating $\nabla(1/r_u)$ along paths between nearby spheres of different radii, we bound the integral of $r_u^{-4}$ over the region by a multiple of $\int|\nabla(1/r_u)|^2\,\dd^3y$~\cite[Lemma~S13]{SM}. If $\mathcal A$ is not very small compared with $I[\rho]$, $\mathcal A/200$ alone exceeds $\delta I[\rho]$. Otherwise $\rho$ varies little across the spheres on average, the integral of $r_u^{-4}$ over all space is at least a fixed multiple of $I[\rho]$, and integrating over the window we obtain $\mathcal A/200+\langle L\rangle\ge\delta I[\rho]$~\cite[Prop.~S15]{SM}, and Theorem~2 follows. The coefficient $\delta$ is small because the window integral of the packing margin is about $1.3\times10^{-8}$ and the constant of the radial-averaging bound is $3.125\times10^{11}$~\cite[Lemma~S13 and Prop.~S15]{SM}.

\emph{Outlook.}---At fixed uniform density, the ion sphere is the optimal screening of a single electron, considered independently of the others, by a uniformly charged sphere, and its energy $-9/(10r_s)$ is a lower bound on the energy per electron in a uniform neutralizing background~\cite{LiebNarnhofer1975}. These independent optima cannot be realized about all electrons at once, because equal spheres cannot be used to fill space without overlap; such an arrangement is called geometrically frustrated~\cite{SadocMosseri1999}. Icosahedral order in simple liquids is frustrated in the same sense: it is the locally preferred order of the atoms, but it cannot extend throughout three-dimensional space without distortion or defects~\cite{Frank1952}, whereas in a curved three-dimensional space, the surface of a four-dimensional sphere, the frustration is removed and icosahedral order extends throughout the space~\cite{Turci2017}. For a uniform density, the energy of the frustration in Eq.~\eqref{eq:config} is $L+R$, and $L$ and $R$ would both vanish if ion spheres filled space without overlap.

Among known arrangements, the periodic body-centred-cubic crystal comes closest to the independent optimum: its energy per electron~\cite{Kozhberov2020} exceeds the ion-sphere energy by $4.071\times10^{-3}/r_s$, only $0.45\%$. In this crystal, the ion spheres overlap across the eight hexagonal faces of each Wigner--Seitz cell; the overlap energy $L$ is $16\%$ of the excess, and the remaining field energy $R$, which includes the gaps, is $84\%$~\cite[Sec.~S2.9]{SM}. For large finite pieces of this crystal~\cite[Sec.~S2.9]{SM}, a bound obtained from our screening construction by dropping $\langle R\rangle$ therefore cannot be lower than $1.4497$, and lower bounds on $\langle R\rangle$ are needed to approach the crystal value.

In density-functional theory, the Lieb--Oxford bound is usually written as a multiple of the local-density exchange energy~\cite{Dirac1930,Rasanen2009,Odashima2007,Fauser2025}. By Eq.~\eqref{eq:main}, for every density the magnitude of the exchange--correlation energy is less than $1.9644$ times the magnitude of the spin-unpolarized local-density exchange energy, and the optimal factor is at least $1.9554$, the Wigner-crystal value. The PBE and SCAN functionals were constructed with upper bounds $16\%$ and $13\%$ above the Wigner-crystal value~\cite{Perdew1996,Sun2015,ChanHandy1999}; the upper bound now lies within $0.5\%$ of that value, and the next nonempirical functionals can be constructed with a bound that is nearly optimal. The exact exchange--correlation functional lies in the set of functionals that satisfy every exact constraint, and this set becomes smaller with each constraint that is proved. We expect that our approach can be adapted to further constraints: in two dimensions~\cite{LiebSolovejYngvason1995,Rasanen2009} and for the exchange energy of a spin-unrestricted Slater determinant, for which the optimal universal constant multiplying $I[\rho]$ lies between $1.09$ and $1.21$~\cite{LiebOxford1981,Lewin2022,Li2026}.

\begin{acknowledgments}
\emph{Acknowledgments.}---The author thanks Vassilios Kapaklis and Erik Karlsson for their careful reading of the manuscript and their suggestions on its presentation, and Benny Avelin for verifying the Lean formalization. The author acknowledges the important contribution of Task~51, Hydrogen Materials for Energy, of the International Energy Agency (IEA) Hydrogen Technology Collaboration Programme (TCP), and funding from the Swedish Energy Agency (Energimyndigheten), project P2026-02086. The author acknowledges access to AI systems through the OpenAI ChatGPT for Academic Researchers program, the Google Gemini Academic Program and the Anthropic Claude Team plan for scientists.
\end{acknowledgments}

\emph{Conflicts of Interest.}---The author declares no conflicts of interest.

\ifarxiv
\emph{AI Use Disclosure.}---This work was done through human--AI collaboration. The author chose the problem and the standards of evidence, directed each stage of the work, revised the exposition for clarity and pedagogy, developed the physical implications of the results, and checked the equations, figures, text and references. AI systems were used to develop the proofs of Theorems~1 and~2, to write the Lean~4 formalizations and the exact-arithmetic certificates, and to write the Python code that generates Figs.~1 and~2 of the Letter and Fig.~S1 of the Supplemental Material. Because the statements in the text must match the proofs exactly, AI systems were also used to write the first draft of the text. The systems were OpenAI GPT-6.2 (configurations Sol and Astra, through Codex), Google Gemini~4 (configurations Neon and Carbon, through Antigravity) and Anthropic Claude Opus~5.5 (through Claude Code). The correctness of the theorems does not depend on trust in these systems: the formal development of both theorems has been checked with four independent Lean proof checkers, the formal statements of the proved theorems have been matched with two comparison tools to statements written separately over the standard Mathlib library, and every numerical constant in the proofs has been verified in exact rational arithmetic. The author takes full responsibility for this Letter, and no AI system is an author.
\fi

\bibliographystyle{apsrev4-2-sm}
\bibliography{references}

\onecolumngrid
\clearpage
\twocolumngrid
\section*{End Matter}
\appendix
\begingroup\sloppy

\begin{figure*}[t]

\begin{tcolorbox}[colback=black!2,colframe=black!45,boxrule=0.4pt,arc=2pt,left=4pt,right=4pt,top=0pt,bottom=0pt,boxsep=2pt,before skip=0pt,after skip=0pt,before upper={\setlength{\topsep}{0pt}\setlength{\partopsep}{0pt}}]
\begin{alltt}\footnotesize
\textcolor{leankw}{theorem} \textcolor{leanname}{liebOxford_wavefunction_unconditional_stock_mathlib_T2O}
    \{n : \(\mathbb{N}\)\} \{\(\sigma\) : \textcolor{leankw}{Type*}\} [\textcolor{leanid}{Fintype} \(\sigma\)]
    (\(\Psi\) : (\textcolor{leanid}{Fin} (n + 1) \(\to\) \textcolor{leanid}{EuclideanSpace} \(\mathbb{R}\) (\textcolor{leanid}{Fin} 3)) \(\to\) (\textcolor{leanid}{Fin} (n + 1) \(\to\) \(\sigma\)) \(\to\) \(\mathbb{C}\))
    (\textcolor{leanhyp}{h_meas} : \(\forall\) s : \textcolor{leanid}{Fin} (n + 1) \(\to\) \(\sigma\), \textcolor{leanid}{AEStronglyMeasurable} (\textcolor{leankw}{fun} X => \(\Psi\) X s) \textcolor{leanid}{volume})
    (\textcolor{leanhyp}{h_L2} : \(\forall\) s : \textcolor{leanid}{Fin} (n + 1) \(\to\) \(\sigma\), \textcolor{leanid}{Integrable} (\textcolor{leankw}{fun} X => \(\|\)\(\Psi\) X s\(\|\) ^ 2) \textcolor{leanid}{volume})
    (\textcolor{leanhyp}{h_norm} : (\(\int\) X : \textcolor{leanid}{Fin} (n + 1) \(\to\) \textcolor{leanid}{EuclideanSpace} \(\mathbb{R}\) (\textcolor{leanid}{Fin} 3),
        \(\sum\) s : \textcolor{leanid}{Fin} (n + 1) \(\to\) \(\sigma\), \(\|\)\(\Psi\) X s\(\|\) ^ 2) = 1) :
    \textcolor{leankw}{let} \(\rho\) : \textcolor{leanid}{EuclideanSpace} \(\mathbb{R}\) (\textcolor{leanid}{Fin} 3) \(\to\) \(\mathbb{R}\) := \textcolor{leankw}{fun} x =>
      \(\sum\) i : \textcolor{leanid}{Fin} (n + 1), \(\int\) Y : \textcolor{leanid}{Fin} n \(\to\) \textcolor{leanid}{EuclideanSpace} \(\mathbb{R}\) (\textcolor{leanid}{Fin} 3),
        \(\sum\) s : \textcolor{leanid}{Fin} (n + 1) \(\to\) \(\sigma\), \(\|\)\(\Psi\) (i.\textcolor{leanid}{insertNth} x Y) s\(\|\) ^ 2
    (1 / 2 : \textcolor{leanid}{ENNReal}) * (\(\int\sp{-}\) p : \textcolor{leanid}{EuclideanSpace} \(\mathbb{R}\) (\textcolor{leanid}{Fin} 3) \(\times\) \textcolor{leanid}{EuclideanSpace} \(\mathbb{R}\) (\textcolor{leanid}{Fin} 3),
        \textcolor{leanid}{ENNReal.ofReal} (\(\rho\) p.1) * \textcolor{leanid}{ENNReal.ofReal} (\(\rho\) p.2) * (\textcolor{leanid}{edist} p.1 p.2)\(\sp{-1}\)
        \(\partial\)(\textcolor{leanid}{volume.prod} \textcolor{leanid}{volume})) \(\le\)
      (\(\int\sp{-}\) X : \textcolor{leanid}{Fin} (n + 1) \(\to\) \textcolor{leanid}{EuclideanSpace} \(\mathbb{R}\) (\textcolor{leanid}{Fin} 3),
        \textcolor{leanid}{ENNReal.ofReal} (\(\sum\) s : \textcolor{leanid}{Fin} (n + 1) \(\to\) \(\sigma\), \(\|\)\(\Psi\) X s\(\|\) ^ 2) *
          \(\sum\) i : \textcolor{leanid}{Fin} (n + 1), \(\sum\) j \(\in\) \textcolor{leanid}{Finset.Ioi} i, (\textcolor{leanid}{edist} (X i) (X j))\(\sp{-1}\)) +
        \textcolor{leanid}{ENNReal.ofReal} (9 / (10 * ((3 / (4 * \textcolor{leanid}{Real.pi})) ^ (1 / 3 : \(\mathbb{R}\)))) - 4835975862049408 / 10 ^ 38) *
          \(\int\sp{-}\) x : \textcolor{leanid}{EuclideanSpace} \(\mathbb{R}\) (\textcolor{leanid}{Fin} 3), \textcolor{leanid}{ENNReal.ofReal} (\(\rho\) x ^ (4 / 3 : \(\mathbb{R}\)))
\end{alltt}
\end{tcolorbox}
\caption{Formal statement of Theorem~2, with the decrement $\delta$ replaced by the smaller rational number $\delta_{\rm F}$ (part~A), for normalized wave functions of $N=n+1$ electrons with a finite set $\sigma$ of spin values, over the standard Mathlib library (file \texttt{Challenge\_T2O.lean}, part~B). The audit module \texttt{VerificationAudit\_T2O.lean} contains a declaration of the same name with its proof, and the statement of that declaration has been matched with the one shown by the two comparison tools (part~D).}
\label{fig:lean}
\end{figure*}

\begin{table*}[t]

\caption{Map of the proof (part~C). In the Letter column, ``Theorem~1'' and ``Theorem~2'' denote the paragraphs on the proofs of these theorems. Lean names are relative to \texttt{LiebOxford.Blueprint} unless they begin with \texttt{LiebOxford.}}
\label{tab:map}
\footnotesize
\setlength{\tabcolsep}{3pt}
\begin{tabular}{@{}p{4.3cm}p{1.9cm}p{2.9cm}p{8.0cm}@{}}
\TabDoubleRule
\raggedright Step& \raggedright Letter& \raggedright Supplemental Material& \raggedright Lean declarations\tabularnewline
\TabRule
\raggedright Configuration identity for distinct positions, and its average& \raggedright Eqs.~\eqref{eq:config}, \eqref{eq:split}& \raggedright Lemma~S3& \raggedright \texttt{T2.B.l5Config\_of}, \texttt{T2.B.overlap\_of}\tabularnewline
\raggedright Radii $r_u$: existence, $|\nabla r_u|<1$, decay& \raggedright Theorem~1& \raggedright Lemma~S1& \raggedright \texttt{C0.X.l3}, \texttt{C0.X.l4}, \texttt{C0.Y.l11a\_of}\tabularnewline
\raggedright Slab identities; stopped Poisson identity; $H\le B$; Jensen's bound& \raggedright Theorem~1& \raggedright Lemma~S2(i)--(iii)& \raggedright two private lemmas in \texttt{LO\_C0\_Y\_WaveSlab.lean}, \texttt{C0.X.l5}, \texttt{C0.X.l6}, \texttt{C0.l7}, \texttt{C0.l9}, \texttt{C0.l10}\tabularnewline
\raggedright Bound on the trial energy& \raggedright Eq.~\eqref{eq:compete}& \raggedright Sec.~S1.1, Lemma~S2(iv)& \raggedright \texttt{C0.Z.angular\_charge}, \texttt{C0.Z.l14Bulk\_of}, \texttt{T2.A.trial}\tabularnewline
\raggedright Derivatives of $B$; concavity of $B^{3/2}$& \raggedright Theorem~1& \raggedright Lemmas~S4, S5& \raggedright \texttt{C0.l7}, \texttt{C0.l9}, \texttt{C0.Y.l11\_of}, \texttt{C0.Y.l11a\_of}, \texttt{C0.Y.l11b\_of}, \texttt{C0.l12}, \texttt{C0.l11c}\tabularnewline
\raggedright $\mathcal S\le\frac{199}{200}\mathcal A$; Theorem~1 for smooth densities& \raggedright Eq.~\eqref{eq:compete}& \raggedright Lemmas~S6, S7, Prop.~S8& \raggedright \texttt{C0.Z.l16\_of}, \texttt{C0.l17}, \texttt{C0.Z.coordinateCert}, \texttt{T2.A.l2Certificate}, \texttt{T2.A.reserves}, \texttt{LiebOxford.smooth\_C0\_raw} (private)\tabularnewline
\raggedright Split of $\mathcal A/200$; bound with $\langle L\rangle$& \raggedright Theorem~2& \raggedright Sec.~S2.1& \raggedright \texttt{T2O.oTwoSidedCost\_le}, \texttt{T2O.oLaw\_bound}\tabularnewline
\raggedright Global averaging test on the charge window& \raggedright Theorem~2& \raggedright Lemma~S9& \raggedright \texttt{T2O.LO.globalTest}\tabularnewline
\raggedright Occupancy bound on $L$& \raggedright Eq.~\eqref{eq:L}, Theorem~2& \raggedright Lemma~S10& \raggedright \texttt{T2O.LO.occupancy}\tabularnewline
\raggedright Blichfeldt's weight; packing bound& \raggedright Theorem~2& \raggedright Lemmas~S11, S12& \raggedright \texttt{T2O.GEO.packing}, \texttt{T2O.GEO.weight}\tabularnewline
\raggedright Radial averaging& \raggedright Theorem~2& \raggedright Lemma~S13& \raggedright \texttt{T2O.GEO.variation}\tabularnewline
\raggedright Per-charge inequality; Theorem~2 for smooth densities& \raggedright Eq.~\eqref{eq:main}& \raggedright Lemma~S14, Prop.~S15& \raggedright \texttt{T2O.LO.perCharge\_of}, \texttt{T2O.perCharge}, \texttt{T2O.LO.gain\_of}, \texttt{T2O.gain}, \texttt{T2.A.c\_lt\_cplus}, \texttt{T2O.smooth\_T2O\_raw\_of}, \texttt{T2O.oDelta\_lt}, \texttt{T2O.smooth\_T2O\_of}\tabularnewline
\raggedright Closure to general states, with finite or infinite energies& \raggedright Eq.~\eqref{eq:main}& \raggedright Lemma~S16, Theorem~S17& \raggedright \texttt{T2.A.l0a}--\texttt{l0d}, \texttt{T2.A.closure}, \texttt{LiebOxford.liebOxford\_C0}, \texttt{LiebOxford.liebOxford\_T2O}, and the exports in the two audit modules\tabularnewline
\TabDoubleRule
\end{tabular}
\end{table*}

\emph{A. Statements.}---Let $N\ge1$ be an integer, and let $P$ be a Borel probability measure on $(\mathbb R^3)^N$, the joint distribution of the electron positions $X=(\rr_1,\dots,\rr_N)$. The total one-particle marginal of $P$ is the measure $\mu=\sum_iP\circ\pi_i^{-1}$ of mass $N$, where $\pi_i(X)=\rr_i$; if $\mu$ has a density $\rho$, we write $\mu=\rho\,\dd^3r$. In atomic units, we define in $[0,\infty]$
\begin{equation}
\begin{gathered}
V_{ee}[P]=\int\sum_{i<j}|\rr_i-\rr_j|^{-1}\,\dd P(X),\\
D[\mu]=\frac12\iint\frac{\dd\mu(\rr)\,\dd\mu(\rr')}{|\rr-\rr'|},\\
I[\mu]=\int\rho^{4/3}\,\dd^3r\ \ \text{if}\ \mu=\rho\,\dd^3r,\\
I[\mu]=+\infty\ \ \text{otherwise},
\end{gathered}
\label{eq:defs}
\end{equation}
with the Coulomb kernel set to $+\infty$ at coincident positions in both $V_{ee}$ and $D$. For a pure or mixed state of $N$ electrons of any spin, with or without exchange symmetry, $P$ is the distribution of the positions ($|\Psi|^2$ summed over spins for a pure state), $V_{ee}[P]$ is the mean repulsion, and $\mu=\rho\,\dd^3r$ with the electron density $\rho$.

\emph{Theorem 1.} For every $N\ge1$ and every probability measure $P$ on $(\mathbb R^3)^N$, $D[\mu]\le V_{ee}[P]+C_0\,I[\mu]$, with $C_0=\frac9{10}(4\pi/3)^{1/3}$.

\emph{Theorem 2.} For every $N\ge1$ and every probability measure $P$ on $(\mathbb R^3)^N$, $D[\mu]\le V_{ee}[P]+(C_0-\delta)\,I[\mu]$, with $\delta=3\times10^{-23}(4\pi/3)^{1/3}=4.835975862049408922\ldots\times10^{-23}$.

Both inequalities are written as sums in $[0,\infty]$, so they hold also when $V_{ee}[P]$ or $I[\mu]$ is infinite. Because neither constant depends on $N$, $\CLO\le C_0-\delta<C_0$. In the formal statements (part~B), the decrement is the rational number $\delta_{\rm F}=4835975862049408\times10^{-38}$, and $\delta_{\rm F}<\delta$. The formal statements cover normalized wave functions of $N\ge1$ electrons with a finite set of spin values, and the distributions $P$ of $N\ge0$ positions for which $\mu$ has an integrable density. The step from a mixed state to its distribution of positions, and the case of a marginal with a singular part, are in the written proof~\cite[Sec.~S2.8]{SM}.

\emph{B. Formal statement.}---In Fig.~\ref{fig:lean} we reproduce the formal statement of Theorem~2 for wave functions, written over the standard Mathlib library in the file \texttt{Challenge\_T2O.lean} of the verification archive~\cite[Sec.~S4]{SM}. In mathematical notation: let $n\in\mathbb N$ and $N=n+1$, let $\sigma$ be a finite set of spin values, and let $\Psi(X,s)\in\mathbb C$, with $X\in(\mathbb R^3)^N$ and $s\in\sigma^N$, be almost everywhere strongly measurable in $X$ for each $s$, with $\int|\Psi(X,s)|^2\,\dd X<\infty$ for each $s$ and $\int\sum_s|\Psi(X,s)|^2\,\dd X=1$. With
\begin{equation}
\rho(\x)=\sum_{i=1}^N\int\sum_s\big|\Psi(X,s)\big|^2_{\rr_i=\x}\prod_{j\ne i}\dd^3r_j ,
\end{equation}
we have, in $[0,\infty]$,
\begin{equation}
\begin{split}
&\frac12\iint\frac{\rho(\x)\rho(\y)}{|\x-\y|}\,\dd^3x\,\dd^3y\\
&\quad\le\int\sum_s|\Psi(X,s)|^2\sum_{i<j}|\rr_i-\rr_j|^{-1}\,\dd X\\
&\qquad+\Big(\frac{9}{10c}-\delta_{\rm F}\Big)\int\rho^{4/3}\,\dd^3x ,
\end{split}
\end{equation}
with $c=(3/4\pi)^{1/3}$. In the Lean text, \texttt{EuclideanSpace}~$\mathbb R$~\texttt{(Fin 3)} is $\mathbb R^3$ with the Euclidean norm, \texttt{volume} is Lebesgue measure (a product measure for several positions), \texttt{i.insertNth x Y} inserts $\x$ as the $i$th position into $Y\in(\mathbb R^3)^n$, and \texttt{Finset.Ioi i} is the set of indices $j>i$. The integral $\int^-$ (\texttt{lintegral}) is taken of functions with values in $[0,\infty]$ (\texttt{ENNReal}), so that every term is defined and no finiteness hypothesis on the energy terms is needed; \texttt{edist} is the distance with values in $[0,\infty]$, so that the pair kernel is $+\infty$ at coincident positions. The integrals that define $\rho$ and the normalization are real (Bochner) integrals; in Mathlib, the real integral of a nonintegrable function is defined to be $0$. By Fubini's theorem, the integrand in $\rho(\x)$ is integrable for almost every $\x$, so $\rho$ is a density of the total one-particle marginal. The map \texttt{ENNReal.ofReal} takes a real number $a$ to $\max(a,0)$, and in $[0,\infty]$ we have $0\cdot\infty=0$. The function $\Psi$ need not be antisymmetric. The formal statement of Theorem~1 is the same with \texttt{- 4835975862049408 / 10 \^{} 38} removed (\texttt{Challenge\_C0.lean}); the other formal forms are listed in~\cite[Sec.~S4]{SM}.

\emph{C. Map of the proof.}---In Table~\ref{tab:map} we list, for each principal step of the proof, the equation or paragraph of the Letter, the lemma of~\cite{SM} in which we prove the step, and the Lean declarations in which the step is formalized; the modules and the differences from the written statements are in~\cite[Table~S2, Sec.~S3]{SM}.

\emph{D. Verification record.}---Theorem~1, and Theorem~2 with the decrement $\delta_{\rm F}$, have been proved in Lean~v4.36.0 (commit \texttt{611c117}) with Mathlib~v4.36.0~\cite{deMoura2021}. The verification archive contains $77$ Lean modules ($37{,}132$ lines): $73$ proof modules, two audit modules and the two statement files described below. The $14$ proved theorems depend only on the standard axioms \texttt{propext}, \texttt{Quot.sound} and \texttt{Classical.choice}, and we have checked the proofs with four independent proof checkers: Lean's kernel (\texttt{leanchecker -{}-fresh}), \texttt{nanoda}~0.4.32~\cite{BaileyNanoda}, \texttt{lean4lean}~\cite{Carneiro2024} and \texttt{con-leche}~\cite{BreitnerConLeche}. To check the translation of the statements into Lean~\cite{Bastounis2026}, we have compared the $14$ proved theorems with $14$ statements written separately over the standard Mathlib library, using two comparison tools, \texttt{con-leche -{}-compare} and \texttt{lake comparator -{}-paranoid}. The $14$ statements are Theorem~1, the weaker bound with the constant $4513/(5000c)$, implied by Theorem~1, and Theorem~2, each in four forms (the form of Fig.~\ref{fig:lean}, a form with real-valued integrals and finiteness hypotheses, a form with $\rho\in L^{4/3}$ and no bound on the repulsion, and a form for distributions of positions with an integrable marginal density), and, in each file, one statement of nonvacuity and of the converse: an antisymmetric two-electron spin-$\frac12$ state with $D[\rho]-V_{ee}\ge\frac7{10}$ satisfies all hypotheses of the form with real-valued integrals, and for one electron with a uniform density in a sphere, the inequality in that form fails for the coefficient $967/1000$. The numerical inequalities used in the proofs, including $\delta_{\rm F}<\delta$, have been checked in exact rational arithmetic. The archive~\cite{LeanArchive} and its replay script are described in~\cite[Sec.~S4]{SM}.

\endgroup

\clearpage
\onecolumngrid
\setcounter{section}{0}\setcounter{subsection}{0}\setcounter{equation}{0}\setcounter{table}{0}\setcounter{figure}{0}
\renewcommand{\theequation}{S\arabic{equation}}
\renewcommand{\theHequation}{S.\arabic{equation}}
\renewcommand{\thesection}{S\arabic{section}}
\renewcommand{\theHsection}{S.\arabic{section}}
\renewcommand{\thesubsection}{\thesection.\arabic{subsection}}
\makeatletter\renewcommand{\p@subsection}{}\makeatother
\renewcommand{\thetable}{S\arabic{table}}
\renewcommand{\theHtable}{S.\arabic{table}}
\renewcommand{\thefigure}{S\arabic{figure}}
\renewcommand{\theHfigure}{S.\arabic{figure}}
\newtheorem{theorem}{Theorem}
\newtheorem{proposition}[theorem]{Proposition}
\newtheorem{lemma}[theorem]{Lemma}
\renewcommand{\thetheorem}{S\arabic{theorem}}
\setcounter{secnumdepth}{2}
\begin{center}\textbf{Supplemental Material for ``The Lieb--Oxford Constant Lies Below the Ion-Sphere Value''}\end{center}

\noindent
This Supplemental Material contains the complete proofs of the results stated in the Letter. We use unprefixed numbers for the Letter's equations. The End Matter of the Letter contains the precise statements of both theorems, the formal statement of Theorem~2, a map from the steps of the proof to the sections below and to the Lean declarations, and the verification record. The material is arranged as follows.
\begin{itemize}
\item In Section~\ref{sec:S1} we set up the trial energy, prove the configuration identity and the regularity, boundary-term and charge-level identities, and then prove Theorem~1 ($\CLO\le C_0$) with a quantitative remainder by a scalar comparison.
\item In Section~\ref{sec:S2} we prove every step of the observation-centred counting bound for Theorem~2 ($\CLO\le C_0-\delta$). We then extend both theorems from smooth densities to arbitrary fixed-$N$ probability laws and quantum states.
\item Section~\ref{sec:S3} contains the record of the machine-checked formal verification, including a map from the principal steps of the written proofs to the Lean declarations. In Section~\ref{sec:S4} we list the software versions, the formal statements and the replay instructions.
\end{itemize}

\section*{Conventions, units, and summary of notation}

\emph{Normalized coordinates.} We work in normalized coordinates, in which no factors of $4\pi/3$ appear in intermediate steps. We start from physical atomic units ($e=\hbar=m_e=1$, Coulomb pair potential $|\rr_{\rm phys}-\rr'_{\rm phys}|^{-1}$) and rescale lengths by
\begin{equation}
c=\left(\frac{3}{4\pi}\right)^{1/3}\simeq 0.62035049,
\qquad
\rr=\frac{\rr_{\rm phys}}{c},
\qquad
\dd\nu(\rr)=c^3\,\dd^3 r = \frac{3}{4\pi}\,\dd^3 r = \dd^3 r_{\rm phys}.
\end{equation}
In these coordinates a solid sphere $B(\y,t)=\{\rr:|\rr-\y|<t\}$ of radius $t$ has volume
\begin{equation*}
\nu(B(\y,t))=\frac{3}{4\pi}\cdot\frac{4\pi}{3}\,t^3=t^3,
\end{equation*}
and on its surface $\partial B(\y,t)$ we use the rescaled area measure $\dd\sigma_\nu=\frac{3}{4\pi}\,\dd\sigma$, in which $\dd\sigma$ denotes the Euclidean area measure in the coordinates $\rr$. The total area of $\partial B(\y,t)$ is therefore $3t^2$. Let $\rho(\rr)=\rho_{\rm phys}(c\rr)$. The particle number and the integral $I$ are unchanged:
\begin{equation*}
N=\int\rho\,\dd\nu=\int\rho_{\rm phys}\,\dd^3 r_{\rm phys},
\qquad
I=\int\rho^{4/3}\,\dd\nu=\int\rho_{\rm phys}^{4/3}\,\dd^3 r_{\rm phys}.
\end{equation*}

\emph{Coulomb potentials.} Since $|\rr-\rr'|^{-1}=c\,|\rr_{\rm phys}-\rr'_{\rm phys}|^{-1}$ and $\nabla_\rr = c\nabla_{\rr_{\rm phys}}$, every Coulomb potential and every Coulomb energy is multiplied by $c$; a potential $\phi_{\rm phys}$ becomes $\phi(\rr)=c\,\phi_{\rm phys}(c\rr)$. For $p\ge1$ we write $\|h\|_p=(\int|h|^p\,\dd\nu)^{1/p}$ for the norm of $L^p(\mathbb R^3,\dd\nu)$. For a charge density $g$, the potential, its Poisson equation and the electrostatic energy are
\begin{equation}
V_g(\y)=\int\frac{g(\rr)}{|\rr-\y|}\,\dd\nu(\rr),
\qquad
-\nabla^2 V_g = 3g,
\qquad
D[g]=\frac{1}{2}\int g\,V_g\,\dd\nu = \frac{1}{6}\|\nabla V_g\|_2^2.
\end{equation}
Since $\nabla_\rr\phi=c^2\nabla_{\rr_{\rm phys}}\phi_{\rm phys}$, $\dd\nu=\dd^3r_{\rm phys}$ and $c^3=3/(4\pi)$, the Poisson equation has the coefficient $3$ and the field energy has the coefficient $1/6$:
\begin{align*}
-\nabla_\rr^2 V_g &= -c^2\nabla_{\rr_{\rm phys}}^2\big(cV_{g_{\rm phys}}^{\rm phys}\big) = 4\pi c^3 g = 3g,\\
\frac{1}{6}\int|\nabla_\rr\phi|^2\,\dd\nu &= \frac{c^4}{6}\int|\nabla_{\rr_{\rm phys}}\phi_{\rm phys}|^2\,\dd^3 r_{\rm phys} = c\int\frac{|\nabla_{\rr_{\rm phys}}\phi_{\rm phys}|^2}{8\pi}\,\dd^3 r_{\rm phys}.
\end{align*}

\emph{Constants and the decrement.} In these units the constant $C_0=9/(10c)$ becomes $9/10$, and the gradient term $|\nabla\phi|^2/(8\pi)$ in Eq.~\eqref{eq:L} becomes $|\nabla\phi|^2/6$. The quantities $\langle L\rangle$, $\mathcal D_1$ and $\mathcal D_2$ below are $c$ times their atomic-unit values in the Letter. In normalized coordinates we prove
\begin{equation*}
D[\rho]-V_{ee}\le \Big(\frac{9}{10}-3\times 10^{-23}\Big)I,
\end{equation*}
and we divide by $c$. We obtain Eq.~\eqref{eq:main} in atomic units with the decrement $\delta=3\times10^{-23}/c$. In the formal statements we use the slightly smaller rational decrement
\begin{equation*}
\delta_{\rm F}=4835975862049408\times 10^{-38} < \delta
\end{equation*}
in the next display
(Section~\ref{sec:S2_gap}). By a \emph{site} we mean an electron position $\x_i$.

\emph{Standing hypothesis.} Throughout Section~\ref{sec:S1} and Sections~\ref{sec:S2_split}--\ref{sec:S2_gap}, the density $\rho\in\mathcal S(\mathbb R^3)$ is smooth, strictly positive and rapidly decreasing (a Schwartz function), with total charge $N=\int\rho\,\dd\nu\ge 1$. For a law $P$ of $N$ positions, the total one-particle density $\rho$ is defined by $\mathbb E_P\sum_ih(\x_i)=\int h\rho\,\dd\nu$ for every Borel $h\ge0$, so $\int\rho\,\dd\nu=N$; we also call it the marginal of $P$. In Section~\ref{sec:S2_closure} we remove this restriction and extend both theorems to all fixed-$N$ Borel probability laws and to all fixed-$N$ pure and mixed quantum states.

\emph{Layout.} The main symbols are listed in Table~\ref{tab:notation}, with their values for a constant density. Before each lemma we place a short paragraph, marked \emph{Idea}, in which we say what the lemma is used for. Each lemma is followed by the names of the Lean declarations in which it is formalized (prefix \texttt{LiebOxford.Blueprint.} omitted; the full map is in Table~\ref{tab:lean_map}). At the beginning of each longer proof we say what is proved and how, and we divide the proof into named steps.

\begin{table}[p]
\centering
\caption{Summary of symbols used in Sections~\ref{sec:S1} and~\ref{sec:S2} (normalized coordinates). In Sections~\ref{sec:S1} and~\ref{sec:S2_split}--\ref{sec:S2_gap} we use strictly positive Schwartz densities. In the last column we give, as a reference, the values obtained by substituting a constant density $\rho\equiv\rho_0$ in the local formulas. For the extensive quantities $B$, $I$, $H$ and $A_4$ we integrate over a finite reference volume, and $I$ denotes $\int\rho_0^{4/3}\,\dd\nu$ over that volume. We derive the two potential identities $\frac32\psi_u=V_{\rho-S_u}$ and $\Phi=V_{\rho-b}$ for densities with decay at infinity. For the constant reference we evaluate $\psi_u$ from its definition in this table and $\Phi$ from the level integral in Eq.~\eqref{eq:Phi_levels}; with this integral the additive constant is fixed, and $\Phi=3\rho_0^{1/3}/10$. The symbols below the line are defined in the lemmas indicated.}
\label{tab:notation}
\footnotesize
\setlength{\tabcolsep}{3pt}
\begin{tabular}{@{}lp{5.6cm}p{5.4cm}p{2.2cm}@{}}
\toprule
Symbol& \raggedright Definition& \raggedright Meaning& \raggedright $\rho\equiv\rho_0$\tabularnewline
\midrule
$Q(\y,t)$& \raggedright $\int_{|\rr-\y|<t}\rho(\rr)\,\dd\nu(\rr)$& \raggedright Mean charge enclosed in sphere $B(\y,t)$& \raggedright $\rho_0t^3$\tabularnewline
$P,\;\mathbf A$& \raggedright $P=\partial_t Q=3t^2\bar\rho$,\; $\mathbf A=\nabla_\y Q$& \raggedright Radial flux and centre gradient; $|\mathbf A|\le P$& \raggedright $3\rho_0t^2$,\; $\mathbf 0$\tabularnewline
$G$& \raggedright $P^2-|\mathbf A|^2\ge 0$& \raggedright Wave defect (nonnegative by containment)& \raggedright $9\rho_0^2t^4$\tabularnewline
$r_u(\y),\; q_u(\y)$& \raggedright $Q(\y,r_u(\y))=u$,\; $q_u=1/r_u$& \raggedright Radius enclosing charge $u\in(0,N)$ and inverse& \raggedright $(u/\rho_0)^{1/3}$,\; $(\rho_0/u)^{1/3}$\tabularnewline
$\bar\rho(\y,t),\; S_u(\y)$& \raggedright $\bar\rho=P/(3t^2)$,\; $S_u=\bar\rho(\y,r_u)(1-|\nabla r_u|^2)$& \raggedright Surface-averaged density and level background& \raggedright $\rho_0$,\; $\rho_0$\tabularnewline
$b,\;\Phi$& \raggedright $b=\int_0^1 f_0S_u\,\dd u$,\; $\Phi=V_{\rho-b}$& \raggedright Background; potential of $\rho-b$& \raggedright $\rho_0$,\; $\frac{3}{10}\rho_0^{1/3}$\tabularnewline
$F(s),\; f_0(u)$& \raggedright $F(s)=\tfrac12[3(s\wedge 1)^{1/3}-(s\wedge 1)]$,\; $f_0=\tfrac12(u^{-2/3}-1)$& \raggedright Screening profile ($F'=f_0$ on $(0,1)$, $\int_0^1 f_0=1$)& \raggedright same\tabularnewline
$\psi_u(\y),\; Z(u)$& \raggedright $\psi_u=\tfrac23\int_0^\infty\min(Q,u)\,t^{-2}\,\dd t$,\; $Z(u)=\nabla\psi_u$& \raggedright Scaled potential $\tfrac23 V_{\rho-S_u}$ and scaled field& \raggedright $\rho_0^{1/3}u^{2/3}$,\; $\mathbf 0$\tabularnewline
$B(u)$& \raggedright $\tfrac49\iint[Q^2-(Q-u)_+^2]\,t^{-5}\,\dd\nu\,\dd t$& \raggedright Scalar energy $\int\rho\psi_u\,\dd\nu-\tfrac14\|Z(u)\|_2^2$& \raggedright $Iu^{2/3}$\tabularnewline
$H(u)$& \raggedright $\int r_u^2\bar\rho(\y,r_u)^2(1-|\nabla r_u|^2)\,\dd\nu$& \raggedright Screening self-energy at level $u$& \raggedright $Iu^{2/3}$\tabularnewline
$\Delta(u),\; J_E$& \raggedright $\Delta=Iu^{2/3}-B(u)$,\; $J_E=\tfrac32\int_0^1(f_0+f_0^2)\Delta\,\dd u$& \raggedright Averaging decrease (Jensen remainder)& \raggedright $0$,\; $0$\tabularnewline
$A_4(u)$& \raggedright $\int q_u(\y)^4\,\dd\nu(\y)$& \raggedright Fourth inverse-radius moment; $B''=-\tfrac29 A_4$& \raggedright $Iu^{-4/3}$\tabularnewline
\midrule
$v(u)$& \raggedright $-2B''-B'^2/B=-\tfrac43B^{-1/2}(B^{3/2})''$& \raggedright Rescaled negative second derivative of $B^{3/2}$; in Lemmas~\ref{lem:JE} and~\ref{lem:var} we integrate $v$ against different weights& \raggedright $0$\tabularnewline
$W(u)$& \raggedright $\tfrac3{20}z(1-z)^3(8+9z+3z^2)$, $z=u^{1/3}$& \raggedright Weight in $J_E\ge\tfrac38\int_0^1Wv\,\dd u$ (Lemma~\ref{lem:JE})& \raggedright same\tabularnewline
$\mathcal K(u)$& \raggedright Eq.~\eqref{eq:K_def}& \raggedright Weight in $\Var_{f_0}(Z)\le\int_0^1\mathcal Kv\,\dd u$ (Lemma~\ref{lem:var})& \raggedright same\tabularnewline
$\Var_{f_0}(Z)$& \raggedright $\int_0^1f_0\|Z(u)-\bar Z\|_2^2\,\dd u$& \raggedright Variance of the scaled fields over the levels& \raggedright $0$\tabularnewline
$L,\;R$& \raggedright Eq.~\eqref{eq:LR_def}& \raggedright Overlap energy; remaining field energy& \raggedright Sec.~\ref{sec:S2_bcc} (bcc)\tabularnewline
$\mathcal D_1,\;\mathcal D_2$& \raggedright Eq.~\eqref{eq:D12}& \raggedright Parts of the remainder $J_E/200$ of Theorem~1& \raggedright $0$,\; $0$\tabularnewline
$g(u)$& \raggedright $1-F(u)$& \raggedright Unscreened fraction of the bare potential at $Q=u$& \raggedright same\tabularnewline
$K(\y)$& \raggedright $\sum_i\mathbf 1_{\{|\x_i-\y|<r_u(\y)\}}$& \raggedright Number of electrons in $B(\y,r_u(\y))$; mean $u$& \raggedright mean $u$\tabularnewline
$\Omega_\y,\;\Sigma(\y)$& \raggedright Sec.~\ref{sec:S2_blichfeldt}& \raggedright Blichfeldt's weight; its sum over the electrons& \raggedright $\langle\Sigma\rangle=\tfrac{4\sqrt2}{5}a^3u$\tabularnewline
$\mathcal G,\;\mathcal H$& \raggedright Sec.~\ref{sec:S2_blichfeldt}& \raggedright Points where $r_u$ varies by at most $\epsilon$ within $4r_u$ ($\beta$ within $\tfrac32r_u$)& \raggedright all of $\mathbb R^3$\tabularnewline
\bottomrule
\end{tabular}
\end{table}

% ============================================================================
\section{Comparing the decrease from averaging with the field variance (Theorem~1)}
\label{sec:S1}
% ============================================================================

In this section we prove Theorem~1 for smooth densities, with a quantitative remainder. We compare two nonnegative quantities, both defined in Section~\ref{sec:S1_trial}: the decrease $J_E$ from spatial averaging, and the variance $\Var_{f_0}(Z)$ of the scaled fields $Z(u)$ over the charge levels $u\in(0,1)$. In Section~\ref{sec:S1_trial} we reduce Theorem~1 for smooth densities to the bound
\begin{equation}
U[\rho]\le \frac{9}{10}I - J_E + \frac{3}{8}\Var_{f_0}(Z).
\label{eq:S1_start}
\end{equation}
In Sections~\ref{sec:S1_reg}--\ref{sec:S1_check} we prove that, for every smooth strictly positive Schwartz density $\rho$,
\begin{equation*}
\frac{3}{8}\Var_{f_0}(Z)\le \frac{199}{200}J_E,
\end{equation*}
In Theorem~2 we use the nonnegative remainder $\frac{1}{200}J_E$. Both $J_E$ and $\Var_{f_0}(Z)$ depend on the full three-dimensional density. The comparison has three steps.
\begin{enumerate}
\item We bound both $J_E$ and $\Var_{f_0}(Z)$ by integrals over $u$ of the single scalar function
\begin{equation*}
v(u)=-2B''(u)-\frac{B'(u)^2}{B(u)}
\end{equation*}
(Lemmas~\ref{lem:JE} and~\ref{lem:var}).
\item We prove that $v(u)/u^{2/3}$ is nonincreasing (Lemma~\ref{lem:mono}).
\item With these two facts, the three-dimensional comparison reduces to an explicit one-dimensional rational inequality (Proposition~\ref{prop:T1}).
\end{enumerate}

\subsection{Trial energy, charge levels, and the reduction of Theorem~1}
\label{sec:S1_trial}

\begingroup
In this subsection we state the identities used in the proof of Theorem~1, and we say where each one is proved. The regularity and the boundary terms are verified in Section~\ref{sec:S1_reg}.

\emph{Trial energy.} Let $X=(\x_1,\dots,\x_N)$ be a configuration of distinct positions, and let $E(X)$, $\phi_i$, $p$, $A_i$, $L(X)$ and $R(X)$ be as in the Letter. In Lemma~\ref{lem:config} we prove the configuration identity, Eq.~\eqref{eq:config}, with the one-electron energy $E_1$ of Eq.~\eqref{eq:config_S}. We then average over a position law with marginal $\rho$ and finite $V_{ee}$; for such a law the positions are distinct almost surely. We obtain Eq.~\eqref{eq:split} with the trial energy
\begin{equation}
\begin{split}
U[\rho]&=D[\rho-b]-\int\rho\,E_1\,\dd\nu
=D[\rho-b]+\int b\,\Phi\,\dd\nu+\frac16\int\rho(\x)\,\|\nabla w_\x\|_2^2\,\dd\nu(\x),\\
\Phi(\y)&=\int\rho(\x)\big[|\x-\y|^{-1}-w_\x(\y)\big]\,\dd\nu(\x).
\end{split}
\label{eq:trial}
\end{equation}
Since $\langle L\rangle\ge0$ and $\langle R\rangle\ge0$, Theorem~1 for smooth densities follows from the bound $U[\rho]\le\frac9{10}I$. For Theorem~2 we also keep $\langle L\rangle$ (Section~\ref{sec:S2}).

\emph{Charge levels.} Fix $u\in(0,1)$. Let $r_u(\y)$ be the radius at which the sphere $B(\y,r_u(\y))$ encloses the charge $u$ (Lemma~\ref{lem:decay}). For example, if $\rho=\rho_0$ on $B(\y,r_u(\y))$, then $r_u(\y)=(u/\rho_0)^{1/3}$. The screening profile of Eq.~\eqref{eq:w} and its derivative are
\begin{equation*}
F(s)=\int_0^{\min(s,1)}f_0(u)\,\dd u,
\qquad
f_0(u)=\frac12\big(u^{-2/3}-1\big),
\qquad
\int_0^1f_0\,\dd u=1.
\end{equation*}
Since $\rho>0$, the inequality $Q(\y,t)>u$ holds exactly when $t>r_u(\y)$. Hence, for an electron at distance $t=|\x-\y|>0$ from $\y$,
\begin{equation}
w_\x(\y)=\frac{F(Q(\y,t))}{t}=\frac1t\int_0^1f_0(u)\,\mathbf 1_{\{t>r_u(\y)\}}\,\dd u .
\label{eq:w_levels}
\end{equation}
At level $u$, the bare potential $1/t$ is kept where the electron lies outside $B(\y,r_u(\y))$ and replaced by zero where the electron lies inside. The potential $w_\x(\y)$ is the average of these level potentials with weight $f_0$.

\emph{Mean screening potential.} The potential $w_\x(\y)$ depends on $\x$ only through $t=|\x-\y|$ and $Q(\y,t)$. We therefore group the electron positions into spherical shells about $\y$. The shell between the radii $t$ and $t+\dd t$ contains the mean charge $\partial_tQ(\y,t)\,\dd t$, so
\begin{equation*}
\int\rho(\x)\,w_\x(\y)\,\dd\nu(\x)=\int_0^\infty \frac{F(Q(\y,t))}{t}\,\partial_tQ(\y,t)\,\dd t .
\end{equation*}
The right-hand side depends on $\y$ only through the function $Q(\y,\cdot)$.

\emph{Level potentials and fields.} Let $\bar\rho(\y,t)$ denote the mean of $\rho$ over the spherical surface $\partial B(\y,t)$. For each level $u$ we define the scaled potential, the inverse radius and the level background by
\begin{equation*}
\psi_u(\y)=\frac23\int_0^\infty\frac{\min(Q(\y,t),u)}{t^{2}}\,\dd t,
\qquad
q_u=\frac1{r_u},
\qquad
S_u=\bar\rho(\y,r_u)\big(1-|\nabla r_u|^2\big).
\end{equation*}
The function $\frac32\psi_u(\y)$ is the potential at $\y$ of the charge inside $B(\y,r_u(\y))$. In Lemma~\ref{lem:wave_identities}(ii) we prove
\begin{equation*}
-\nabla^2\psi_u=2(\rho-S_u),
\qquad\text{that is,}\qquad
\frac32\psi_u=V_{\rho-S_u}.
\end{equation*}
The background is $b=\int_0^1f_0S_u\,\dd u$. In Lemma~\ref{lem:wave_identities}(iv) we prove that the potential $\Phi$ of Eq.~\eqref{eq:trial} satisfies
\begin{equation*}
\Phi=V_{\rho-b}=\frac32\int_0^1f_0\,\psi_u\,\dd u .
\end{equation*}
The scaled field at level $u$, its mean over the levels, and its variance over the levels are
\begin{equation*}
Z(u)=\nabla\psi_u,
\qquad
\bar Z=\int_0^1f_0\,Z\,\dd u,
\qquad
\Var_{f_0}(Z)=\int_0^1f_0\,\|Z(u)-\bar Z\|_2^2\,\dd u .
\end{equation*}

\emph{Wave-equation bound.} Let $P=\partial_tQ$ and $\mathbf A=\nabla_\y Q$. The enclosed charge satisfies
\begin{equation*}
\nabla_\y^2Q=\partial_t^2Q-\frac2t\,\partial_tQ
\end{equation*}
[Eq.~\eqref{eq:gauss_Q}]. Moreover, $|\mathbf A|\le P$, since $B(\y+\mathbf h,t)\subset B(\y,t+|\mathbf h|)$ for every $\mathbf h$ and $\rho\ge0$. Hence the wave defect $G=P^2-|\mathbf A|^2$ is nonnegative. The current
\begin{equation*}
t^{-2}\Big(-P\mathbf A,\;\frac12\big(P^2+|\mathbf A|^2\big)\Big)
\end{equation*}
in the variables $(\y,t)$ has the divergence $G/t^3\ge0$. Let
\begin{equation*}
H(u)=\int r_u^2\,\bar\rho(\y,r_u)^2\big(1-|\nabla r_u|^2\big)\,\dd\nu .
\end{equation*}
In Lemma~\ref{lem:wave_identities}(iii) we integrate the current against a weight concentrated at the charge level $u$, and we obtain the flux bound $H(u)\le B(u)$ for the scalar energy
\begin{equation}
B(u)=\frac49\int_0^\infty\frac{\dd t}{t^5}\int\big[Q^2-(Q-u)_+^2\big]\,\dd\nu .
\label{eq:B}
\end{equation}
In the same part we prove $B(u)\le Iu^{2/3}$ with Jensen's inequality. In Lemma~\ref{lem:moments} we prove $B(u)=\int\rho\psi_u\,\dd\nu-\frac14\|Z(u)\|_2^2$.

\emph{Bound on the trial energy.} By Lemma~\ref{lem:wave_identities}(iv), the last term of Eq.~\eqref{eq:trial} equals $\frac32\int_0^1f_0^2H\,\dd u$, and the first two terms sum to $\frac32\int_0^1f_0B\,\dd u+\frac38\Var_{f_0}(Z)$. Since $H\le B$, we obtain
\begin{equation}
U[\rho]\le\frac32\int_0^1(f_0+f_0^2)\,B\,\dd u+\frac38\Var_{f_0}(Z).
\label{eq:U}
\end{equation}
Let $\Delta(u)=Iu^{2/3}-B(u)$, which is nonnegative, and let $J_E=\frac32\int_0^1(f_0+f_0^2)\Delta\,\dd u$. Since $\int_0^1(f_0+f_0^2)u^{2/3}\,\dd u=\frac35$, the first term on the right of Eq.~\eqref{eq:U} is
\begin{equation*}
\frac32\int_0^1(f_0+f_0^2)\,B\,\dd u
=\frac32\,I\int_0^1(f_0+f_0^2)\,u^{2/3}\,\dd u-J_E
=\frac{9}{10}I-J_E ,
\end{equation*}
so Eq.~\eqref{eq:U} is equivalent to Eq.~\eqref{eq:S1_start}. Dividing by $c$, we obtain Eq.~\eqref{eq:compete} in atomic units, with $\mathcal A=J_E/c$ and $\mathcal S=\frac38\Var_{f_0}(Z)/c$.
\endgroup

\subsection{Regularity, boundary terms, and the identities of Section~\ref{sec:S1_trial}}
\label{sec:S1_reg}

In this subsection we prove the smoothness, the spatial decay and the vanishing of the boundary terms used in the differentiations and integrations by parts of Section~\ref{sec:S1_trial}. Lemma~\ref{lem:decay} concerns the radii $r_u$, Lemma~\ref{lem:wave_identities} the identities of Section~\ref{sec:S1_trial}, and Lemma~\ref{lem:config} the configuration identity.

\emph{Idea.} The radius $r_u(\y)$ of the sphere about $\y$ that encloses the mean charge $u$ is the screening length at charge level $u$ and point $\y$. We use the decay bounds in Eq.~\eqref{eq:decay_qu} as integrable majorants for several differentiations under the integral sign in Lemma~\ref{lem:moments}.

\begin{lemma}[Existence, smoothness, and decay of level-surface radii]
\label{lem:decay}
Let $\rho\in\mathcal S(\mathbb R^3)$ be strictly positive with $\int\rho\,\dd\nu=N\ge 1$. For every $u\in(0,N)$ there exists a unique function $r_u\colon{}\mathbb R^3\to(0,\infty)$ solving $Q(\y,r_u(\y))=u$. The radius $r_u(\y)$ is a smooth function of $(\y,u)\in\mathbb R^3\times(0,N)$, and, with $P$ and $\mathbf A$ evaluated at $t=r_u(\y)$,
\begin{equation}
\nabla r_u=-\frac{\mathbf A}{P},\quad
\partial_u r_u=\frac1P,\quad
|\nabla r_u|<1,\quad
r_u\ge\Big(\frac{u}{\|\rho\|_\infty}\Big)^{1/3},\quad
0\le S_u\le\|\rho\|_\infty,\quad
|\nabla q_u|\le q_u^2 .
\label{eq:level_basic}
\end{equation}
Moreover, on every compact interval $[u_1,u_2]\subset(0,N)$ there exist constants $R_0\ge 1$ and $C_1>0$ (depending on $\rho,u_1,u_2$) such that, with $\underline\rho_1$ and $\underline\rho_2$ the minima of $\rho$ on the closed spheres $\overline{B(\mathbf 0,R_0+1)}$ and $\overline{B(\mathbf 0,5R_0+4)}$, for all $u\in[u_1,u_2]$ and all $\y\in\mathbb R^3$,
\begin{equation}
\big|r_u(\y)-|\y|\big|\le R_0,
\qquad
q_u(\y)\le\frac{C_1}{1+|\y|},
\qquad
\frac{q_u(\y)^7}{\bar\rho(\y,r_u(\y))}\le
\begin{cases}
\big(\|\rho\|_\infty/u_1\big)^{7/3}/\underline\rho_2, & |\y|\le 2R_0+2,\\[2pt]
4\big/\big[\underline\rho_1\,(|\y|-R_0)^5\big], & |\y|>2R_0+2,
\end{cases}
\label{eq:decay_qu}
\end{equation}
In particular, $q_u^4$ and $q_u^7/\bar\rho(\y,r_u)$ have integrable majorants on $\mathbb R^3$ that do not depend on $u\in[u_1,u_2]$.
\end{lemma}
{\raggedright\noindent\emph{Lean:} \texttt{C0.X.l3}, \texttt{C0.X.l4}, \texttt{C0.Y.l11a\_of}.\par}

\begin{proof}
We prove the lemma in four steps: the existence and derivatives of $r_u$, the bounds in Eq.~\eqref{eq:level_basic}, the comparison of $r_u(\y)$ with $|\y|$, and the majorant of $q_u^7/\bar\rho$.

\emph{Step 1: Existence and derivatives of $r_u$.} Since $\rho$ is smooth and strictly positive, for all $\y\in\mathbb R^3$ and $t>0$ we have
\begin{equation*}
P(\y,t)=\partial_t Q(\y,t)=3t^2\bar\rho(\y,t)>0 .
\end{equation*}
Moreover, $Q(\y,0)=0$, $\lim_{t\to\infty}Q(\y,t)=N>u$, and $Q$ is a smooth function of $(\y,t)$ for $t>0$. By the implicit function theorem there is a unique solution $r_u(\y)>0$ of $Q(\y,r_u(\y))=u$, smooth in $(\y,u)$, with $\nabla r_u=-\mathbf A/P$ and $\partial_u r_u=1/P$.

\emph{Step 2: The bounds in Eq.~\eqref{eq:level_basic}.} Differentiating $Q(\y,t)=\int_{|\rr-\y|<t}\rho(\rr)\,\dd\nu(\rr)$, we obtain the surface integrals
\begin{equation}
\begin{gathered}
P=\partial_t Q=\int_{\partial B(\y,t)}\rho\,\dd\sigma_\nu,
\qquad
\mathbf A=\nabla_\y Q=\int_{\partial B(\y,t)}\rho\,\mathbf n\,\dd\sigma_\nu,\\
\nabla_\y^2 Q=\int_{\partial B(\y,t)}\partial_n\rho\,\dd\sigma_\nu = \partial_t^2 Q - \frac{2}{t}\partial_t Q,
\end{gathered}
\label{eq:gauss_Q}
\end{equation}
in which $\mathbf n$ denotes the outward unit normal on $\partial B(\y,t)$. By Gauss's theorem the spatial Laplacian $\nabla_\y^2Q$ is the surface integral of $\partial_n\rho$. For the other equality we differentiate $\partial_tQ=P=3t^2\bar\rho$ with respect to the radius, using the parametrization $\y+t\boldsymbol\omega$ of the surface. Hence the function $t\bar\rho=\partial_tQ/(3t)$ satisfies $\partial_t^2(t\bar\rho)=\nabla_\y^2(t\bar\rho)$, in agreement with Kirchhoff's solution of the three-dimensional wave equation with initial displacement zero and initial velocity $\rho$~\cite[Sec.~2.4.1]{Evans2010}.

Since $|\mathbf n|=1$, the surface integrals in Eq.~\eqref{eq:gauss_Q} satisfy $|\mathbf A|\le P$. The inequality is strict, since $\rho>0$ on $\partial B(\y,t)$ and the unit normal $\mathbf n$ is not constant there. Hence $G=P^2-|\mathbf A|^2\ge 0$, and at $t=r_u$
\begin{equation*}
|\nabla r_u|=\frac{|\mathbf A|}{P}<1,
\qquad
0\le S_u=\bar\rho(\y,r_u)\big(1-|\nabla r_u|^2\big)\le\bar\rho(\y,r_u)\le\|\rho\|_\infty,
\qquad
|\nabla q_u|=q_u^2\,|\nabla r_u|\le q_u^2 ,
\end{equation*}
in which the last relation follows from $\nabla q_u=-q_u^2\nabla r_u$. Finally, $Q(\y,t)\le\|\rho\|_\infty\,\nu(B(\y,t))=\|\rho\|_\infty t^3$, so
\begin{equation*}
u=Q(\y,r_u)\le\|\rho\|_\infty\,r_u^3 ,
\end{equation*}
which is the lower bound on $r_u$ in Eq.~\eqref{eq:level_basic}.

\emph{Step 3: Comparison of $r_u(\y)$ with $|\y|$.} Fix an interval $[u_1,u_2]\subset(0,N)$, and choose $R_0\ge1$ so large that
\begin{equation*}
\int_{B(\mathbf 0,R_0)}\rho\,\dd\nu>u_2
\qquad\text{and}\qquad
\int_{\mathbb R^3\setminus B(\mathbf 0,R_0)}\rho\,\dd\nu<u_1 .
\end{equation*}
For every $\y$, the sphere $B(\y,|\y|+R_0)$ contains $B(\mathbf 0,R_0)$, so it encloses a charge larger than $u_2$. If $|\y|>R_0$, the sphere $B(\y,|\y|-R_0)$ is disjoint from $B(\mathbf 0,R_0)$, so it encloses a charge smaller than $u_1$. Since $t\mapsto Q(\y,t)$ is increasing, for every $u\in[u_1,u_2]$ and every $\y$ we obtain
\begin{equation*}
|\y|-R_0\le r_u(\y)\le|\y|+R_0 .
\end{equation*}
For the bound on $q_u$ we consider two cases.
\begin{itemize}
\item If $|\y|\ge2R_0$, then $r_u\ge|\y|-R_0\ge|\y|/2$, and since $|\y|\ge 2R_0\ge1$,
\begin{equation*}
q_u\le\frac{2}{|\y|}\le\frac{4}{1+|\y|}.
\end{equation*}
\item If $|\y|<2R_0$, then by Step~2 and $u\ge u_1$ we have $q_u\le(\|\rho\|_\infty/u_1)^{1/3}$.
\end{itemize}
Combining the two cases, we obtain $q_u\le C_1/(1+|\y|)$ with $C_1=\max\{4,\,(1+2R_0)(\|\rho\|_\infty/u_1)^{1/3}\}$.

\emph{Step 4: Majorant of $q_u^7/\bar\rho$.} We use the measure of a cap. On a spherical surface of radius $t$, the points at distance between $s$ and $s+\dd s$ from a fixed point of the surface have the measure
\begin{equation*}
\dd\sigma_\nu=\frac32\, s\,\dd s
\qquad\text{for }0<s<2t .
\end{equation*}
This formula follows from $\dd\sigma_\nu=\frac{3}{4\pi}\,\dd\sigma$ and two Euclidean facts: the area of a spherical zone is $2\pi t$ times its height, and the height of the cap of points within distance $s$ is $s^2/(2t)$. So $\dd\sigma=2\pi t\,\dd\big(s^2/(2t)\big)=2\pi s\,\dd s$. Integrating, the cap of points within distance $d\le 2t$ of the fixed point has $\sigma_\nu$-measure $\frac34d^2$. We again consider two cases.
\begin{itemize}
\item \emph{Case $|\y|\le2R_0+2$.} By Step~3, $r_u\le|\y|+R_0\le3R_0+2$, so the surface $\partial B(\y,r_u)$ lies in $\overline{B(\mathbf 0,5R_0+4)}$, where $\rho\ge\underline\rho_2$. Hence $\bar\rho(\y,r_u)\ge\underline\rho_2$. With $q_u\le(\|\rho\|_\infty/u_1)^{1/3}$ from Step~2, we obtain the first case of Eq.~\eqref{eq:decay_qu}.
\item \emph{Case $|\y|>2R_0+2$.} By Step~3, $r_u\ge|\y|-R_0>R_0+2$. Let $\mathbf p$ be the point of $\partial B(\y,r_u)$ closest to $\mathbf 0$; then $|\mathbf p|=\big|r_u-|\y|\big|\le R_0$. The cap of points of $\partial B(\y,r_u)$ within distance $1$ of $\mathbf p$ lies in $\overline{B(\mathbf 0,R_0+1)}$, and its $\sigma_\nu$-measure is $\frac34$. Hence $P(\y,r_u)\ge\frac34\underline\rho_1$, and
\begin{equation*}
\bar\rho(\y,r_u)=\frac{P(\y,r_u)}{3r_u^2}\ge\frac{\underline\rho_1}{4r_u^2},
\qquad\text{so}\qquad
\frac{q_u^7}{\bar\rho(\y,r_u)}\le\frac{4}{\underline\rho_1r_u^5}\le\frac{4}{\underline\rho_1(|\y|-R_0)^5}.
\end{equation*}
This bound is the second case of Eq.~\eqref{eq:decay_qu}.
\end{itemize}
The majorant $C_1^4(1+|\y|)^{-4}$ of $q_u^4$ and the right-hand side of Eq.~\eqref{eq:decay_qu} as a majorant of $q_u^7/\bar\rho$ are integrable on $\mathbb R^3$, and neither depends on $u\in[u_1,u_2]$.
\end{proof}

Next we prove the identities stated in Section~\ref{sec:S1_trial}: the wave-equation slab identities, the Poisson equation for $\psi_u$, the flux bound $H(u)\le B(u)$ with Jensen's bound $B(u)\le Iu^{2/3}$, and the angular cancellation. With them we obtain Eq.~\eqref{eq:U} from Eq.~\eqref{eq:trial}. In Lemma~\ref{lem:config} we prove the configuration identity; Eq.~\eqref{eq:split}, with the trial energy $U[\rho]$ of Eq.~\eqref{eq:trial}, follows from it.

\emph{Idea.} Part~(i) is a balance law in the variables $(\y,t)$. The enclosed charge $Q$ satisfies the wave-equation identity of Eq.~\eqref{eq:gauss_Q}, and the nonnegative wave defect $G=P^2-|\mathbf A|^2$ is the source term of a current. In part~(ii) we identify $\frac32\psi_u$ as the potential at $\y$ of the charge inside the sphere about $\y$ that encloses the charge $u$. Part~(iii) contains the averaging decrease. The energy $B(u)$ is computed from the mean densities of spheres, and the function $g_u(Q)=Q^2-(Q-u)_+^2$ is convex in $Q$. By Jensen's inequality on each sphere, $B(u)\le Iu^{2/3}$, the value for the local density. From the balance law of part~(i) we obtain the flux bound $H\le B$. In part~(iv) we write the trial energy as the level average of $B$ plus the variance of the scaled fields over the levels, and we obtain Eq.~\eqref{eq:S1_start}.
\begin{lemma}[Wave-equation slab identities, stopped Poisson equation, flux bound, and angular cancellation]
\label{lem:wave_identities}
Let $\rho\in\mathcal S(\mathbb R^3)$ be strictly positive with $N\ge 1$.
\begin{enumerate}
\item[(i)] Let $0<\epsilon\le T$. If $\eta\colon{}\mathbb R\to[0,1]$ is continuously differentiable, with $\eta'\ge0$ bounded and $\eta(Q(\y,\epsilon))=0$ for every $\y$, then
\begin{equation}
\int_\epsilon^T\!\!\int\Big[\eta'(Q)\frac{G}{t^3}-\eta(Q)\frac{P}{t^4}\Big]\dd\nu\,\dd t=\int\eta\big(Q(\y,T)\big)\frac{P(\y,T)}{T^3}\,\dd\nu(\y).
\label{eq:chain_int}
\end{equation}
If $\epsilon<T$ and $\zeta\colon{}\mathbb R\to[0,1]$ is continuously differentiable with $-\zeta'\ge0$ bounded, then both integrands below are integrable on $\mathbb R^3\times(\epsilon,T]$, and
\begin{equation}
\int_\epsilon^T\!\!\int\big(-\zeta'(Q)\big)\frac{PG}{2t^2}\,\dd\nu\,\dd t\le\int_\epsilon^T\!\!\int\zeta(Q)\frac{G}{t^3}\,\dd\nu\,\dd t+9\epsilon^2\|\rho\|_\infty N.
\label{eq:flux_ineq}
\end{equation}
\item[(ii)] For every $u\in(0,N)$, the stopped potential $\psi_u(\y)=\frac{2}{3}\int_0^\infty\min(Q,u)\,t^{-2}\,\dd t$ satisfies $-\nabla^2\psi_u = 2(\rho-S_u)$, $\int S_u\,\dd\nu=N-u$, and $\psi_u = \frac{2}{3}V_{\rho-S_u}$, with $0\le\psi_u\le\|\rho\|_\infty^{1/3}u^{2/3}$ and $\|Z(u)\|_2^2 = 2\int(\rho-S_u)\psi_u\,\dd\nu \mathrel{\le} 2N\|\rho\|_\infty^{1/3}u^{2/3}$.
\item[(iii)] For every $u>0$, $B(u)\le Iu^{2/3}$. For every $u\in(0,N)$,
\begin{equation}
B'(u) = \frac{8}{9}\int_0^\infty\frac{\dd t}{t^5}\int (Q-u)_+\,\dd\nu=\frac23\int q_uS_u\,\dd\nu,
\label{eq:Bprime_raw}
\end{equation}
and the screening self-energy at level $u$ satisfies $H(u)\le B(u)$.
\item[(iv)] The self-energy integral in Eq.~\eqref{eq:trial} satisfies
\begin{equation}
\frac{1}{6}\int\rho(\x)\|\nabla w_\x\|_2^2\,\dd\nu(\x) = \frac{3}{2}\int_0^1 f_0(u)^2 H(u)\,\dd u,
\label{eq:self_H}
\end{equation}
and Eq.~\eqref{eq:S1_start} holds for the $U[\rho]$ of Eq.~\eqref{eq:trial}.
\end{enumerate}
\end{lemma}
{\raggedright\noindent\emph{Lean:} part~(i), \texttt{multiplier\_slab\_balance}, \texttt{wave\_slab\_flat\_identity} (private, in \texttt{LO\_C0\_Y\_WaveSlab.lean}); parts~(ii)--(iii), \texttt{C0.X.l5}, \texttt{C0.X.l6}, \texttt{C0.l7}, \texttt{C0.l9}, \texttt{C0.l10}; part~(iv), \texttt{C0.Z.angular\_charge}, \texttt{C0.Z.l14Bulk\_of}, \texttt{T2.A.trial}; Eq.~\eqref{eq:w_tail}, \texttt{C0.Z.cutoff\_tail}.\par}

\begin{proof}
We prove the four parts in order. In part~(i) we calculate in the variables $(\y,t)$ and use only Eq.~\eqref{eq:gauss_Q}. In parts~(ii) and~(iii) we use part~(i) and Lemma~\ref{lem:decay}, and in part~(iv) we use parts~(ii) and~(iii) and Lemma~\ref{lem:moments}. In the proof of Lemma~\ref{lem:moments} we use only Lemma~\ref{lem:decay} and parts~(i)--(iii) of the present lemma, so the argument is not circular. At the end of the proof we show that every screening field $\nabla w_\x$ is square integrable; we use this in Lemma~\ref{lem:config}.

\emph{Part~(i), Step~1: The divergence identity.} By Eq.~\eqref{eq:gauss_Q} and the definitions $P=\partial_tQ$ and $\mathbf A=\nabla_\y Q$,
\[
\nabla_\y\cdot\mathbf A=\nabla_\y^2Q=\partial_tP-\frac{2P}{t},\qquad \partial_t\mathbf A=\nabla_\y P .
\]
We combine these two identities with the chain rule and obtain the divergence identity
\begin{equation}
\partial_t\!\left(\frac{\eta(Q)P}{t^3}\right)-\nabla_\y\cdot\!\left(\frac{\eta(Q)\mathbf A}{t^3}\right)=\eta'(Q)\frac{G}{t^3}-\eta(Q)\frac{P}{t^4}.
\label{eq:chain_div}
\end{equation}
\emph{Step~2: Integrability.} Both terms on the right-hand side of Eq.~\eqref{eq:chain_div} are integrable on $\mathbb R^3\times(\epsilon,T]$, because
\[
0\le\eta'(Q)\,G\le(\sup\eta')\,P^2,\qquad P\le3t^2\|\rho\|_\infty,\qquad 0\le\eta\le1,\qquad \int P(\y,t)\,\dd\nu(\y)=3Nt^2 ;
\]
the last identity follows from Tonelli's theorem, since $P(\y,t)=\int_{\partial B(\y,t)}\rho\,\dd\sigma_\nu$ and every surface $\partial B(\x,t)$ has the area $3t^2$.

\emph{Step~3: Proof of Eq.~\eqref{eq:chain_int}.} We integrate Eq.~\eqref{eq:chain_div} over $\mathbb R^3\times(\epsilon,T]$. For each $t\in[\epsilon,T]$, the spatial integral of the divergence term vanishes, because
\[
|\mathbf A|\le P\le3T^2\sup_{|\rr|\ge|\y|-T}\rho(\rr),
\]
and the right-hand side decays faster than every power of $|\y|$. Integrating the time derivative, we obtain the difference of the spatial integrals of $\eta(Q)P/t^3$ at $t=T$ and at $t=\epsilon$. The integral at $t=\epsilon$ vanishes, because $\eta(Q(\y,\epsilon))=0$ for every $\y$ by hypothesis. The integral at $t=T$ is the right-hand side of Eq.~\eqref{eq:chain_int}.

\emph{Step~4: A current in $(\y,t)$.} For the flux inequality~\eqref{eq:flux_ineq} we define the energy density and the current
\[
\mathcal E\coloneqq\frac{P^2+|\mathbf A|^2}{2},\qquad \mathbf j\coloneqq t^{-2}\big(-P\mathbf A,\ \mathcal E\big),
\]
The first entry of $\mathbf j$ is its spatial part, and the second entry is its time component. By the two identities of Step~1,
\[
\mathrm{div}_{(\y,t)}\mathbf j=\frac{G}{t^3},\qquad \mathbf j\cdot(\mathbf A,P)=\frac{PG}{2t^2} .
\]
The gradient of $Q$ in the variables $(\y,t)$ is $(\mathbf A,P)$, so by the chain rule
\[
\mathrm{div}_{(\y,t)}\big(\zeta(Q)\,\mathbf j\big)=\zeta(Q)\frac{G}{t^3}+\zeta'(Q)\frac{PG}{2t^2} .
\]

\emph{Step~5: Proof of Eq.~\eqref{eq:flux_ineq}.} Both terms on the right are integrable on $\mathbb R^3\times(\epsilon,T]$, by the bounds of Step~2 and $0\le G\le P^2$. We integrate over $\mathbb R^3\times(\epsilon,T]$. As in Step~3, the spatial divergence integrates to zero, and we obtain
\[
\int_\epsilon^T\!\!\int\Big[\zeta(Q)\frac{G}{t^3}+\zeta'(Q)\frac{PG}{2t^2}\Big]\dd\nu\,\dd t
=\frac1{T^2}\int\zeta(Q)\,\mathcal E\,\dd\nu\Big|_{t=T}-\frac1{\epsilon^2}\int\zeta(Q)\,\mathcal E\,\dd\nu\Big|_{t=\epsilon}.
\]
The first term on the right is nonnegative. For the second, we use $0\le\zeta\le1$ and $\mathcal E\le P^2$ (since $|\mathbf A|\le P$), then $P(\y,\epsilon)\le3\epsilon^2\|\rho\|_\infty$, and then $\int P(\y,\epsilon)\,\dd\nu(\y)=3N\epsilon^2$. We obtain
\[
\frac1{\epsilon^2}\int\zeta(Q)\,\mathcal E\,\dd\nu\Big|_{t=\epsilon}\le\frac1{\epsilon^2}\int P(\y,\epsilon)^2\,\dd\nu(\y)\le3\|\rho\|_\infty\int P(\y,\epsilon)\,\dd\nu(\y)=9\epsilon^2\|\rho\|_\infty N .
\]
We move the term containing $\zeta'$ to the right-hand side and obtain Eq.~\eqref{eq:flux_ineq}.

\emph{Part~(ii), Step~1: The Poisson equation for $\psi_u$.} Fix $u\in(0,N)$. Since $\min(Q,u)=Q$ for $t<r_u$ and $\min(Q,u)=u$ for $t>r_u$, we have
\begin{equation}
\frac32\psi_u(\y)=\int_0^{r_u(\y)}\frac{Q(\y,t)}{t^2}\,\dd t+\frac{u}{r_u(\y)} .
\label{eq:psi_split}
\end{equation}
In the gradient of Eq.~\eqref{eq:psi_split}, the two terms that contain $\nabla r_u$ cancel, because $Q(\y,r_u)=u$. Hence
\[
\frac32\nabla\psi_u=\int_0^{r_u}\frac{\mathbf A}{t^2}\,\dd t ,
\]
and the integrand is bounded near $t=0$, because $\mathbf A=\int_{B(\mathbf 0,t)}\nabla\rho(\y+\rr)\,\dd\nu(\rr)=O(t^3)$. To take the divergence, we use three facts:
\[
\nabla_\y\cdot\mathbf A=t^2\,\partial_t\Big(\frac{P}{t^2}\Big),\qquad \frac{P}{t^2}=3\bar\rho\to3\rho(\y)\ \text{as}\ t\downarrow0,\qquad \nabla r_u=-\frac{\mathbf A}{P}\ \text{at}\ t=r_u .
\]
The first is Step~1 of part~(i), the second follows from $P=3t^2\bar\rho$ and the continuity of $\rho$, and the third is in Eq.~\eqref{eq:level_basic} of Lemma~\ref{lem:decay}. With $P$ and $\mathbf A$ evaluated at $t=r_u$ and with the definition $S_u=\bar\rho(\y,r_u)(1-|\nabla r_u|^2)$, we obtain
\begin{equation}
\frac32\nabla^2\psi_u=\Big[\frac{P}{t^2}\Big]_{t\downarrow0}^{t=r_u}+\frac{\mathbf A\cdot\nabla r_u}{r_u^2}=\frac{P^2-|\mathbf A|^2}{r_u^2P}-3\rho=3S_u-3\rho ,
\end{equation}
that is, $-\nabla^2\psi_u=2(\rho-S_u)$.

\emph{Step~2: The bound on $\psi_u$.} Let $t_0\coloneqq(u/\|\rho\|_\infty)^{1/3}$. Since $Q\le\|\rho\|_\infty t^3$, we have $\min(Q,u)\le\min(\|\rho\|_\infty t^3,u)$, and, integrating in $t$, we obtain
\[
0\le\frac32\psi_u\le\int_0^{t_0}\|\rho\|_\infty t\,\dd t+\int_{t_0}^\infty\frac{u}{t^2}\,\dd t=\frac12\|\rho\|_\infty t_0^2+\frac{u}{t_0}=\frac32\|\rho\|_\infty^{1/3}u^{2/3}.
\]

\emph{Step~3: The potential of the outer charge.} To find the charge of $S_u$, we compare $\psi_u$ with the potential of $\rho$,
\[
V_\rho(\y)=\int_0^\infty\frac{P}{t}\,\dd t=\int_0^\infty\frac{Q}{t^2}\,\dd t .
\]
Since $Q-\min(Q,u)=(Q-u)_+$, the difference
\[
V^{\rm out}_u\coloneqq V_\rho-\frac32\psi_u=\int_0^\infty\frac{(Q-u)_+}{t^2}\,\dd t\ge0
\]
is the potential at $\y$ of the charge outside $B(\y,r_u(\y))$. By $-\nabla^2V_\rho=3\rho$ and Step~1, $-\nabla^2V^{\rm out}_u=3\rho-3(\rho-S_u)=3S_u$.

\emph{Step~4: The outer potential as an integral over levels.} For every $s\in(0,N)$, $Q(\y,t)>s$ holds exactly when $t>r_s(\y)$. Since $Q<N$, we have $(Q-u)_+=\int_u^N\mathbf 1_{\{Q>s\}}\,\dd s$, and by Tonelli's theorem
\[
V^{\rm out}_u(\y)=\int_u^N\int_{r_s(\y)}^\infty\frac{\dd t}{t^2}\,\dd s=\int_u^Nq_s(\y)\,\dd s .
\]
For $s\in[u,N)$ we have $q_s\le q_u\le C_1/(1+|\y|)$, by Lemma~\ref{lem:decay} with $u_1=u_2=u$, and $|\y|\,q_s(\y)\to1$ as $|\y|\to\infty$ for each $s$.

\emph{Step~5: Spherical means.} Let $\bar V(t)$ be the mean of $V^{\rm out}_u$ over the spherical surface $\partial B(\mathbf 0,t)$. The $\sigma_\nu$-measure of this surface is $3t^2$, and
\[
\bar V(t)\coloneqq\frac{1}{3t^2}\int_{\partial B(\mathbf 0,t)}V^{\rm out}_u\,\dd\sigma_\nu .
\]
By Step~4 and dominated convergence, $t\bar V(t)\to N-u$ and $\bar V(t)\to0$ as $t\to\infty$. Let $m(t)\coloneqq\int_{B(\mathbf 0,t)}S_u\,\dd\nu$. By Gauss's theorem and Step~3,
\[
\bar V'(t)=\frac{1}{3t^2}\int_{B(\mathbf 0,t)}\nabla^2V^{\rm out}_u\,\dd\nu=-\frac{m(t)}{t^2},
\]
and since $\bar V(t)\to0$, we have $\bar V(t)=\int_t^\infty\tau^{-2}m(\tau)\,\dd\tau$.

\emph{Step~6: The charge of $S_u$.} The function $m$ is nondecreasing and bounded by $\int S_u\,\dd\nu$. Hence, for every $t>0$,
\[
m(t)=t\int_t^\infty\frac{m(t)}{\tau^2}\,\dd\tau\le t\bar V(t)\le t\int_t^\infty\frac{\dd\tau}{\tau^2}\int S_u\,\dd\nu=\int S_u\,\dd\nu .
\]
As $t\to\infty$, the left-hand side tends to $\int S_u\,\dd\nu$ and the middle term tends to $N-u$, so $\int S_u\,\dd\nu=N-u$.

\emph{Step~7: Identification of $\frac32\psi_u$.} By Step~6 and $0\le S_u\le\|\rho\|_\infty$ [Eq.~\eqref{eq:level_basic} of Lemma~\ref{lem:decay}], $S_u$ is integrable. Its potential $V_{S_u}$ satisfies $-\nabla^2V_{S_u}=3S_u$ and $V_{S_u}(\y)\to0$ as $|\y|\to\infty$. By Step~4, $V^{\rm out}_u\le C_1(N-u)/(1+|\y|)$, so $V^{\rm out}_u$ also tends to $0$ at infinity. The difference $V^{\rm out}_u-V_{S_u}$ is therefore harmonic and tends to $0$ at infinity, so it vanishes by the maximum principle. Hence $\frac32\psi_u=V_\rho-V_{S_u}=V_{\rho-S_u}$.

\emph{Step~8: The field energy of $\psi_u$.} By Step~1 and $|\mathbf A|\le P$,
\[
|\nabla\psi_u|\le\frac23\int_0^\infty\frac{P}{t^2}\,\dd t=\frac23\int\frac{\rho(\x)}{|\x-\y|^2}\,\dd\nu(\x)=O(|\y|^{-2}),
\]
and $0\le\psi_u\le\frac23V_\rho=O(|\y|^{-1})$ by Step~3. Hence the boundary term on $\partial B(\mathbf 0,M)$ in the integration by parts below is $O(M^{-1})$. We integrate by parts, use Step~1, then $S_u\ge0$ and $\psi_u\ge0$, and then Step~2 with $\int\rho\,\dd\nu=N$. We obtain
\[
\|Z(u)\|_2^2=\int\psi_u\,(-\nabla^2\psi_u)\,\dd\nu=2\int(\rho-S_u)\,\psi_u\,\dd\nu\le2\int\rho\,\psi_u\,\dd\nu\le2N\|\rho\|_\infty^{1/3}u^{2/3}.
\]

\emph{Step~9: The background $b$.} The background of Section~\ref{sec:S1_trial} is $b=\int_0^1 f_0S_u\,\dd u$, and $f_0$ satisfies
\[
\int_0^1 f_0(u)\,\dd u=1,\qquad \int_0^1 u\,f_0(u)\,\dd u=\frac18 .
\]
We integrate against $f_0$ the bounds $0\le S_u\le\bar\rho(\y,r_u)\le\|\rho\|_\infty$, the charge $\int S_u\,\dd\nu=N-u$ of Step~6, and the bound $V_{S_u}\le V_\rho$, which holds since $\psi_u\ge0$. We obtain
\[
0\le b\le\|\rho\|_\infty,\qquad \int b\,\dd\nu=N-\frac18,\qquad V_b\le V_\rho ,
\]
so $D[b]<\infty$.

\emph{Part~(iii), Step~1: Jensen's bound.} We prove $B(u)\le Iu^{2/3}$ for every $u>0$. Let $\bar\theta(\y,t)\coloneqq Q(\y,t)/t^3$ be the mean of $\rho$ over $B(\y,t)$, a sphere of volume $t^3$; then $Q(\y,t)=t^3\bar\theta(\y,t)$. The function $g_u(Q)=Q^2-(Q-u)_+^2$ is convex in $Q$, with $g_u''=2$ for $Q<u$ and $g_u''=0$ for $Q>u$. By Jensen's inequality on each sphere,
\[
g_u\big(Q(\y,t)\big)\le\frac1{t^3}\int_{B(\y,t)}g_u\big(t^3\rho(\rr)\big)\,\dd\nu(\rr),
\]
and by Tonelli's theorem, $\int g_u(Q(\y,t))\,\dd\nu(\y)\le\int g_u(t^3\rho(\rr))\,\dd\nu(\rr)$ for every $t>0$.

\emph{Step~2: The value for a constant density.} For a constant value $\rho_0>0$ of the density, the integrand changes form at $t_0=(u/\rho_0)^{1/3}$, and
\begin{equation}
\frac{4}{9}\int_0^\infty\big[(t^3\rho_0)^2-(t^3\rho_0-u)_+^2\big]\frac{\dd t}{t^5}
=\frac{4}{9}\Big[\frac{\rho_0^2t_0^2}{2}+\frac{2\rho_0u}{t_0}-\frac{u^2}{4t_0^4}\Big]
=\rho_0^{4/3}u^{2/3}.
\label{eq:jensen_scalar}
\end{equation}
We insert the inequality of Step~1 into Eq.~\eqref{eq:B} and apply Eq.~\eqref{eq:jensen_scalar} at each point $\rr$ with $\rho_0=\rho(\rr)$. We obtain
\[
B(u)\le\int\frac49\int_0^\infty g_u\big(t^3\rho(\rr)\big)\frac{\dd t}{t^5}\,\dd\nu(\rr)=u^{2/3}\int\rho^{4/3}\,\dd\nu=Iu^{2/3}.
\]

\emph{Step~3: The first expression for $B'$.} Let $[u_1,u_2]\subset(0,N)$ and $t_1\coloneqq(u_1/\|\rho\|_\infty)^{1/3}$. For $u\in[u_1,u_2]$,
\[
\partial_u\big[Q^2-(Q-u)_+^2\big]=2(Q-u)_+\le2Q\,\mathbf 1_{\{t\ge t_1\}},
\]
since $Q\le\|\rho\|_\infty t^3<u_1$ for $t<t_1$. The majorant $2Qt^{-5}\mathbf 1_{\{t\ge t_1\}}$ is integrable, because $\int Q\,\dd\nu=Nt^3$. We differentiate Eq.~\eqref{eq:B} under the integral sign and obtain the first expression for $B'$ in Eq.~\eqref{eq:Bprime_raw}, which is continuous in $u$ by dominated convergence.

\emph{Step~4: A smooth ramp.} For the second expression, fix $0<s_1<s_2<N$, let $x\coloneqq(s-s_1)/(s_2-s_1)$, and define
\[
\eta(s)\coloneqq\begin{cases}0,&s<s_1,\\ 3x^2-2x^3,&s_1\le s\le s_2,\\ 1,&s>s_2.\end{cases}
\]
Then $\eta$ is continuously differentiable, $0\le\eta'\le3/[2(s_2-s_1)]$, $\int\eta'\,\dd s=1$, and $\eta(Q(\y,\epsilon))=0$ whenever $\epsilon^3\|\rho\|_\infty<s_1$.

\emph{Step~5: Removing the cutoffs $\epsilon$ and $T$.} We apply Eq.~\eqref{eq:chain_int} with this $\eta$. Its right-hand side is at most $3N/T$, because $\eta\le1$ and $\int P(\y,T)\,\dd\nu=3NT^2$. We move the second term on its left-hand side to the right-hand side. Both integrands are nonnegative and vanish for $t<(s_1/\|\rho\|_\infty)^{1/3}$, since $Q<s_1$ there. We let $\epsilon\downarrow0$ and $T\to\infty$ and use monotone convergence; we obtain
\begin{equation}
\iint\eta'(Q)\frac{G}{t^3}\,\dd\nu\,\dd t=\iint\eta(Q)\frac{P}{t^4}\,\dd\nu\,\dd t ,
\label{eq:ramp_test}
\end{equation}
and both sides are finite, because the right-hand side is at most $\int_{(s_1/\|\rho\|_\infty)^{1/3}}^\infty3Nt^{-2}\,\dd t$.

\emph{Step~6: Change of variables to the charge level.} For fixed $\y$ we change the variable to $s=Q(\y,t)$. Then
\[
\dd s=P\,\dd t,\qquad t=r_s(\y),\qquad \frac{G}{r_s^3P}=\frac{3\bar\rho}{r_s}\big(1-|\nabla r_s|^2\big)=3q_sS_s .
\]
The left-hand side of Eq.~\eqref{eq:ramp_test} becomes $3\int_0^N\eta'(s)\int q_sS_s\,\dd\nu\,\dd s$. On the right-hand side we use two identities: $\eta(Q)=\int_0^N\eta'(s)\mathbf 1_{\{Q>s\}}\,\dd s$, and, by integration by parts in $t$,
\[
\int_{r_s}^\infty\frac{P}{t^4}\,\dd t=4\int_0^\infty\frac{(Q-s)_+}{t^5}\,\dd t .
\]
By Tonelli's theorem and the first expression in Eq.~\eqref{eq:Bprime_raw}, the right-hand side of Eq.~\eqref{eq:ramp_test} equals $\frac92\int_0^N\eta'(s)B'(s)\,\dd s$. Hence
\[
\int_{s_1}^{s_2}\eta'(s)\Big[B'(s)-\frac23\int q_sS_s\,\dd\nu\Big]\dd s=0 .
\]

\emph{Step~7: Localization at $s_1$.} The function $s\mapsto\int q_sS_s\,\dd\nu$ is continuous on $(0,N)$, for the following reason. Let $s\to s_0\in(0,N)$. Then $S_s\to S_{s_0}$ pointwise and $\int S_s\,\dd\nu=N-s\to N-s_0$ by part~(ii), so $S_s\to S_{s_0}$ in $L^1$ by Scheff\'e's lemma (for nonnegative functions, if they converge pointwise and their integrals converge, then they converge in $L^1$). Moreover, $q_s\to q_{s_0}$ pointwise and $q_s\le(\|\rho\|_\infty/s)^{1/3}$. Hence
\[
\Big|\int\big(q_sS_s-q_{s_0}S_{s_0}\big)\,\dd\nu\Big|\le\Big(\frac{\|\rho\|_\infty}{s}\Big)^{1/3}\|S_s-S_{s_0}\|_1+\int|q_s-q_{s_0}|\,S_{s_0}\,\dd\nu\to0,
\]
in which the second integral tends to $0$ by dominated convergence. We now let $s_2\downarrow s_1$. The function $\eta'$ is nonnegative, has integral $1$, and vanishes outside $[s_1,s_2]$, so in this limit we obtain from the identity of Step~6 $B'(s_1)=\frac23\int q_{s_1}S_{s_1}\,\dd\nu$, the second expression in Eq.~\eqref{eq:Bprime_raw}.

\emph{Step~8: The flux bound $H\le B$.} Fix $0<s_1<s_2<N$, let $\eta$ be the function of Step~4, and apply Eq.~\eqref{eq:flux_ineq} with $\zeta=1-\eta$, for which $-\zeta'=\eta'$. With the change of variables of Step~6 and
\[
\frac{G}{r_s^2}=9r_s^2\bar\rho^2\big(1-|\nabla r_s|^2\big),
\]
the left-hand side of Eq.~\eqref{eq:flux_ineq} increases to $\frac92\int\eta'(s)H(s)\,\dd s$ as $\epsilon\downarrow0$ and $T\to\infty$. On the right-hand side, $\zeta(Q)=0$ for $Q\ge s_2$, so
\[
0\le\zeta(Q)\frac{G}{t^3}\le\mathbf 1_{\{t<r_{s_2}\}}\frac{G}{t^3},\qquad \iint\mathbf 1_{\{t<r_{s_2}\}}\frac{G}{t^3}\,\dd\nu\,\dd t=3\int_0^{s_2}\!\!\int q_sS_s\,\dd\nu\,\dd s<\infty,
\]
and the integral is finite because $\int q_sS_s\,\dd\nu\le(\|\rho\|_\infty/s)^{1/3}(N-s)$. By dominated convergence, the right-hand side of Eq.~\eqref{eq:flux_ineq} converges to $3\int_0^{s_2}\zeta(s)\int q_sS_s\,\dd\nu\,\dd s$. By Step~7, and by an integration by parts with $\zeta(s_2)=0$ and $B(0^+)=0$,
\[
3\int_0^{s_2}\zeta(s)\int q_sS_s\,\dd\nu\,\dd s=\frac92\int_0^{s_2}\zeta B'\,\dd s=\frac92\int\eta'(s)B(s)\,\dd s .
\]
Hence $\int\eta'(s)[H(s)-B(s)]\,\dd s\le0$. The function $B$ is continuous, and $H$ is lower semicontinuous by Fatou's lemma, because the integrand of $H$ is nonnegative and continuous in $s$. We let $s_2\downarrow s_1$ and obtain $H(s_1)\le B(s_1)$.

\emph{Part~(iv), Step~1: The angular integral.} Let $t=|\y-\x|$ and $\mathbf e=(\y-\x)/t$. We differentiate $w_\x(\y)=F(Q(\y,t))/t$ and obtain
\[
\nabla_\y w_\x=\frac{f_0(Q)}{t}\,(\mathbf A+P\mathbf e)-\frac{F(Q)}{t^2}\,\mathbf e ,
\]
with $f_0(Q)=0$ for $Q\ge1$. We square this and integrate $\rho(\x)$ over $\partial B(\y,t)$. The outward normal there is $\mathbf n=-\mathbf e$, so $\int\rho\,\dd\sigma_\nu=P$ and $\int\rho\,\mathbf e\,\dd\sigma_\nu=-\mathbf A$ by Eq.~\eqref{eq:gauss_Q}, and we obtain
\begin{equation}
\int_{\partial B(\y,t)}\rho(\x)\,|\nabla_\y w_\x(\y)|^2\,\dd\sigma_\nu(\x)
= \frac{f_0(Q)^2 PG}{t^2} + \frac{F(Q)^2 P}{t^4} - \frac{2F(Q)f_0(Q)G}{t^3}.
\label{eq:ang_int}
\end{equation}
\emph{Step~2: The three terms as integrals over levels.} We integrate each term of Eq.~\eqref{eq:ang_int} over $\dd\nu(\y)\,\dd t$ and change the variable to $s=Q(\y,t)$ as in Step~6 of part~(iii). We use the identities of Steps~6 and~8 of part~(iii), the expression $B'(s)=\frac23\int q_sS_s\,\dd\nu$ of part~(iii), the identity $B''=-\frac29A_4$ (Lemma~\ref{lem:moments}), and $f_0(s)=0$ for $s\ge1$. We obtain
\begin{equation}
\begin{gathered}
\iint\frac{f_0(Q)^2PG}{t^2}\,\dd\nu\,\dd t=9\int_0^1f_0^2H\,\dd s,\qquad
\iint\frac{F(Q)^2P}{t^4}\,\dd\nu\,\dd t=-\frac92\int_0^NF^2B''\,\dd s,\\
\iint\frac{2F(Q)f_0(Q)G}{t^3}\,\dd\nu\,\dd t=\frac92\int_0^N(F^2)'B'\,\dd s .
\end{gathered}
\label{eq:ang_terms}
\end{equation}
\emph{Step~3: Finiteness.} The first and third integrals in Eq.~\eqref{eq:ang_terms} are finite. Indeed, by part~(iii) and the definitions of $f_0$ and $F$,
\[
H\le B\le Is^{2/3},\qquad f_0\le\frac12s^{-2/3},\qquad F\le\frac32s^{1/3},\qquad 0\le B'(s)\le\frac{B(s)}{s}\le Is^{-1/3},
\]
The bound on $B'$ holds because $B$ is concave with $B(0^+)=0$ (Lemma~\ref{lem:moments}). Hence $2Ff_0B'\le\frac32Is^{-2/3}$, which is integrable on $(0,1)$.

\emph{Step~4: Cancellation of the last two terms.} On every interval $[\delta,N-\delta']$, the integrand of the second integral in Eq.~\eqref{eq:ang_terms} minus that of the third is
\[
-\frac92\big(F^2B''+(F^2)'B'\big)=-\frac92\big(F^2B'\big)' ,
\]
which integrates to $-\frac92[F^2B']_\delta^{N-\delta'}$. Both boundary values tend to $0$: as $\delta\downarrow0$, $F^2B'\le\frac94Is^{1/3}\to0$ by Step~3; as $\delta'\downarrow0$, $F\le1$ and $B'(s)\le\frac23(\|\rho\|_\infty/s)^{1/3}(N-s)\to0$. Both integrands are nonnegative, so by monotone convergence the second integral is finite and equals the third. The last two terms of Eq.~\eqref{eq:ang_int} therefore cancel upon integration. We divide the first integral in Eq.~\eqref{eq:ang_terms} by $6$ and obtain Eq.~\eqref{eq:self_H}.

\emph{The first two terms of the trial energy.} It remains to prove that the first two terms of Eq.~\eqref{eq:trial} satisfy Eq.~\eqref{eq:first_two} below. We proceed in four steps.

\emph{Step (a): $\Phi$ as an average over charge levels.} Since $\int_0^1f_0\,\dd u=1$, we have $1-F(Q)=\int_0^1f_0(u)\mathbf 1_{\{Q<u\}}\,\dd u$, and $Q(\y,t)<u$ holds exactly when $t<r_u(\y)$. Hence, with $t=|\x-\y|$,
\begin{equation}
|\x-\y|^{-1}-w_\x(\y)=t^{-1}\int_0^1f_0(u)\,\mathbf 1_{\{t<r_u(\y)\}}\,\dd u .
\end{equation}
We integrate this identity against $\rho(\x)\,\dd\nu(\x)$ and apply Tonelli's theorem. Integrating by parts in $t$, we obtain, for every $u$,
\begin{equation}
\int_{|\x-\y|<r_u}\frac{\rho(\x)}{|\x-\y|}\,\dd\nu(\x)=\int_0^{r_u}\frac{P}{t}\,\dd t=\frac{u}{r_u}+\int_0^{r_u}\frac{Q}{t^2}\,\dd t=\int_0^\infty\frac{\min(Q,u)}{t^2}\,\dd t=\frac32\psi_u(\y),
\end{equation}
and, combining these two identities, we obtain
\begin{equation}
\Phi(\y)=\int_0^1f_0(u)\int_{|\x-\y|<r_u(\y)}\frac{\rho(\x)}{|\x-\y|}\,\dd\nu(\x)\,\dd u=\frac32\int_0^1f_0(u)\,\psi_u(\y)\,\dd u .
\label{eq:Phi_levels}
\end{equation}

\emph{Step (b): $\Phi$ is the potential of $\rho-b$.} By part~(ii), $\frac32\psi_u=V_{\rho-S_u}$. We insert this into Eq.~\eqref{eq:Phi_levels} and use Tonelli's theorem, $\int_0^1f_0\,\dd u=1$ and $b=\int_0^1f_0S_u\,\dd u$, and obtain $\Phi=\int_0^1f_0\,(V_\rho-V_{S_u})\,\dd u=V_{\rho-b}$. With $D[g]=\frac12\int gV_g\,\dd\nu$, it follows that
\begin{equation}
D[\rho-b]+\int b\,\Phi\,\dd\nu=\frac12\int(\rho+b)\,V_{\rho-b}\,\dd\nu=\int\rho\,\Phi\,\dd\nu-D[\rho-b].
\label{eq:two_terms_Phi}
\end{equation}

\emph{Step (c): The mean field $\bar Z$.} By part~(ii), $\|Z(u)\|_2^2\le2\int\rho\psi_u\,\dd\nu\le\frac43\int\rho V_\rho\,\dd\nu$ for every $u$, so $\int_0^1f_0\|Z(u)\|_2\,\dd u<\infty$. Since $u\mapsto Z(u)$ is continuous in $L^2$ (proof of Lemma~\ref{lem:moments}), the integral $\bar Z=\int_0^1f_0Z\,\dd u$ exists in $L^2(\mathbb R^3,\dd\nu;\mathbb R^3)$; we write $\langle\cdot,\cdot\rangle$ for the inner product of this space. Testing Eq.~\eqref{eq:Phi_levels} against smooth functions of compact support, we obtain $\bar Z=\frac23\nabla\Phi$.

\emph{Step (d): The variance of the fields.} By linearity, $\int_0^1f_0\langle Z(u),\bar Z\rangle\,\dd u=\|\bar Z\|_2^2$. Expanding the square in $\Var_{f_0}(Z)=\int_0^1f_0\|Z(u)-\bar Z\|_2^2\,\dd u$ and using $\int_0^1 f_0\,\dd u=1$, we obtain the first identity below; the second follows from $\bar Z=\frac23\nabla\Phi$. The two identities are
\begin{equation}
\|\bar Z\|_2^2=\int_0^1f_0\|Z(u)\|_2^2\,\dd u-\Var_{f_0}(Z),
\qquad
D[\rho-b]=\frac16\|\nabla\Phi\|_2^2=\frac38\|\bar Z\|_2^2 .
\end{equation}

\emph{Conclusion.} By Eq.~\eqref{eq:Phi_levels} and Tonelli's theorem, $\int\rho\,\Phi\,\dd\nu=\frac32\int_0^1f_0\int\rho\psi_u\,\dd\nu\,\dd u$. We insert this and the two identities of Step~(d) into Eq.~\eqref{eq:two_terms_Phi}. In the last step below we use $B(u)=\int\rho\psi_u\,\dd\nu-\frac14\|Z(u)\|_2^2$ (Lemma~\ref{lem:moments}). We obtain
\begin{equation}
\begin{split}
D[\rho-b]+\int b\,\Phi\,\dd\nu&=\frac32\int_0^1f_0\Big[\int\rho\psi_u\,\dd\nu-\frac14\|Z(u)\|_2^2\Big]\dd u+\frac38\Var_{f_0}(Z)\\
&=\frac32\int_0^1f_0B\,\dd u+\frac38\Var_{f_0}(Z).
\end{split}
\label{eq:first_two}
\end{equation}
We add Eq.~\eqref{eq:self_H}, use $H\le B$, and obtain Eq.~\eqref{eq:U}. Let $\Delta\coloneqq Iu^{2/3}-B$. By part~(iii), $\Delta\ge0$, and
\[
\int_0^1(f_0+f_0^2)\,u^{2/3}\,\dd u=\frac15+\frac25=\frac35 ,
\]
so the first term of Eq.~\eqref{eq:U} equals $\frac9{10}I-J_E$, and Eq.~\eqref{eq:S1_start} follows.

\emph{Decay of the screening field $\nabla w_\x$.} In Lemma~\ref{lem:config} we use that $\nabla_\y w_\x\in L^2(\mathbb R^3,\dd\nu)$ for every fixed site $\x$. We prove this from the formula for $\nabla_\y w_\x$ in Step~1 of part~(iv), in three steps.

\emph{Near the site.} Let $\bar\theta(\y,t)\coloneqq Q(\y,t)/t^3=\int_{B(\mathbf 0,1)}\rho(\y+t\z)\,\dd\nu(\z)$. This function is positive, smooth in $(\y,t)$, and even in $t$, so it is a smooth function of $(\y,t^2)$. With $t=|\y-\x|$, we have $w_\x=\frac{3}{2}\bar\theta^{1/3}-\frac{1}{2}t^2\bar\theta$ near $\y=\x$, a smooth function of $\y$.

\emph{Far from the site.} Let $t=|\y-\x|\ge2$. The sphere $B(\y,t)$ contains the sphere of unit radius centred at $\x+(\y-\x)/t$, which lies in $\overline{B(\x,2)}$. Let $\kappa_\x$ be the minimum of $\rho$ on $\overline{B(\x,2)}$. Then $Q(\y,t)\ge\kappa_\x$, and $f_0(Q)\le\frac12\kappa_\x^{-2/3}$.

\emph{The flux term.} Let $\mathbf e=(\y-\x)/t$. By Step~1 of part~(iv),
\[
\nabla_\y w_\x=\frac{f_0(Q)}{t}\,(\mathbf A+P\mathbf e)-\frac{F(Q)}{t^2}\,\mathbf e,\qquad \mathbf A+P\mathbf e=\frac1t\int_{\partial B(\y,t)}\rho(\rr)\,(\rr-\x)\,\dd\sigma_\nu(\rr).
\]
Let $\rho_8\coloneqq\sup_\rr(1+|\rr|)^8\rho(\rr)$. Since $1+|\x|\le(1+|\rr|)(1+|\rr-\x|)$, we have
\[
\rho(\rr)\le\rho_8\,(1+|\x|)^8\,(1+|\rr-\x|)^{-8}.
\]
The point $\x$ lies on $\partial B(\y,t)$, and the points of $\partial B(\y,t)$ at distance between $s$ and $s+\dd s$ from $\x$ have the measure $\dd\sigma_\nu=\frac32s\,\dd s$ (proof of Lemma~\ref{lem:decay}). Hence
\[
|\mathbf A+P\mathbf e|\le\frac{3\rho_8(1+|\x|)^8}{2t}\int_0^\infty\frac{s^2}{(1+s)^8}\,\dd s=\frac{\rho_8(1+|\x|)^8}{70\,t}.
\]
With $0\le F\le1$ and the bound on $f_0(Q)$ above, we obtain
\begin{equation}
|\nabla_\y w_\x(\y)|\le\Big(1+\frac{\rho_8(1+|\x|)^8\kappa_\x^{-2/3}}{140}\Big)\frac{1}{|\y-\x|^2}\qquad(|\y-\x|\ge2),
\label{eq:w_tail}
\end{equation}
so $\nabla_\y w_\x\in L^2(\mathbb R^3,\dd\nu)$. Hence every field energy in Lemma~\ref{lem:config} is finite.
\end{proof}

\emph{Idea.} This is the exact energy identity of the Letter, Eq.~\eqref{eq:config}. We replace each point charge by a unit charge on a small spherical shell of radius $\epsilon$, so that every self-energy is finite. For $\epsilon$ below a fixed $\epsilon_0$, the regularized potentials have the same cells and the same remaining field $V-p$ as the point charges, and the shell self-energies cancel exactly in the rearrangement; no limit $\epsilon\to0$ is taken.

\emph{Definitions for Lemma~\ref{lem:config}.} Let $\rho$ satisfy the standing hypothesis, and let $b=\int_0^1f_0S_u\,\dd u$. For a configuration $X=(\x_1,\dots,\x_N)$ of $N$ distinct positions, let $E(X)=\sum_{i<j}|\x_i-\x_j|^{-1}-\sum_iV_b(\x_i)+D[b]$ be the energy of the electrons and the background $b$. Let $\phi_i=|\cdot-\x_i|^{-1}-w_{\x_i}$ be the residual potential of electron $i$, let $p=\max_i\phi_i$ and $V=\sum_i|\cdot-\x_i|^{-1}-V_b$, and let $A_i$ be the cell of electron $i$, the set on which $\phi_i$ is the largest residual potential, with ties assigned to the lowest index. The overlap energy and the remaining field energy are
\begin{equation}
L(X)=\sum_i\int_{\mathbb R^3\setminus A_i}\Big[b\,\phi_i+\frac16|\nabla\phi_i|^2\Big]\,\dd\nu,\qquad R(X)=\frac16\|\nabla(V-p)\|_2^2.
\label{eq:LR_def}
\end{equation}

\begingroup
\begin{lemma}[Configuration identity]
\label{lem:config}
With the definitions above, $V-p$ is locally Lipschitz, $L(X)$ and $R(X)$ are finite and nonnegative, and
\begin{equation}
\begin{gathered}
E(X)=\sum_{i=1}^NE_1(\x_i)+L(X)+R(X),\\
E_1(\x)=-\int b(\y)\big[|\x-\y|^{-1}-w_\x(\y)\big]\,\dd\nu(\y)-\frac16\|\nabla w_\x\|_2^2 ,
\end{gathered}
\label{eq:config_S}
\end{equation}
which is Eq.~\eqref{eq:config} in normalized coordinates. If $P$ is a probability law of the $N$ positions with total one-particle density $\rho$ and finite $V_{ee}$, then the average of Eq.~\eqref{eq:config_S} over $P$ is Eq.~\eqref{eq:split} in normalized coordinates, with $U[\rho]$ as in Eq.~\eqref{eq:trial}.
\end{lemma}
{\raggedright\noindent\emph{Lean:} \texttt{T2.B.l5Config\_of}, \texttt{T2.B.overlap\_of}.\par}

\begin{proof}
We first prove Eq.~\eqref{eq:config_S} for a fixed configuration, in six steps: we regularize the point charges, choose the regularization radius, compute the gradients, integrate by parts, evaluate the three terms of the field energy, and collect them. In Step~7 we average over $P$.

\emph{Step~1: Regularity of $\phi_i$ and the regularized charges.} The residual potential $\phi_i$ is continuously differentiable away from $\x_i$, because $F$ is continuously differentiable on $(0,\infty)$, including at $s=1$, $Q$ is smooth for $t>0$, and $Q(\y,t)>0$ for $t>0$ since $\rho>0$. Near $\x_i$, the function $w_{\x_i}$ is smooth (proof of Lemma~\ref{lem:wave_identities}). For $\epsilon>0$ let $\sigma_{i,\epsilon}$ be the unit charge spread uniformly over the spherical surface $\partial B(\x_i,\epsilon)$. By Newton's theorem~\cite[Book~I, Sec.~XII, Props.~70--71]{Newton1687}, its potential and self-energy are
\[
v_{i,\epsilon}=\frac{1}{\max(|\cdot-\x_i|,\epsilon)},\qquad D[\sigma_{i,\epsilon}]=\frac1{2\epsilon},
\]
and for every compactly supported smooth function $h$,
\[
\frac13\int\nabla v_{i,\epsilon}\cdot\nabla h\,\dd\nu=\int h\,\dd\sigma_{i,\epsilon}.
\]
We set
\[
V_\epsilon\coloneqq\sum_iv_{i,\epsilon}-V_b,\qquad p_\epsilon\coloneqq\max_i\big(v_{i,\epsilon}-w_{\x_i}\big),\qquad \mathscr E(f)\coloneqq\frac16\|\nabla f\|_2^2 .
\]

\emph{Step~2: Choice of $\epsilon$.} Since $v_{i,\epsilon}=1/\epsilon$ on $\overline{B(\x_i,\epsilon)}$, whereas $w_{\x_i}$ and $\phi_j\le|\cdot-\x_j|^{-1}$ for $j\ne i$ are bounded on a fixed neighbourhood of $\x_i$, there is $\epsilon_0>0$ with the following two properties for every $\epsilon\in(0,\epsilon_0)$: the closed spheres $\overline{B(\x_i,\epsilon)}$ are disjoint, and $v_{i,\epsilon}-w_{\x_i}>\phi_j$ on $\overline{B(\x_i,\epsilon)}$ for every $j\ne i$. Outside $B(\x_i,\epsilon)$ we have $v_{i,\epsilon}=|\cdot-\x_i|^{-1}$. Hence $p_\epsilon$ and $p$ have the same cells, and $B(\x_i,\epsilon)\subset A_i$. Moreover, $V_\epsilon-p_\epsilon=V-p$ away from the sites, for the following reason. On $B(\x_i,\epsilon)\setminus\{\x_i\}$ both sides equal
\[
\sum_{j\ne i}|\cdot-\x_j|^{-1}-V_b+w_{\x_i},
\]
and outside the spheres $V_\epsilon=V$ and $p_\epsilon=p$. This expression is locally Lipschitz near $\x_i$, and we define $V-p$ at $\x_i$ by its value there; the field energy does not depend on the values at finitely many points. Then $V_\epsilon-p_\epsilon=V-p$ everywhere. In particular, $V-p$ is locally Lipschitz, and $R(X)=\mathscr E(V_\epsilon-p_\epsilon)$ for every $\epsilon<\epsilon_0$.

\emph{Step~3: Gradients.} The function $p_\epsilon$ is a maximum of finitely many locally Lipschitz functions and is therefore locally Lipschitz. On $A_i$, the gradient of $p_\epsilon$ equals $\nabla(v_{i,\epsilon}-w_{\x_i})$ almost everywhere, including at the points of ties. Indeed, the function $p_\epsilon-(v_{i,\epsilon}-w_{\x_i})$ is nonnegative and locally Lipschitz, and it vanishes on $A_i$. At each point of $A_i$ at which it is differentiable it attains its minimum, so its gradient is zero there. By Rademacher's theorem these points have full measure in $A_i$. Since $\nabla v_{i,\epsilon}$ and $\nabla w_{\x_i}$ lie in $L^2$ (proof of Lemma~\ref{lem:wave_identities}), $\nabla p_\epsilon\in L^2$. The potential $V_\epsilon$ is that of the signed measure $\sum_i\sigma_{i,\epsilon}-b\,\nu$, which has finite Coulomb energy, so $\nabla V_\epsilon\in L^2$. Hence $R(X)<\infty$, and
\begin{equation}
R(X)=\mathscr E(V_\epsilon)-\frac13\int\nabla V_\epsilon\cdot\nabla p_\epsilon\,\dd\nu+\mathscr E(p_\epsilon).
\label{eq:R_expand}
\end{equation}

\emph{Step~4: Integration by parts.} Let $\chi$ be smooth, equal to $1$ on $B(\mathbf 0,1)$ and to $0$ outside $B(\mathbf 0,2)$. By the identity in Step~1 and the corresponding identity $\frac13\int\nabla V_b\cdot\nabla h\,\dd\nu=\int hb\,\dd\nu$ for the background, for every compactly supported smooth function $h$,
\[
\frac13\int\nabla V_\epsilon\cdot\nabla h\,\dd\nu=\int h\,\dd\Big(\sum_i\sigma_{i,\epsilon}-b\,\nu\Big).
\]
We apply this identity to smooth mollifications of the compactly supported, locally Lipschitz function $h=\chi(\cdot/M)\,p_\epsilon$. The mollifications converge to $h$ uniformly and in $W^{1,2}$, so both sides converge, and we obtain
\[
\frac13\int\nabla V_\epsilon\cdot\nabla\big[\chi(\cdot/M)\,p_\epsilon\big]\,\dd\nu=\int\chi(\cdot/M)\,p_\epsilon\,\dd\Big(\sum_i\sigma_{i,\epsilon}-b\,\nu\Big).
\]
Let $M>2(\max_i|\x_i|+\epsilon)$ and $M\le|\y|\le2M$. Then $|\y-\x_i|>M/2+\epsilon$ for every $i$, so $\y$ lies outside every sphere $B(\x_i,\epsilon)$, and $p_\epsilon(\y)=p(\y)$. Hence $0\le p_\epsilon\le\max_i|\y-\x_i|^{-1}\le2/M$ on this annulus, and the term that contains $\nabla\chi(\cdot/M)$ is at most
\[
\frac{2\|\nabla\chi\|_\infty}{M^2}\,(7M^3)^{1/2}\,\|\nabla V_\epsilon\|_{L^2(|\y|>M)},
\]
which tends to $0$ as $M\to\infty$. In this bound we use only $0\le p_\epsilon\le\max_i|\cdot-\x_i|^{-1}$ on the annulus. For $N=1$, $p$ may remain positive at arbitrarily large distance, and the bound holds also in that case. We let $M\to\infty$ and obtain
\begin{equation}
\frac13\int\nabla V_\epsilon\cdot\nabla p_\epsilon\,\dd\nu=\sum_i\int p_\epsilon\,\dd\sigma_{i,\epsilon}-\int b\,p_\epsilon\,\dd\nu .
\label{eq:cross_term}
\end{equation}
In the same way, with $w_{\x_i}\le|\cdot-\x_i|^{-1}$ in place of $p_\epsilon$, we obtain
\[
\frac13\int\nabla v_{i,\epsilon}\cdot\nabla w_{\x_i}\,\dd\nu=\int w_{\x_i}\,\dd\sigma_{i,\epsilon}.
\]

\emph{Step~5: The three terms.} We evaluate the three terms of Eq.~\eqref{eq:R_expand}. By Newton's theorem, the potential of $\sigma_{j,\epsilon}$ outside $B(\x_j,\epsilon)$ is that of a unit point charge at $\x_j$, so the mutual energy of two disjoint shells is $|\x_i-\x_j|^{-1}$, and
\[
\mathscr E(V_\epsilon)=D\Big[\sum_i\sigma_{i,\epsilon}-b\,\nu\Big]=\frac{N}{2\epsilon}+\sum_{i<j}|\x_i-\x_j|^{-1}-\sum_i\int b\,v_{i,\epsilon}\,\dd\nu+D[b].
\]
On the shell of electron $i$, $p_\epsilon=1/\epsilon-w_{\x_i}$, so
\[
\int p_\epsilon\,\dd\sigma_{i,\epsilon}=\frac1\epsilon-\int w_{\x_i}\,\dd\sigma_{i,\epsilon}.
\]
On $A_i$ we have $p_\epsilon=v_{i,\epsilon}-w_{\x_i}$, and on $\mathbb R^3\setminus A_i$ we have $v_{i,\epsilon}-w_{\x_i}=\phi_i$. We write each integral over $A_i$ as the integral over $\mathbb R^3$ minus the integral over $\mathbb R^3\setminus A_i$, and we expand
\[
\mathscr E(v_{i,\epsilon}-w_{\x_i})=\mathscr E(v_{i,\epsilon})-\frac13\int\nabla v_{i,\epsilon}\cdot\nabla w_{\x_i}\,\dd\nu+\mathscr E(w_{\x_i})
\]
with the identity at the end of Step~4. We obtain
\begin{equation}
\begin{aligned}
\int b\,p_\epsilon\,\dd\nu&=\sum_i\int b\,(v_{i,\epsilon}-w_{\x_i})\,\dd\nu-\sum_i\int_{\mathbb R^3\setminus A_i}b\,\phi_i\,\dd\nu,\\
\mathscr E(p_\epsilon)&=\sum_i\Big[\frac1{2\epsilon}-\int w_{\x_i}\,\dd\sigma_{i,\epsilon}+\mathscr E(w_{\x_i})\Big]-\frac16\sum_i\int_{\mathbb R^3\setminus A_i}|\nabla\phi_i|^2\,\dd\nu .
\end{aligned}
\end{equation}
\emph{Step~6: Collecting the terms.} We substitute these expressions and Eq.~\eqref{eq:cross_term} into Eq.~\eqref{eq:R_expand}. Three groups of terms have total zero: the shell self-energies $N/(2\epsilon)-N/\epsilon+N/(2\epsilon)$, from $\mathscr E(V_\epsilon)$, the cross term and $\mathscr E(p_\epsilon)$; the shell integrals $\int w_{\x_i}\,\dd\sigma_{i,\epsilon}$, from the cross term and $\mathscr E(p_\epsilon)$; and the integrals $\int b\,v_{i,\epsilon}\,\dd\nu$, from $\mathscr E(V_\epsilon)$ and the cross term. We obtain
\begin{equation}
R(X)=\sum_{i<j}|\x_i-\x_j|^{-1}+D[b]-\sum_i\int b\,w_{\x_i}\,\dd\nu+\sum_i\mathscr E(w_{\x_i})-L(X).
\end{equation}
Since $V_b(\x_i)=\int b(\y)|\x_i-\y|^{-1}\,\dd\nu(\y)$, the right-hand side equals $E(X)-\sum_iE_1(\x_i)-L(X)$, and Eq.~\eqref{eq:config_S} follows. Every term is finite, and $L(X)\ge0$ because $b\ge0$ and $\phi_i\ge0$.

\emph{Step~7: The average over $P$.} Since $V_{ee}<\infty$, the positions are distinct $P$-almost surely, so Eq.~\eqref{eq:config_S} holds $P$-almost surely. The functions $L$ and $R$ are nonnegative Borel functions of $X$. To see this, we use the lowest maximizing index for the cells. Away from the finitely many sites, each cell indicator is Borel in $(X,\y)$, and so are the gradients in the integrands. We extend the integrands by zero at the sites and the functions $L$ and $R$ by zero on configurations with coinciding positions, a set of $P$-measure zero. By Tonelli's theorem, $L$ and $R$ are then Borel. We need three facts.
\begin{itemize}
\item \emph{The mean of $E$.} By Lemma~\ref{lem:wave_identities}(ii), $V_b\le V_\rho$, so
\[
\Big\langle\sum_iV_b(\x_i)\Big\rangle=\int\rho\,V_b\,\dd\nu\le\int\rho\,V_\rho\,\dd\nu=2D[\rho]<\infty .
\]
With $D[\rho-b]=D[\rho]-\int\rho V_b\,\dd\nu+D[b]$, we obtain
\[
\langle E\rangle=V_{ee}-\int\rho\,V_b\,\dd\nu+D[b]=V_{ee}-D[\rho]+D[\rho-b].
\]
\item \emph{The mean of $E_1$.} We have $-E_1\ge0$, and by Tonelli's theorem, with $\Phi$ as in Eq.~\eqref{eq:trial},
\[
-\int\rho\,E_1\,\dd\nu=\int b\,\Phi\,\dd\nu+\frac16\int\rho(\x)\|\nabla w_\x\|_2^2\,\dd\nu(\x).
\]
\item \emph{Finiteness.} Both terms on the right are finite: $0\le\Phi\le V_\rho$, and by Lemma~\ref{lem:wave_identities}(iii)--(iv),
\[
\frac16\int\rho(\x)\|\nabla w_\x\|_2^2\,\dd\nu(\x)=\frac32\int_0^1f_0^2H\,\dd u\le\frac32I\int_0^1f_0^2u^{2/3}\,\dd u=\frac35I .
\]
\end{itemize}
Hence $L+R=E-\sum_iE_1(\x_i)$ is integrable, and the average of Eq.~\eqref{eq:config_S} is
\begin{equation}
V_{ee}-D[\rho]+D[\rho-b]=\int\rho\,E_1\,\dd\nu+\langle L\rangle+\langle R\rangle .
\end{equation}
This identity is Eq.~\eqref{eq:split} with
\[
U[\rho]=D[\rho-b]-\int\rho\,E_1\,\dd\nu=D[\rho-b]+\int b\,\Phi\,\dd\nu+\frac16\int\rho(\x)\|\nabla w_\x\|_2^2\,\dd\nu(\x),
\]
the expression in Eq.~\eqref{eq:trial}.
\end{proof}
\endgroup
\subsection{Derivatives of \texorpdfstring{$B(u)$}{B(u)} and the moment inequalities}
\label{sec:S1_moments}

In this section we compute the first three derivatives of the scalar energy $B(u)$. We express the flux integral $H$ and the derivative $B'$ as multiples of the first two moments of one positive function with respect to one measure, and we relate the next two moments to $B''$, $B'''$ and $\|Z'\|_2^2$, as in the display in the Idea below. From the Cauchy--Schwarz inequality between consecutive moments we then obtain a bound on the field derivative $\|Z'(u)\|_2^2$ and two bounds on the curvature of $B$ (Lemma~\ref{lem:moments}). We use the first of these bounds in Lemma~\ref{lem:var} and the third in Lemma~\ref{lem:mono}.

\emph{Idea.} The derivatives of $B$ are integrals over the observation points $\y$ of $q_u=1/r_u$, of the level background $S_u$, and of the mean density $\bar\rho(\y,r_u)$ on the level sphere [Eq.~\eqref{eq:B_derivs}]. In particular, $-B''=\frac29A_4\ge0$, so $B$ is concave. For the measure $\mu_u$ and the positive function $X$ defined in the proof, the moments $m_k=\int X^k\,\dd\mu_u$ satisfy
\begin{equation*}
m_0=H\le B,\qquad m_1=\frac32B',\qquad m_2=\frac94\big(-2B''-\|Z'\|_2^2\big),\qquad m_3\le\frac{27}{8}B'''.
\end{equation*}
From the Cauchy--Schwarz inequality between consecutive moments we obtain the three inequalities of Eq.~\eqref{eq:moment_bounds}. The first is a bound on $\|Z'(u)\|_2^2$, the rate of change of the scaled field with the charge level, by the single scalar $v(u)$, which vanishes for a constant density. In the rest of Section~\ref{sec:S1} we bound both $J_E$ and $\Var_{f_0}(Z)$ by integrals of $v$.

\begin{lemma}[Derivatives of $B$ and moment inequalities]
\label{lem:moments}
The scalar energy $B(u)$ in Eq.~\eqref{eq:B} is positive for $u>0$, twice continuously differentiable on $(0,\infty)$, constant on $[N,\infty)$, and three times continuously differentiable on $(0,N)$. For every $u\in(0,N)$, $B(u)$ equals $\int\rho\psi_u\,\dd\nu-\frac{1}{4}\|Z(u)\|_2^2$, the scaled field satisfies $Z'(u)=\frac{2}{3}\nabla q_u$, and
\begin{equation}
B'(u)=\frac{2}{3}\int q_u S_u\,\dd\nu,
\qquad
B''(u)=-\frac{2}{9}\int q_u^4\,\dd\nu = -\frac{2}{9}A_4(u),
\qquad
B'''(u)=\frac{8}{27}\int \frac{q_u^7}{\bar\rho(\y,r_u)}\,\dd\nu.
\label{eq:B_derivs}
\end{equation}
Setting $v(u) \mathrel{\coloneqq} -2B''(u)-B'(u)^2/B(u)$ for $u>0$, we have, for $u\in(0,N)$,
\begin{equation}
\|Z'(u)\|_2^2 \le v(u),
\qquad
\big(-2B''(u)-\|Z'(u)\|_2^2\big)^2\le B'(u)B'''(u),
\qquad
B'(u)^3 \le B(u)^2 B'''(u).
\label{eq:moment_bounds}
\end{equation}
In particular, $v(u)\ge 0$ on $(0,\infty)$, and $v=0$ on $[N,\infty)$.
\end{lemma}
{\raggedright\noindent\emph{Lean:} \texttt{C0.l7}, \texttt{C0.l9}, \texttt{C0.Y.l11\_of}, \texttt{C0.Y.l11a\_of}, \texttt{C0.Y.l11b\_of}, \texttt{C0.l12}.\par}

\begin{proof}
We prove the lemma in five steps. In Steps~1 and~2 we treat $B$ and the field $Z$, in Step~3 we compute $B''$ and $B'''$, and in Steps~4 and~5 we write $H$ and the derivatives of $B$ as moments and apply the Cauchy--Schwarz inequality.

\emph{Step 1: Positivity of $B$, constancy on $[N,\infty)$, and the derivative of $Z$.} Since $\rho>0$, we have $Q(\y,t)>0$ for every $t>0$, so the integrand of Eq.~\eqref{eq:B} is positive and $B(u)>0$ for every $u>0$. Since $Q<N$, the function $(Q-u)_+$ vanishes for $u\ge N$, so $B$ is constant on $[N,\infty)$. Fix $u\in(0,N)$. Since $\partial_u\min(Q,u)=\mathbf 1_{\{Q>u\}}=\mathbf 1_{\{t>r_u(\y)\}}$, differentiating the definition of $\psi_u$ [Lemma~\ref{lem:wave_identities}(ii)] in $u$, we obtain
\begin{equation}
\partial_u\psi_u(\y)=\frac23\int_{r_u(\y)}^\infty\frac{\dd t}{t^2}=\frac23\,q_u(\y),
\qquad\text{so}\qquad
Z'(u)=\nabla(\partial_u\psi_u)=\frac23\nabla q_u .
\label{eq:m_dpsi}
\end{equation}
This derivative exists in $L^2(\mathbb R^3,\dd\nu;\mathbb R^3)$, as we now explain. Fix a compact interval $[u_1,u_2]\subset(0,N)$. By Lemma~\ref{lem:decay}, with its constant $C_1$, we have, for every $u\in[u_1,u_2]$ and every $\y$,
\begin{equation}
q_u(\y)\le\frac{C_1}{1+|\y|},
\qquad
|\nabla q_u(\y)|\le q_u(\y)^2\le\frac{C_1^2}{(1+|\y|)^2}.
\label{eq:m_qmaj}
\end{equation}
So $\nabla q_u$ has a square-integrable majorant that does not depend on $u\in[u_1,u_2]$, and $u\mapsto Z(u)$ is continuously differentiable as a map into $L^2$.

\emph{Step 2: The first derivative and the identity for $B$.} The two expressions for $B'$ in Eqs.~\eqref{eq:B_derivs} and~\eqref{eq:Bprime_raw} are proved in Lemma~\ref{lem:wave_identities}(iii). We now differentiate the function $\int\rho\psi_u\,\dd\nu-\frac14\|Z(u)\|_2^2$ and compare the result with $B'$. By Lemma~\ref{lem:wave_identities}(ii), $-\nabla^2\psi_u=2(\rho-S_u)$. We integrate by parts against the test function $\chi(\cdot/M)\,\partial_u\psi_u$, with $\chi$ smooth, equal to $1$ on $B(\mathbf 0,1)$ and to $0$ outside $B(\mathbf 0,2)$. The gradient of $\chi(\cdot/M)$ is at most $\|\nabla\chi\|_\infty/M$ and vanishes outside the shell $M\le|\y|\le2M$. The volume of this shell is $7M^3$. With Eq.~\eqref{eq:m_qmaj}, the boundary term is therefore at most
\begin{equation}
\|\nabla\psi_u\|_2\,\Big\|\frac23\,q_u\nabla[\chi(\cdot/M)]\Big\|_2=O(M^{-1/2}),
\end{equation}
and it vanishes as $M\to\infty$. Hence
\begin{align}
\frac{\dd}{\dd u}\!\left(\int\rho\psi_u\,\dd\nu - \frac{1}{4}\|\nabla\psi_u\|_2^2\right)
&= \int\rho\,\partial_u\psi_u\,\dd\nu - \frac{1}{2}\int (-\nabla^2\psi_u)\,\partial_u\psi_u\,\dd\nu \nonumber\\
&= \int S_u\,\partial_u\psi_u\,\dd\nu
= \frac{2}{3}\int q_u S_u\,\dd\nu = B'(u).
\end{align}
The functions $B(u)$ and $\int\rho\psi_u\,\dd\nu-\frac14\|Z(u)\|_2^2$ have the same derivative on $(0,N)$, and both vanish as $u\downarrow 0$ by Lemma~\ref{lem:wave_identities}(ii) and~(iii). So they are equal on $(0,N)$.

\emph{Step 3: The second and third derivatives.} Fix $\y$ and $u\in(0,N)$. The integrand of $\int_{r_u}^\infty(Q-u)\,t^{-5}\,\dd t$ vanishes at the lower limit $t=r_u$, so the derivative of the integral equals the integral of the derivative of the integrand, and
\begin{equation}
\frac{\partial}{\partial u}\int_{r_u(\y)}^\infty\frac{Q(\y,t)-u}{t^5}\,\dd t=-\int_{r_u(\y)}^\infty\frac{\dd t}{t^5}=-\frac14\,q_u(\y)^4.
\end{equation}
Fix $u_1\in(0,N)$. Since $q_u$ decreases in $u$, this derivative is at most $\frac14q_{u_1}^4$ in absolute value for every $u\ge u_1$, and $q_{u_1}^4$ is integrable by Lemma~\ref{lem:decay}. Differentiating Eq.~\eqref{eq:Bprime_raw} under the integral sign, we obtain
\begin{equation}
B''(u) = -\frac{8}{9}\int\left(\int_{r_u(\y)}^\infty \frac{\dd t}{t^5}\right)\dd\nu = -\frac{2}{9}\int q_u^4\,\dd\nu = -\frac{2}{9}A_4(u).
\end{equation}

Next we extend $B'$ and $B''$ to $[N,\infty)$. As $u\uparrow N$, $r_u\to\infty$ pointwise. By dominated convergence with the majorant $q_{u_1}^4$, we obtain $A_4(u)\to0$. Since $(Q-u)_+$ decreases as $u$ increases, the integrand of Eq.~\eqref{eq:Bprime_raw} at $u_1$ is an integrable majorant for every $u\ge u_1$, and by dominated convergence $B'(u)\to0$. Hence $B'$ and $B''$ extend continuously by $0$ to $[N,\infty)$, where $B$ is constant, so $B$ is twice continuously differentiable on $(0,\infty)$.

For the third derivative, fix $u\in(0,N)$. By Lemma~\ref{lem:decay}, $\partial_u r_u=1/P(\y,r_u)$, and $P(\y,t)=3t^2\bar\rho(\y,t)$, so
\begin{equation}
\partial_u q_u=-\frac{\partial_u r_u}{r_u^2}=-\frac{q_u^4}{3\bar\rho(\y,r_u)}.
\end{equation}
By Lemma~\ref{lem:decay}, $q_u^7/\bar\rho(\y,r_u)$ has an integrable majorant that does not depend on $u$ in a compact subinterval of $(0,N)$. Differentiating the formula for $B''$ under the integral sign, we obtain
\begin{equation}
B'''(u) = -\frac{8}{9}\int q_u^3\,\partial_u q_u\,\dd\nu = \frac{8}{27}\int \frac{q_u^7}{\bar\rho(\y,r_u)}\,\dd\nu.
\end{equation}

\emph{Step 4: Moments.} Fix $u\in(0,N)$. Since $|\nabla r_u|=|\mathbf A|/P<1$ (Lemma~\ref{lem:decay}), we may define the nonnegative measure $\mu_u$ and the positive function $X$ by
\begin{equation}
\dd\mu_u(\y) \coloneqq r_u^2\,\bar\rho(\y,r_u)^2\,\big(1-|\nabla r_u|^2\big)\,\dd\nu(\y),
\qquad
X(\y) \coloneqq \frac{q_u(\y)^3}{\bar\rho(\y,r_u(\y))},
\end{equation}
with $r_u=r_u(\y)$, and the moments $m_k \coloneqq \int X^k\,\dd\mu_u$ for $k=0,1,2,3$. We use three facts. First, $|\nabla q_u|=q_u^2|\nabla r_u|$, and $Z'=\frac23\nabla q_u$ by Eq.~\eqref{eq:m_dpsi}, so
\begin{equation}
q_u^4\,|\nabla r_u|^2=|\nabla q_u|^2=\frac94\,|Z'(u)|^2 .
\end{equation}
Second, $S_u=\bar\rho(\y,r_u)(1-|\nabla r_u|^2)$ (Table~\ref{tab:notation}). Third, $0<1-|\nabla r_u|^2\le 1$. Multiplying out $X^k$ and the density of $\mu_u$, we obtain
\begin{align}
m_0 &= \int r_u^2\bar\rho^2(1-|\nabla r_u|^2)\,\dd\nu = H(u) \le B(u), \label{eq:m0}\\
m_1 &= \int q_u\bar\rho(1-|\nabla r_u|^2)\,\dd\nu = \int q_u S_u\,\dd\nu = \frac{3}{2}B'(u), \label{eq:m1}\\
m_2 &= \int q_u^4(1-|\nabla r_u|^2)\,\dd\nu = \int\big(q_u^4-|\nabla q_u|^2\big)\,\dd\nu = \frac{9}{4}\big(-2B''(u)-\|Z'(u)\|_2^2\big), \label{eq:m2}\\
m_3 &= \int \frac{q_u^7}{\bar\rho}(1-|\nabla r_u|^2)\,\dd\nu \le \int \frac{q_u^7}{\bar\rho}\,\dd\nu = \frac{27}{8}B'''(u). \label{eq:m3}
\end{align}
The reasons are as follows. In Eq.~\eqref{eq:m0}, the integral is the definition of $H(u)$, and $H\le B$ is the flux bound of Lemma~\ref{lem:wave_identities}(iii). In Eq.~\eqref{eq:m1}, we use the second fact and the formula for $B'$ in Eq.~\eqref{eq:B_derivs}. In Eq.~\eqref{eq:m2}, we use the first fact and $\int q_u^4\,\dd\nu=-\frac92B''$. In Eq.~\eqref{eq:m3}, we use the third fact and the formula for $B'''$.

\emph{Step 5: The Cauchy--Schwarz inequalities.} For $k=1,2$, the inequality $m_k^2\le m_{k-1}m_{k+1}$ is the Cauchy--Schwarz inequality for the functions $X^{(k-1)/2}$ and $X^{(k+1)/2}$ in $L^2(\mu_u)$. All four moments are nonnegative. For $k=1$, with Eqs.~\eqref{eq:m0}--\eqref{eq:m2}, we obtain
\begin{equation}
\frac{9}{4}B'^2 \le \frac{9}{4}B\big(-2B''-\|Z'\|_2^2\big),
\qquad\text{so}\qquad
\|Z'\|_2^2 \le -2B'' - \frac{B'^2}{B} = v.
\end{equation}
For $k=2$, with Eqs.~\eqref{eq:m1}--\eqref{eq:m3}, we obtain
\begin{equation}
\Big(\frac94\Big)^2\big(-2B''-\|Z'\|_2^2\big)^2\le\Big(\frac32B'\Big)\Big(\frac{27}{8}B'''\Big),
\qquad\text{so}\qquad
\big(-2B''-\|Z'\|_2^2\big)^2\le B'B''' .
\end{equation}
Combining the two cases, we obtain $m_1^4\le m_0^2m_2^2\le m_0^2m_1m_3$. The integrand of the first expression in Eq.~\eqref{eq:Bprime_raw} is positive for $t>r_u$, so $m_1=\frac32B'>0$, and dividing by $m_1$ we obtain $m_1^3\le m_0^2m_3$. With Eqs.~\eqref{eq:m0}, \eqref{eq:m1} and~\eqref{eq:m3}, this inequality becomes
\begin{equation}
\frac{27}{8}B'^3 \le \frac{27}{8}B^2B''',
\qquad\text{so}\qquad
B'^3 \le B^2 B''' .
\end{equation}
These are the three inequalities of Eq.~\eqref{eq:moment_bounds}. By the first of them, $v\ge\|Z'\|_2^2\ge0$ on $(0,N)$. On $[N,\infty)$ we have $B'=B''=0$ (Step~3), so $v=0$ there.
\end{proof}

\subsection{Monotonicity of \texorpdfstring{$v(u)/u^{2/3}$}{v(u)/u\^{}(2/3)}}
\label{sec:S1_mono}

In this section we set $\varphi(u)\coloneqq B(u)^{3/2}$ and use the first inequality of Eq.~\eqref{eq:moment_bounds} to obtain $\varphi''\le0$ and the third to obtain $(\varphi''/\varphi)'\ge0$. These properties hold for every density that satisfies the standing hypothesis.

\begin{figure}[tbp]
\centering
\includegraphics[width=\textwidth]{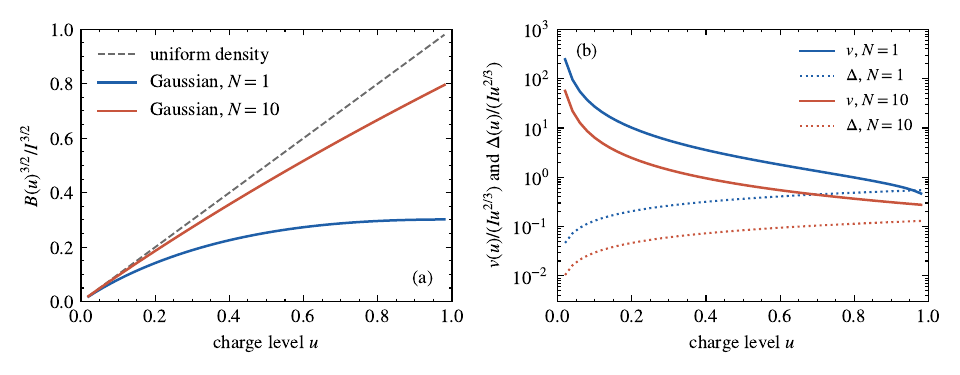}
\caption{We plot $B^{3/2}/I^{3/2}$ in (a) and two scaled quantities in (b) for spherically symmetric Gaussian densities with $N=1$ and $N=10$ (normalized coordinates; $B/I$ is independent of the width of the Gaussian). (a)~The normalized scalar energy to the power $3/2$ is concave by Lemma~\ref{lem:mono}, Step~1. By Jensen's inequality it lies below $u$, the value for a constant density (dashed line). (b)~The scaled curvature $v(u)/(Iu^{2/3})$ (solid lines) is nonincreasing by Lemma~\ref{lem:mono}. The scaled deficit $\Delta(u)/(Iu^{2/3})$ (dotted lines) is nondecreasing by the proof of Lemma~\ref{lem:A4}. We computed the curves by quadrature from Eq.~\eqref{eq:B}, Eq.~\eqref{eq:Bprime_raw} and $B''=-\frac29A_4$ (script \texttt{figS1.py}), with observation points out to $|\y|=2000$. The curves are not used in the proofs.}
\label{fig:B32}
\end{figure}

\emph{Idea.} For a constant density, $\varphi=B^{3/2}=I^{3/2}u$ is linear in $u$ and $v=0$. For a varying density, $\varphi$ is concave, and $v=-\frac43B^{-1/2}\varphi''$ is a measure of its downward curvature [Fig.~\ref{fig:B32}(a)]. In Lemma~\ref{lem:mono} we prove that $v(u)/u^{2/3}$ does not increase with $u$ [Fig.~\ref{fig:B32}(b)]. With this property, in Proposition~\ref{prop:T1} we compare the weights of $J_E$ and of $\Var_{f_0}(Z)$ only on the intervals $[0,a]$, instead of at every $u$.

\begin{lemma}[Monotonicity from $\varphi=B^{3/2}$]
\label{lem:mono}
On $(0,1]$, $v(u)/u^{2/3}$ is nonnegative and nonincreasing.
\end{lemma}
{\raggedright\noindent\emph{Lean:} \texttt{C0.l11c}.\par}

\begin{proof}
We write $v/u^{2/3}$ as a product of powers of $-\varphi''/\varphi$ and $\varphi/u$ and prove that both factors are nonnegative and nonincreasing. Throughout, $u\in(0,1)$; since $N\ge1$, Lemma~\ref{lem:moments} holds on this interval.

\emph{Step 1: The derivatives of $\varphi$.} Differentiating $\varphi=B^{3/2}$ three times and using the definition of $v$, we obtain
\begin{align}
\varphi' &= \frac{3}{2}B^{1/2}B', \\
\varphi'' &= \frac{3}{4}B^{-1/2}\big(2BB''+B'^2\big) = -\frac{3}{4}B^{1/2}v \le 0, \label{eq:phi2}\\
\varphi''' &= \frac{3}{8}B^{-3/2}\big(4B^2 B''' + 6BB'B'' - B'^3\big).
\end{align}
The inequality in Eq.~\eqref{eq:phi2} holds because $v\ge0$ (Lemma~\ref{lem:moments}).

\emph{Step 2: The factor $-\varphi''/\varphi$ is nonincreasing.} In the combination $\varphi\varphi'''-\varphi'\varphi''$, the terms with $BB'B''$ cancel. By the third inequality of Eq.~\eqref{eq:moment_bounds}, $B^2B'''\ge B'^3$, and we obtain
\begin{equation}
\varphi\varphi''' - \varphi'\varphi''
= \frac{3}{8}\big(4B^2 B''' + 6BB'B'' - B'^3\big) - \frac{9}{8}\big(2BB'B'' + B'^3\big)
= \frac{3}{2}\big(B^2 B''' - B'^3\big) \ge 0.
\end{equation}
Since $(\varphi''/\varphi)'=(\varphi\varphi'''-\varphi'\varphi'')/\varphi^2$ and $\varphi>0$, we have $(\varphi''/\varphi)'\ge0$. So $-\varphi''/\varphi$, which is nonnegative by Eq.~\eqref{eq:phi2}, is nonincreasing.

\emph{Step 3: The factor $\varphi/u$ is nonincreasing.} Since $\varphi''\le0$, we have
\begin{equation}
\big(u\varphi'-\varphi\big)' = u\varphi''\le 0 .
\end{equation}
The function $B$ is concave, because $B''=-\frac29A_4\le0$ (Lemma~\ref{lem:moments}), and $B(0^+)=0$ [Lemma~\ref{lem:wave_identities}(iii)], so $0\le uB'(u)\le B(u)$; hence $0\le u\varphi'(u)\le\frac32\varphi(u)$, and $u\varphi'-\varphi\to0$ as $u\downarrow0$. So $u\varphi'-\varphi\le0$ on $(0,1)$, and $(\varphi/u)'=(u\varphi'-\varphi)/u^2\le 0$.

\emph{Step 4: Conclusion.} Solving Eq.~\eqref{eq:phi2} for $v$ and dividing by $u^{2/3}$, we obtain
\begin{equation}
\frac{v(u)}{u^{2/3}} = \frac{4}{3}\left(-\frac{\varphi''(u)}{\varphi(u)}\right)\left(\frac{\varphi(u)}{u}\right)^{2/3}.
\label{eq:v_mono}
\end{equation}
By Steps~2 and~3, both factors in parentheses are nonnegative and nonincreasing, so $v(u)/u^{2/3}$ is nonnegative and nonincreasing on $(0,1)$. Since $v$ is continuous on $(0,\infty)$ (Lemma~\ref{lem:moments}), the same holds on $(0,1]$.
\end{proof}

\subsection{Lower bound on the averaging decrease \texorpdfstring{$J_E$}{J\_E}}
\label{sec:S1_JE}

In this section we bound $J_E$ from below by an integral of $v$ with an explicit polynomial weight $W$ that does not depend on $\rho$. We obtain the bound by integrating a second-order differential inequality for $\Delta(u)/u^{2/3}$ with right-hand side $\frac12u^{4/3}v(u)$.

\emph{Idea.} The scaled averaging decrease $D_0(u)=\Delta(u)/u^{2/3}$ satisfies the differential inequality $(u^2D_0')'\ge\frac12u^{4/3}v(u)$ [Eq.~\eqref{eq:u2D_diff}], in which $v\ge0$. Integrating the inequality twice with respect to $u$, we bound $D_0$, and hence $\Delta$, from below by an integral of $v$. Integrating against the weight of $J_E$, we bound $J_E$ from below by $\frac38\int_0^1Wv\,\dd u$.

\begin{lemma}[Weighted lower bound on $J_E$]
\label{lem:JE}
For $u\in[0,1]$ put $z=u^{1/3}$ and $W(z^3) \mathrel{\coloneqq} \frac{3}{20}\,z(1-z)^3(8+9z+3z^2)$. The four estimates are as follows.
\begin{enumerate}
\item[(i)] The averaging decrease satisfies $\displaystyle J_E \ge \frac{3}{8}\int_0^1 W(u)\,v(u)\,\dd u$.\hfill\refstepcounter{equation}(\theequation)\label{eq:deficit}
\item[(ii)] At each $u>0$ the deficit satisfies $\Delta(u)\ge\frac{u^{2/3}}{2}\int_0^ut^{1/3}(1-t/u)\,v(t)\,\dd t$.
\item[(iii)] The weighted integral satisfies $\int_0^1 u^{1/3}v(u)\,\dd u\le4I$.
\item[(iv)] The weight satisfies $0\le W(u)\le\frac65u^{1/3}$ on $[0,1]$.
\end{enumerate}
\end{lemma}
{\raggedright\noindent\emph{Lean:} \texttt{C0.Z.l16\_of} (with $v$ set to zero for charge levels above one; Section~\ref{sec:S3}, difference~(a)).\par}

\begin{proof}
We prove the differential inequality first (Steps~1 and~2), then parts~(ii), (iii), (i) and~(iv) in this order (Steps~3--6).

\emph{Step 1: A differential inequality.} For $u>0$ set
\begin{equation}
D_0(u) \coloneqq{} \frac{\Delta(u)}{u^{2/3}} = I - B(u)\,u^{-2/3},
\qquad\text{so}\qquad
u^2 D_0'(u) = -u^{4/3}B'(u) + \frac{2}{3}u^{1/3}B(u).
\end{equation}
Differentiating once more and completing the square with $v=-2B''-B'^2/B$, we obtain
\begin{align}
\big(u^2 D_0'(u)\big)'
&= -u^{4/3}B'' - \frac{2}{3}u^{1/3}B' + \frac{2}{9}u^{-2/3}B \nonumber\\
&= \frac{1}{2}u^{4/3}\left[v(u) + \left(\frac{B'(u)}{\sqrt{B(u)}} - \frac{2\sqrt{B(u)}}{3u}\right)^2\right]
\ge \frac{1}{2}u^{4/3}v(u).
\label{eq:u2D_diff}
\end{align}
Equation~\eqref{eq:u2D_diff} holds for every $u>0$, because $B$ is twice continuously differentiable on $(0,\infty)$ and $v\ge0$ there (Lemma~\ref{lem:moments}).

\emph{Step 2: Behaviour at $u=0$.} The function $B$ is concave with $B(0^+)=0$ (Lemmas~\ref{lem:moments} and~\ref{lem:wave_identities}(iii)), and $B(u)\le Iu^{2/3}$ by Jensen's inequality [Lemma~\ref{lem:wave_identities}(iii)]. So
\begin{equation}
0\le uB'(u)\le B(u)\le Iu^{2/3},
\end{equation}
and hence
\begin{equation}
\big|u^2D_0'(u)\big|\le u^{1/3}\,uB'(u)+\frac23u^{1/3}B(u)\le\frac53u^{1/3}B(u)\le\frac53Iu .
\end{equation}
In particular, $u^2D_0'(u)\to0$ as $u\downarrow0$. In addition, $D_0(u)\ge0$ for every $u>0$, by the same Jensen bound.

\emph{Step 3: Part~(ii).} Let $0<\varepsilon<s$. We integrate Eq.~\eqref{eq:u2D_diff} from $\varepsilon$ to $s$ and let $\varepsilon\downarrow0$. By Step~2 and monotone convergence (the integrand $t^{4/3}v(t)$ is nonnegative), we obtain
\begin{equation}
s^2D_0'(s)\ge\frac12\int_0^st^{4/3}v(t)\,\dd t .
\end{equation}
We divide by $s^2$ and integrate over $s$ from $\varepsilon$ to $u$. Since $D_0(\varepsilon)\ge0$ (Step~2), we have $D_0(u)\ge D_0(u)-D_0(\varepsilon)$. Letting $\varepsilon\downarrow0$ by monotone convergence and exchanging the order of integration by Tonelli's theorem, we obtain, for every $u>0$,
\begin{equation}
\frac{\Delta(u)}{u^{2/3}}
\ge \frac{1}{2}\int_0^u \frac{\dd s}{s^2}\int_0^s t^{4/3}v(t)\,\dd t
= \frac{1}{2}\int_0^u t^{4/3}v(t)\left(\frac{1}{t}-\frac{1}{u}\right)\dd t
= \frac{1}{2}\int_0^u t^{1/3}\left(1-\frac{t}{u}\right)v(t)\,\dd t.
\label{eq:Delta_v}
\end{equation}
Multiplying by $u^{2/3}$, we obtain part~(ii).

\emph{Step 4: Part~(iii).} We evaluate Eq.~\eqref{eq:Delta_v} at $u=2$. Since $B\ge0$, we have $D_0(2)\le I$. For $0\le t\le1$ we have $1-t/2\ge\frac12$, and $v\ge0$, so we may drop the integral over $(1,2)$, and we obtain
\begin{equation}
I\ge D_0(2)\ge\frac12\int_0^1t^{1/3}\Big(1-\frac t2\Big)v(t)\,\dd t\ge\frac14\int_0^1t^{1/3}v(t)\,\dd t .
\end{equation}

\emph{Step 5: Part~(i) and the formula for $W$.} For $0\le t\le1$ define
\begin{equation}
W(t) \coloneqq{} 2t^{1/3}\int_t^1\big(f_0(u)+f_0(u)^2\big)\,u^{2/3}\left(1-\frac{t}{u}\right)\dd u.
\end{equation}
We substitute part~(ii) into $J_E=\frac{3}{2}\int_0^1(f_0+f_0^2)\Delta(u)\,\dd u$ and exchange the integrals over $u$ and $t$ by Tonelli's theorem, since all integrands are nonnegative. We obtain
\begin{equation}
J_E\ge\frac34\int_0^1 v(t)\,t^{1/3}\int_t^1\big(f_0(u)+f_0(u)^2\big)\,u^{2/3}\Big(1-\frac tu\Big)\dd u\,\dd t
=\frac38\int_0^1W(t)\,v(t)\,\dd t .
\end{equation}
This inequality is Eq.~\eqref{eq:deficit}. It remains to show that this $W$ agrees with the polynomial in the statement. Since $f_0(u)+f_0(u)^2 = \frac{1}{4}(u^{-4/3}-1)$, the integrand is $\frac{1}{4}(u^{-2/3}-u^{2/3}-tu^{-5/3}+tu^{-1/3})$. Integrating from $u=t=z^3$ to $u=1$, we obtain
\begin{align}
W(z^3) &= \frac{z}{2}\left[3u^{1/3}-\frac{3}{5}u^{5/3}+\frac{3}{2}z^3 u^{-2/3}+\frac{3}{2}z^3 u^{2/3}\right]_{u=z^3}^{u=1} \nonumber\\
&= \frac{z}{2}\left(\frac{12}{5}-\frac{9}{2}z+3z^3-\frac{9}{10}z^5\right)
= \frac{3}{20}\,z(1-z)^3(8+9z+3z^2).
\end{align}

\emph{Step 6: Part~(iv).} The derivative of $(1-z)^3(8+9z+3z^2)$ is $-15(1-z)^2(1+z)^2\le0$. So on $[0,1]$ this factor decreases from $8$ to $0$, and
\begin{equation}
0\le W(z^3)\le\frac{3}{20}\cdot8z=\frac65z .
\end{equation}
\end{proof}

\subsection{Upper bound on the field variance \texorpdfstring{$\Var_{f_0}(Z)$}{Var(Z)}}
\label{sec:S1_var}

In this section we bound $\Var_{f_0}(Z)$ from above by an integral of the same function $v$. We compare every field $Z(u)$ with the field $Z(u_*)$ at one reference level and apply the Cauchy--Schwarz inequality with a weight $T'(u)$, which we choose in Proposition~\ref{prop:T1}.

\emph{Idea.} The variance of the fields $Z(u)$ over the levels is at most their mean squared distance from the field $Z(u_*)$ at one reference level. Each difference $Z(u)-Z(u_*)$ is an integral of $Z'$ over the levels, and $\|Z'\|_2^2\le v$ (Lemma~\ref{lem:moments}). With the Cauchy--Schwarz inequality and a free increasing coordinate $T(u)$, we obtain a bound $\int_0^1\mathcal Kv\,\dd u$, with a weight $\mathcal K$ that depends only on $T$.

\begin{lemma}[Weighted single-reference variance bound]
\label{lem:var}
Let $T\colon[0,1]\to\mathbb R$ be strictly increasing and $C^1$ on $(0,1)$ with $T'>0$, and let $\mu=\int_0^1 T(s)f_0(s)\,\dd s$. Define, for $0<u<1$,
\begin{equation}
\mathcal K(u) \mathrel{\coloneqq} \frac{1}{T'(u)}\int_0^u [\mu-T(s)]f_0(s)\,\dd s = \frac{1}{T'(u)}\int_u^1 [T(s)-\mu]f_0(s)\,\dd s \ge 0.
\label{eq:K_def}
\end{equation}
Then
\begin{equation}
\Var_{f_0}(Z) \le \int_0^1 \mathcal K(u)\,\|Z'(u)\|_2^2\,\dd u \le \int_0^1 \mathcal K(u)\,v(u)\,\dd u.
\label{eq:var_K}
\end{equation}
The two integrals on the right are taken in $[0,\infty]$; for $T(u)=u^2$, for example, both can be infinite.
\end{lemma}
{\raggedright\noindent\emph{Lean:} \texttt{C0.l17}, \texttt{C0.l12} ($T$ of class $C^1$ on the closed interval; Section~\ref{sec:S3}, difference~(b)).\par}

\begin{proof}
We prove the lemma in four steps.

\emph{Step 1: Reduction to one reference level.} Since $\int_0^1f_0\,\dd s=1$, we have $\int_0^1[T(s)-\mu]f_0(s)\,\dd s=0$. Since $f_0>0$ on $(0,1)$ and $T$ is strictly increasing, the function $T-\mu$ has both positive and negative values on $(0,1)$. Indeed, if $T-\mu$ had one sign, then, since its integral against $f_0$ vanishes, $T=\mu$ would hold almost everywhere on $(0,1)$. Since $T$ is continuous on $(0,1)$, by the intermediate value theorem and strict monotonicity there is exactly one $u_*\in(0,1)$ with $T(u_*)=\mu$. Let $\bar Z=\int_0^1 f_0 Z\,\dd u$. For every fixed $Y\in L^2(\mathbb R^3,\dd\nu;\mathbb R^3)$, independent of $u$, we expand the square about $\bar Z$, use $\int_0^1f_0\,\dd u=1$, and obtain
\begin{equation}
\int_0^1 f_0(u)\|Z(u)-Y\|_2^2\,\dd u=\Var_{f_0}(Z)+\|\bar Z-Y\|_2^2 .
\end{equation} Taking $Y=Z(u_*)$, we obtain
\begin{equation}
\Var_{f_0}(Z)\le \int_0^1 f_0(u)\|Z(u)-Z(u_*)\|_2^2\,\dd u .
\label{eq:m_var_ref}
\end{equation}

\emph{Step 2: Integrability of $Z'$.} By $\|Z'(u)\|_2\le v(u)^{1/2}$ (Lemma~\ref{lem:moments}), the Cauchy--Schwarz inequality, $\int_0^1u^{-1/3}\,\dd u=\frac32$ and Lemma~\ref{lem:JE}(iii), we have
\begin{equation}
\int_0^1\|Z'(u)\|_2\,\dd u\le\left(\int_0^1u^{-1/3}\,\dd u\right)^{1/2}\left(\int_0^1u^{1/3}v(u)\,\dd u\right)^{1/2}\le(6I)^{1/2}.
\end{equation}
So $Z'$ is integrable as an $L^2$-valued function on $(0,1)$, and $Z(u)-Z(u_*)=\int_{u_*}^u Z'(s)\,\dd s$ for every $u\in(0,1)$.

\emph{Step 3: The Cauchy--Schwarz inequality with weight $T'$.} Writing $Z'=(T')^{1/2}\,(T')^{-1/2}Z'$ and applying the Cauchy--Schwarz inequality to the integral of Step~2, we obtain, for every $u\in(0,1)$,
\begin{equation}
\|Z(u)-Z(u_*)\|_2^2
\le \left|\int_{u_*}^u T'(s)\,\dd s\right|\left|\int_{u_*}^u \frac{\|Z'(s)\|_2^2}{T'(s)}\,\dd s\right|
= |T(u)-\mu|\left|\int_{u_*}^u \frac{\|Z'(s)\|_2^2}{T'(s)}\,\dd s\right|.
\end{equation}

\emph{Step 4: Exchange of the integrals.} We multiply by $f_0(u)$, integrate over $u\in(0,1)$, and use Eq.~\eqref{eq:m_var_ref}. All integrands are nonnegative, so by Tonelli's theorem we may exchange the integrals over $u$ and $s$ separately on the regions $u<s<u_*$ and $u_*<s<u$. In the resulting integral over $s$, the factor of $\|Z'(s)\|_2^2$ is $\int_0^s[\mu-T(u)]f_0(u)\,\dd u/T'(s)$ for $s<u_*$ and $\int_s^1[T(u)-\mu]f_0(u)\,\dd u/T'(s)$ for $s>u_*$. These two expressions are the two forms of $\mathcal K(s)$ in Eq.~\eqref{eq:K_def}, which agree because $\int_0^1[\mu-T(u)]f_0(u)\,\dd u=0$. We obtain
\begin{equation}
\Var_{f_0}(Z)\le\int_0^1 \mathcal K(s)\,\|Z'(s)\|_2^2\,\dd s .
\end{equation}
The weight $\mathcal K$ is nonnegative, because $\mu-T(s)\ge 0$ for $s\le u_*$ (first form) and $T(s)-\mu\ge 0$ for $s\ge u_*$ (second form). The second inequality in Eq.~\eqref{eq:var_K} follows from $\|Z'\|_2^2\le v$ (Lemma~\ref{lem:moments}).
\end{proof}

\subsection{Superposition reduction and Theorem~1 with remainder}
\label{sec:S1_check}

In this section we combine Lemmas~\ref{lem:JE} and~\ref{lem:var} and prove Theorem~1 for smooth densities, with the remainder $\frac1{200}J_E$ that we use in Section~\ref{sec:S2}.

\emph{Idea.} By Lemmas~\ref{lem:JE} and~\ref{lem:var} we bound $J_E$ from below and $\frac38\Var_{f_0}(Z)$ from above by integrals of the same function $v$, with the explicit weights $\frac38W$ and $\frac38\mathcal K$. Near $u=1$ the weight $\mathcal K(u)$ exceeds $\alpha W(u)$, so the two weights cannot be compared pointwise. Since $v(u)/u^{2/3}$ is nonincreasing (Lemma~\ref{lem:mono}), we reduce the comparison of the two integrals for every density to a comparison of the weights on the intervals $[0,a]$. This comparison is an inequality between explicit functions of one variable, which we prove in exact rational arithmetic.

\begin{proposition}[Scalar comparison at $\alpha=199/200$ and Theorem~1 for smooth densities]
\label{prop:T1}
Let $\rho\in\mathcal S(\mathbb R^3)$ be strictly positive with $N\ge 1$. With $\alpha=199/200$,
\begin{equation}
\frac{3}{8}\Var_{f_0}(Z) \le \alpha\,J_E,
\qquad
U[\rho] \le \frac{9}{10}I - \frac{1}{200}J_E.
\label{eq:S1_final}
\end{equation}
For any position law with this marginal and finite $V_{ee}$, it follows that $D[\rho]-V_{ee}\le\frac{9}{10}I$ in normalized coordinates (Theorem~1 for smooth densities).
\end{proposition}
{\raggedright\noindent\emph{Lean:} \texttt{C0.Z.coordinateCert}, \texttt{T2.A.l2Certificate}, \texttt{T2.A.reserves}, \texttt{LiebOxford.smooth\_C0\_raw} (private).\par}

\begin{proof}
We choose the coordinate $T$ of Lemma~\ref{lem:var} (Step~1), reduce the first inequality of Eq.~\eqref{eq:S1_final} to a one-variable inequality (Step~2), prove that inequality on two intervals (Steps~3 and~4), and conclude (Step~5).

\emph{Step 1: Choice of the coordinate.} In Lemma~\ref{lem:var} we choose
\begin{equation}
T(u) =
\begin{cases}
\dfrac{u}{12}, & 0\le u \le \dfrac{1}{64},\\[8pt]
\dfrac{1}{3072}+\dfrac{u^{4/3}}{4}, & \dfrac{1}{64}\le u\le 1.
\end{cases}
\end{equation}
At $u=1/64$, that is, at $z=u^{1/3}=1/4$, both pieces equal $1/768$ and both derivatives equal $1/12$. So $T$ is strictly increasing and $C^1$, with
\begin{equation}
T'(u)=\frac1{12}\quad\text{on }\Big(0,\frac1{64}\Big],
\qquad
T'(u)=\frac{u^{1/3}}{3}\quad\text{on }\Big[\frac1{64},1\Big].
\end{equation}
With the substitution $s=w^3$, for which $f_0(s)\,\dd s = \frac{3}{2}(1-w^2)\,\dd w$, we obtain by direct integration
\begin{equation}
\mu = \int_0^{1/4}\frac{w^3}{8}(1-w^2)\,\dd w
      + \int_{1/4}^1\left(\frac{1}{3072}+\frac{w^4}{4}\right)\frac{3}{2}(1-w^2)\,\dd w
    = \frac{149197}{6881280} \simeq 0.0216816.
\end{equation}

\emph{Step 2: Reduction to the intervals $[0,a]$.} By Lemma~\ref{lem:JE}(i), $\alpha J_E\ge\frac38\int_0^1\alpha Wv\,\dd u$, and by Lemma~\ref{lem:var}, $\frac38\Var_{f_0}(Z)\le\frac38\int_0^1\mathcal Kv\,\dd u$. So the first inequality of Eq.~\eqref{eq:S1_final} follows once we show
\begin{equation}
\int_0^1\big(\alpha W(u)-\mathcal K(u)\big)\,v(u)\,\dd u\ge 0 .
\label{eq:m_target}
\end{equation}
Set $\tilde v(u)\coloneqq v(u)/u^{2/3}$, which is nonnegative and nonincreasing on $(0,1]$ by Lemma~\ref{lem:mono}. We write $\tilde v$ as an integral over its superlevel sets,
\begin{equation}
\tilde v(u)=\int_0^\infty\mathbf 1_{\{\tilde v(u)>\lambda\}}\,\dd\lambda .
\end{equation}
Since $\tilde v$ is nonincreasing, each superlevel set $\{u\in(0,1]:\tilde v(u)>\lambda\}$ is empty or agrees up to endpoints with $(0,a_\lambda)$, with $a_\lambda\in[0,1]$ and $a_\lambda=0$ in the empty case. To exchange the integrals over $u$ and $\lambda$ in Eq.~\eqref{eq:m_target} by Fubini's theorem, we use the bound
\begin{equation}
\big|\alpha W(u)-\mathcal K(u)\big|\le48\,u^{1/3}\qquad\text{for every }u\in(0,1],
\label{eq:m_48}
\end{equation}
together with $\int_0^1u^{1/3}v\,\dd u\le4I<\infty$ (Lemma~\ref{lem:JE}(iii)). Equation~\eqref{eq:m_48} holds for three reasons: $0\le\alpha W(u)\le\frac65u^{1/3}$ by Lemma~\ref{lem:JE}(iv); $0\le\mathcal K(u)\le18\mu u^{1/3}$ on $(0,1/64]$, as we show in Step~3; and $0\le\mathcal K(u)\le12\le48u^{1/3}$ on $[1/64,1]$, because $T'\ge1/12$ there, $|T-\mu|\le1$ (since $0\le T\le T(1)=769/3072<1$ and $0<\mu<1$), and $\int_0^1f_0\,\dd s=1$. Since $\alpha W$ and $\mathcal K$ are both nonnegative, $|\alpha W-\mathcal K|$ is at most the larger of the two, and $12\le48u^{1/3}$ for $u\ge1/64$. After the exchange, Eq.~\eqref{eq:m_target} follows from
\begin{equation}
\Psi(a) \coloneqq \int_0^a \big(\alpha W(u)-\mathcal K(u)\big)\,u^{2/3}\,\dd u > 0
\qquad\text{for all }0<a\le 1,
\label{eq:Psi}
\end{equation}
since after the exchange the left-hand side of Eq.~\eqref{eq:m_target} equals $\int_0^\infty\Psi(a_\lambda)\,\dd\lambda$ with $\Psi(0)=0$.
To prove Eq.~\eqref{eq:Psi}, we change variables to $z=a^{1/3}\in(0,1]$ and set $p(z)\coloneqq\Psi(z^3)$. Then $p(0)=0$, and, with $u=s^3$ and $u^{2/3}\,\dd u = 3s^4\,\dd s$,
\begin{equation}
p'(z)=3z^4\big(\alpha W(z^3)-\mathcal K(z^3)\big).
\end{equation}

\emph{Step 3: The interval $0<z\le 1/4$.} The factor $(1-z)^3(8+9z+3z^2)$ is decreasing (Step~6 of the proof of Lemma~\ref{lem:JE}). So on $[0,1/4]$ it is at least its value at $z=1/4$,
\begin{equation}
\Big(\frac34\Big)^3\Big(8+\frac94+\frac3{16}\Big)=\frac{4509}{1024}>4,
\qquad\text{and hence}\qquad
\alpha W(z^3)\ge\frac{3\alpha}{5}\,z .
\end{equation}
For $z^3\le1/64$ we have $T'(z^3)=1/12$ and $T\ge 0$, so, by the first form in Eq.~\eqref{eq:K_def},
\begin{equation}
\mathcal K(z^3)\le 12\mu\int_0^{z^3}f_0(s)\,\dd s=12\int_0^z \frac{3}{2}\mu(1-w^2)\,\dd w \le 18\mu z .
\end{equation}
In exact arithmetic,
\begin{equation}
\frac{3\alpha}{5} = \frac{597}{1000} = 0.597
> 18\mu = \frac{447591}{1146880} \simeq 0.39027,
\end{equation}
so $p'(z)>0$ on $(0,1/4]$, and in particular $p(z)>0$ on $(0,1/4]$.

\emph{Step 4: The interval $1/4\le z\le 1$.} Here $T'(z^3)=z/3$, so, by the second form in Eq.~\eqref{eq:K_def},
\begin{equation}
\mathcal K(z^3) = \frac{3}{z}\int_z^1\left(\frac{1}{3072}-\mu+\frac{w^4}{4}\right)\frac{3}{2}(1-w^2)\,\dd w .
\end{equation}
This function vanishes to order $(1-z)^2$ at $z=1$. We write $p'(z)=3z^4(1-z)^2 R_*(z)$ with the explicit Laurent polynomial
\begin{equation}
R_*(z) = -\frac{499}{2293760\,z} - \frac{442867}{4587520} + \frac{876}{875}z - \frac{3021}{28000}z^2 - \frac{17037}{14000}z^3 - \frac{17037}{28000}z^4.
\end{equation}
Its second derivative is negative on $[1/4,1]$, because
\begin{equation}
R_*''(z) = -\frac{499}{1146880\,z^3} - \frac{3021}{14000} - \frac{51111}{7000}\,z(1+z) < 0.
\label{eq:concavity}
\end{equation}
So $R_*$ is strictly concave on $[1/4,1]$. At the endpoints,
\begin{equation}
R_*(1/4)=\frac{14306589}{114688000}>0,
\qquad
R_*(1)=-\frac{4720089}{4587520}<0 .
\end{equation}
A concave function that is positive at $1/4$ and vanishes at some $z_0\in(1/4,1)$ is negative on $(z_0,1]$, so $R_*$ changes sign exactly once, from positive to negative. Hence $p$ increases and then decreases on $[1/4,1]$, and its minimum on $[1/4,1]$ is attained at an endpoint. By direct rational integration,
\begin{equation}
p(1/4)=\frac{7048206309}{165356240896000}>0,
\qquad
p(1) = \frac{217133139}{46299747450880} > 0 .
\end{equation}

\emph{Step 5: Conclusion.} By Steps~3 and~4, $p(z)>0$ for every $z\in(0,1]$, which is Eq.~\eqref{eq:Psi}. By Step~2, the first inequality of Eq.~\eqref{eq:S1_final} holds. Substituting it into Eq.~\eqref{eq:S1_start}, we obtain
\begin{equation}
U[\rho]\le\frac9{10}I-J_E+\alpha J_E=\frac9{10}I-\frac1{200}J_E ,
\end{equation}
the second inequality of Eq.~\eqref{eq:S1_final}. Combining it with Eq.~\eqref{eq:split}, dropping $\langle L\rangle,\langle R\rangle\ge 0$, and using $J_E\ge0$, we obtain $D[\rho]-V_{ee}\le\frac{9}{10}I$. The additive inequality also holds when $V_{ee}=+\infty$.
\end{proof}

% ============================================================================
\section{Overlap, packing, radial averaging, and closure to general states (Theorem~2)}
\label{sec:S2}
% ============================================================================

To prove Theorem~2, we show that the three nonnegative quantities subtracted from $\frac{9}{10}I$ in Eq.~\eqref{eq:S2_master} below cannot all be small at the same time, for any $N\ge 1$ and any smooth density $\rho$. We then extend the resulting uniform bound to every fixed-$N$ probability law and every quantum state. The section has two parts.
\begin{itemize}
\item In Sections~\ref{sec:S2_split}--\ref{sec:S2_gap} we prove the theorem for smooth densities (Proposition~\ref{prop:T2_smooth}) through six lemmas. In the formal development we use the same estimates and constants.
\item In Section~\ref{sec:S2_closure} we prove the extension to general states (Theorem~\ref{thm:closure}).
\end{itemize}
From Section~\ref{sec:S1} we use only Proposition~\ref{prop:T1}, Lemma~\ref{lem:wave_identities}(iii) for $B(x)\le Ix^{2/3}$, and Lemmas~\ref{lem:decay}, \ref{lem:config}, \ref{lem:moments}, \ref{lem:mono}, and~\ref{lem:JE}.

\begin{figure}[tbp]
\centering
\begin{tikzpicture}[font=\footnotesize,
  box/.style={draw, rounded corners=1.5pt, align=center, inner sep=3pt, text width=#1}, box/.default=3.4cm,
  arr/.style={-{Stealth[length=4pt]}, line width=0.5pt}]
\node[box] (S10) at (0,0) {Lemma~\ref{lem:occ}: $L$ and double occupation\\[-1pt]{\scriptsize\ttfamily T2O.LO.occupancy}};
\node[box] (S11) at (3.9,0) {Lemma~\ref{lem:packing}: Blichfeldt's weight\\[-1pt]{\scriptsize\ttfamily T2O.GEO.packing}};
\node[box] (S12) at (7.8,0) {Lemma~\ref{lem:weight}: weight ratio $27/25$\\[-1pt]{\scriptsize\ttfamily T2O.GEO.weight}};
\node[box] (S13) at (11.7,0) {Lemma~\ref{lem:variation}: $r_u$ varying, radial averaging\\[-1pt]{\scriptsize\ttfamily T2O.GEO.variation}};
\node[box, text width=4.6cm] (S14) at (5.85,-1.9) {Lemma~\ref{lem:percharge}: per-charge inequality on $\mathcal I$\\[-1pt]{\scriptsize\ttfamily T2O.LO.perCharge\_of}};
\node[box] (S8) at (0,-3.6) {Sec.~\ref{sec:S2_split}, using Prop.~\ref{prop:T1}: trial-energy remainder $\mathcal D_1$, $\mathcal D_2$\\[-1pt]{\scriptsize\ttfamily T2O.oTwoSidedCost\_le}};
\node[box] (S9) at (11.7,-3.6) {Lemma~\ref{lem:A4}: $A_4\ge0.99\,I$ on $u\in\mathcal I$ if $J_E<10^{-12}I$\\[-1pt]{\scriptsize\ttfamily T2O.LO.globalTest}};
\node[box, text width=4.6cm] (S15) at (5.85,-3.6) {Prop.~\ref{prop:T2_smooth}: $\mathcal D_1+\mathcal D_2+\langle L\rangle\ge3\times10^{-23}I$\\[-1pt]{\scriptsize\ttfamily T2O.gain}};
\node[box, text width=6.2cm] (S17) at (5.85,-5.9) {Finite-energy closure\\[-1pt]{\scriptsize\ttfamily LiebOxford.liebOxford\_T2O}\\[1pt]Lemma~\ref{lem:hartree_cont}, Theorem~\ref{thm:closure}: extended classical bound for density marginals and pure-spinor bound\\[-1pt]{\scriptsize\ttfamily VerificationAudit\_T2O}};
\foreach \a in {S10,S11,S12,S13} \draw[arr] (\a.south) -- (S14.north);
\draw[arr] (S14) -- (S15);
\draw[arr] (S8) -- (S15);
\draw[arr] (S9) -- (S15);
\draw[arr] (S15) -- (S17);
\end{tikzpicture}
\caption{Order of the steps in the proof of Theorem~2. In each box we list the result, the inequality or conclusion we prove there, and the corresponding Lean declaration or an estimate used in its proof; the full map is in Table~\ref{tab:lean_map}.}
\label{fig:S2_map}
\end{figure}
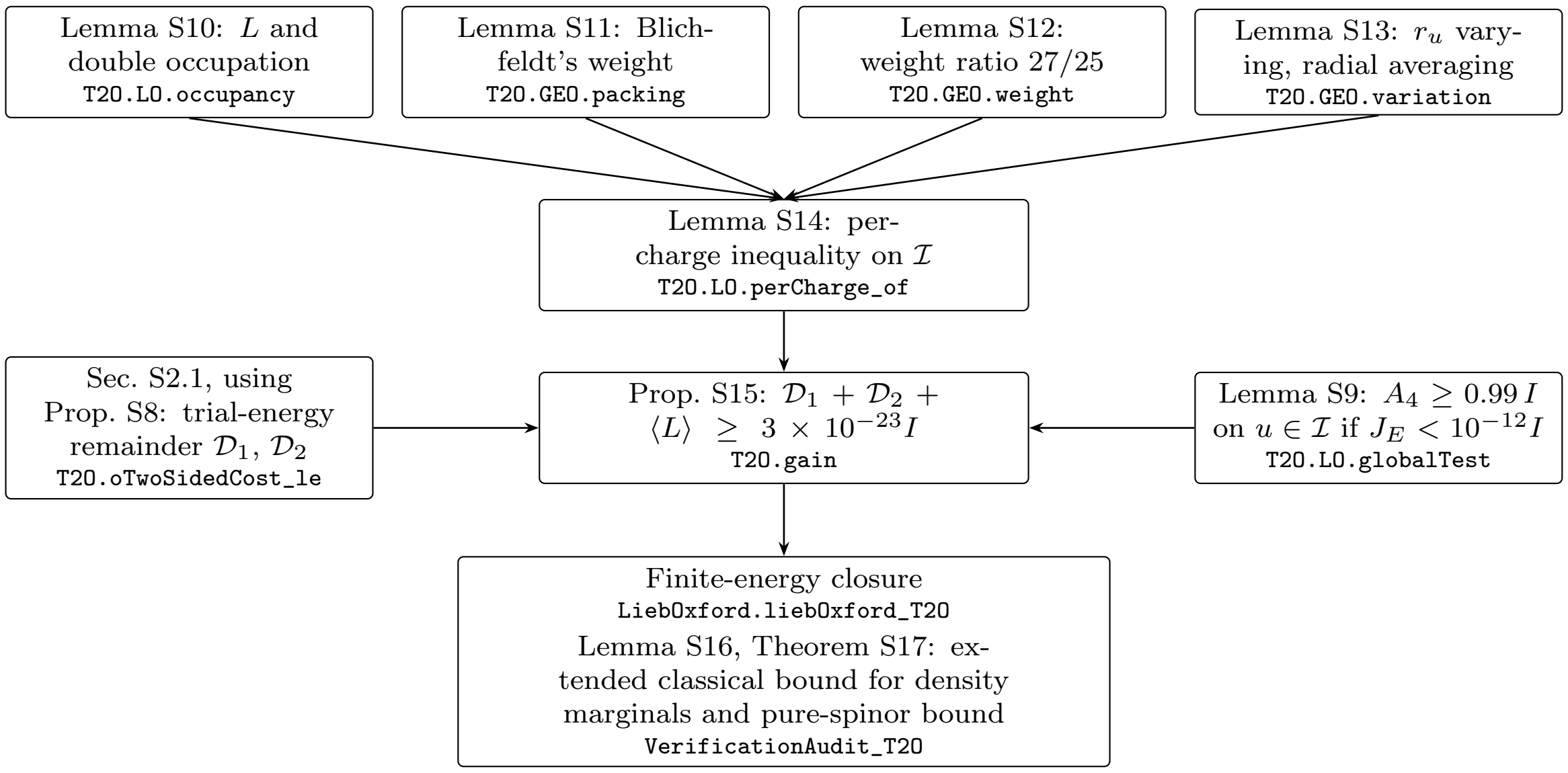

\emph{Idea.} For Theorem~2 we retain two nonnegative quantities from the proof of Theorem~1: the remainder $\frac1{200}J_E$ of the averaging decrease and the overlap energy $\langle L\rangle$. Let $\mathcal G$ be the set of observation centres at which the radii $r_u$ vary little (Section~\ref{sec:S2_blichfeldt}). On $\mathcal G$ we estimate the $q_u^4$-weighted mean occupation of the spheres of charge $u$ with Blichfeldt's weight on the set $\mathcal H$ of nearby centres. Combining this estimate with the packing and overlap bounds, we obtain Lemma~\ref{lem:percharge}. By Lemma~\ref{lem:variation} we bound the integral of $q_u^4$ over the complement $\mathcal G^c$ by a multiple of the Dirichlet energy $\|\nabla q_u\|_2^2$. We prove that $\mathcal D_1+\mathcal D_2+\langle L\rangle$ is at least $3\times10^{-23}I$ for every smooth density and every position law with that marginal. In Fig.~\ref{fig:S2_map} we display the order of the steps.

\emph{Setting.} We first take a position law with finite pair energy and with a smooth, strictly positive, rapidly decreasing marginal $\rho$. In Section~\ref{sec:S2_split} we split the remainder $\frac1{200}J_E$ of Theorem~1 into $\mathcal D_1=J_E/20000$ and a second part. The second part is at least $\mathcal D_2$, a weighted integral over $u$ of $\|\nabla q_u\|_2^2$, and we obtain the inequality~\eqref{eq:S2_master}.

\emph{Notation.} For the remaining steps we fix a charge level $u$ in the window
\[
\mathcal I=\big[(39/40)^3,\,(993/1000)^3\big],
\]
and we set
\[
q_u\coloneqq\frac1{r_u},
\qquad
A_4(u)\coloneqq\int q_u^4\,\dd\nu,
\qquad
g(u)\coloneqq1-F(u).
\]
We write $K(\y)$ for the number of electrons in the sphere $B(\y,r_u(\y))$, and $\mathcal G$ for the set of points $\y$ at which $r_u$ varies by at most the fraction $\epsilon=1/500$ within distance $4r_u(\y)$ (Section~\ref{sec:S2_blichfeldt}). The constant of Lemma~\ref{lem:percharge} is denoted by $C(u)$.

\emph{Three inequalities.} In the proof we use the following three inequalities.
\begin{enumerate}
\item[(a)] \emph{Occupancy bound} (Lemma~\ref{lem:occ}). For every configuration of distinct sites,
\[
L\ge\frac16g(u)^2\int q_u^4(K-1)_+\,\dd\nu.
\]
\item[(b)] \emph{Packing bound} (Lemmas~\ref{lem:packing}, \ref{lem:weight} and~\ref{lem:percharge}, from Blichfeldt's weight with $a=199/200$). For every $u\in\mathcal I$,
\[
\Big(1-\frac{25}{27u}\Big)A_4(u)\le\int_{\y\notin\mathcal G}q_u^4\,\dd\nu+C(u)\langle L\rangle.
\]
\item[(c)] \emph{Radial-averaging bound} (Lemma~\ref{lem:variation}). For every $u\in\mathcal I$,
\[
\int_{\y\notin\mathcal G}q_u^4\,\dd\nu\le3.125\times10^{11}\|\nabla q_u\|_2^2.
\]
\end{enumerate}

\emph{Two cases.} We combine the three inequalities in Proposition~\ref{prop:T2_smooth}, in two cases.
\begin{itemize}
\item If $J_E\ge10^{-12}I$, then $\mathcal D_1\ge5\times10^{-17}I$.
\item If $J_E<10^{-12}I$, then $A_4(u)\ge0.99\,I$ for every $u\in\mathcal I$ (Lemma~\ref{lem:A4}). We integrate the combination of (b) and (c) over $\mathcal I$ against the weight $W(u)$ of $\mathcal D_2$.
\end{itemize}
In both cases, $\mathcal D_1+\mathcal D_2+\langle L\rangle\ge3\times10^{-23}I$.

\subsection{Splitting the Theorem~1 remainder into \texorpdfstring{$\mathcal D_1$}{D\_1} and \texorpdfstring{$\mathcal D_2$}{D\_2}}
\label{sec:S2_split}

We split the remainder of Theorem~1 into two parts. Write
\[
1-\alpha = \frac{1}{200} = \lambda_1 + \lambda_2,
\qquad
\lambda_1=\frac1{20000},
\qquad
\lambda_2=\frac{99}{20000}.
\]
We keep the part $\lambda_1J_E$ of the remainder and bound the part $\lambda_2J_E$ from below with two inequalities. By Lemma~\ref{lem:JE},
\[
J_E\ge\frac{3}{8}\int_0^1 W(u)\,v(u)\,\dd u.
\]
By Lemma~\ref{lem:moments} and the identity $Z'(u)=\frac{2}{3}\nabla q_u$, for every $u\in(0,1)$,
\[
v(u)\ge\|Z'(u)\|_2^2 = \frac{4}{9}\|\nabla q_u\|_2^2.
\]
We substitute these two bounds into Proposition~\ref{prop:T1}. Since $\frac{3}{8}\cdot\frac{4}{9}=\frac{1}{6}$, we obtain $U[\rho]\le\frac{9}{10}I-\mathcal D_1-\mathcal D_2$ with
\begin{equation}
\mathcal D_1 \mathrel{\coloneqq} \lambda_1 J_E = \frac{J_E}{20000},
\qquad
\mathcal D_2 \mathrel{\coloneqq} \frac{\lambda_2}{6}\int_0^1 W(u)\,\|\nabla q_u\|_2^2\,\dd u = \frac{99}{120000}\int_0^1 W(u)\,\|\nabla q_u\|_2^2\,\dd u.
\label{eq:D12}
\end{equation}
We combine this bound with Eq.~\eqref{eq:split} and drop the nonnegative term $\langle R\rangle$. In normalized coordinates we obtain
\begin{equation}
D[\rho]-V_{ee} \le \frac{9}{10}I - \mathcal D_1 - \mathcal D_2 - \langle L\rangle.
\label{eq:S2_master}
\end{equation}

{\raggedright\noindent\emph{Lean:} \texttt{T2O.oTwoSidedCost\_le}, \texttt{T2O.oLaw\_bound}.\par}

\subsection{Global averaging test: \texorpdfstring{$A_4(u)\ge 0.99\,I$}{A\_4(u) >= 0.99 I} for small \texorpdfstring{$J_E$}{J\_E}}
\label{sec:S2_A4}

If $J_E$ is not small, then $\mathcal D_1$ alone is at least the required uniform gap. We therefore need a statement for small $J_E$.

\emph{Idea.} If $J_E$ is very small, then $B(u)$ is close to $Iu^{2/3}$ near $u=1$. The curvature $-B''=\frac29A_4$ is then not much smaller than its value $\frac29Iu^{-4/3}$ for a constant density. We make this quantitative with a second difference of $B$.

\begin{lemma}[Global averaging test]
\label{lem:A4}
Set $\tau=10^{-12}$. If $J_E < \tau I$, then $A_4(u)=\int q_u^4\,\dd\nu \ge 0.99\,I$ for every $u\in{\mathcal I}$.
\end{lemma}
{\raggedright\noindent\emph{Lean:} \texttt{T2O.LO.globalTest}.\par}

\begin{proof}
We bound $\Delta$ at one point $s$ by $J_E$, and then bound $A_4(u)$ from below by $I$ and $\Delta(s)$, using a second difference of $B$ at $s$. Throughout, we set $s=99/100$ and $d=9/1000$, so
\[
s-d=0.981 > (993/1000)^3\simeq 0.97915,
\qquad
s+d=0.999<1.
\]

\emph{Step 1: A bound on $\Delta(s)$ by $J_E$.} The function $u^{-4/3}$ is convex, so it lies above its tangent line $1+\frac43(1-u)$ at $u=1$. Hence, for every $u\in[s,1)$,
\[
\frac{3}{2}\big(f_0(u)+f_0(u)^2\big) = \frac{3}{8}\big(u^{-4/3}-1\big) \ge \frac{1}{2}(1-u).
\]
The function $\varphi=B^{3/2}$ is concave with $\varphi(0^+)=0$, so $\varphi(u)/u$ is nonincreasing (proof of Lemma~\ref{lem:mono}). So $\Delta(u)/u^{2/3}=I-(\varphi(u)/u)^{2/3}$ is nondecreasing, and
\[
\Delta(u)\ge\Delta(s)\Big(\frac us\Big)^{2/3}\ge\Delta(s)
\qquad\text{for every } u\in[s,1).
\]
The integrand of $J_E=\frac32\int_0^1(f_0+f_0^2)\Delta\,\dd u$ (Section~\ref{sec:S1_trial}) is nonnegative, so we may restrict the integral to the interval $[s,s+\frac{1}{200}]=[0.99,0.995]$. On this interval $\frac{1}{2}(1-u)\ge \frac{1}{400}$. Using the two bounds above, we obtain
\begin{equation}
J_E \ge \Delta(s)\int_s^{s+1/200}\frac{1-u}{2}\,\dd u \ge \frac{\Delta(s)}{80000}.
\label{eq:JE_Delta}
\end{equation}

\emph{Step 2: An upper bound on the second difference.} Fix $u\in\mathcal I$. Then $u\le(993/1000)^3<s-d$. On $[s-d,s+d]$ we define the quadratic perturbations
\[
Y_1(x)\coloneqq B(x)+\frac{1}{9}A_4(u)x^2,
\qquad
Y_2(x)\coloneqq x^{2/3}+\frac{1}{9}x^2.
\]
By Lemma~\ref{lem:moments}, $B''(x)=-\frac{2}{9}A_4(x)$. Since $r_x$ increases with $x$, the function $A_4(x)$ is nonincreasing in $x$, and $A_4(x)\le A_4(u)$ for every $x\in[s-d,s+d]$. Hence
\[
Y_1''(x)=\frac{2}{9}\big(A_4(u)-A_4(x)\big)\ge 0
\qquad\text{for every } x\in[s-d,s+d],
\]
so $Y_1'$ is nondecreasing. The function $t\mapsto {Y_1}(s+t)+Y_1(s-t)-2Y_1(s)$ vanishes at $t=0$ and has the derivative $Y_1'(s+t)-Y_1'(s-t)\ge 0$ on $[0,d]$, so it is nonnegative at $t=d$. Since $(s+d)^2+(s-d)^2-2s^2=2d^2$, we obtain
\begin{equation}
2B(s)-B(s-d)-B(s+d) \le \frac{2}{9}\,d^2\,A_4(u).
\label{eq:second_diff}
\end{equation}

\emph{Step 3: A lower bound on the second difference.} The second derivative of $Y_2$ is
\[
Y_2''(x)=\frac{2}{9}\big(1-x^{-4/3}\big)\le 0
\qquad\text{for every } x\in[s-d,s+d]\subset(0,1],
\]
so $Y_2'$ is nonincreasing. The function $t\mapsto 2Y_2(s)-Y_2(s-t)-Y_2(s+t)$ vanishes at $t=0$ and has the nonnegative derivative $Y_2'(s-t)-Y_2'(s+t)$ on $[0,d]$. Evaluating it at $t=d$, we obtain
\[
2s^{2/3}-(s-d)^{2/3}-(s+d)^{2/3}\ge \frac{2}{9}d^2.
\]
By the definition of $\Delta$, $B(s)=Is^{2/3}-\Delta(s)$. We also have $B(s\pm d)\le I(s\pm d)^{2/3}$. Using these relations and the last inequality, we obtain
\begin{equation}
2B(s)-B(s-d)-B(s+d) \ge I\big[2s^{2/3}-(s-d)^{2/3}-(s+d)^{2/3}\big] - 2\Delta(s)
\ge \frac{2}{9}\,d^2\,I - 2\Delta(s).
\end{equation}

\emph{Step 4: Conclusion.} Comparing Eq.~\eqref{eq:second_diff} with the bound of Step~3, we obtain
\[
A_4(u)\ge I - \frac{9\Delta(s)}{d^2}.
\]
Assume now that $J_E<10^{-12}I$. By Eq.~\eqref{eq:JE_Delta}, $\Delta(s)\le 80000\,J_E<8\times 10^{-8}I$, so
\begin{equation}
A_4(u) \ge I - \frac{9\cdot 8\times 10^{-8}}{(9/1000)^2}\,I = \left(1-\frac{8}{900}\right)I > 0.99\,I. \qedhere
\end{equation}
\end{proof}

\subsection{Occupancy lower bound on \texorpdfstring{$L$}{L}}
\label{sec:S2_occ}

If two or more electrons lie inside the sphere $B(\y,r_u(\y))$ about a point $\y$, then $\y$ lies outside the cell of at least one of them. In $L$ we integrate the energy density at $\y$ of the residual electric field of that electron. We bound this energy density from below.

\emph{Idea.} The residual potential at $\y$ of an electron inside the sphere $B(\y,r_u(\y))$ is screened by at most the fraction $F(u)$, so its field at $\y$ is at least $g(u)/r_u(\y)^2$. In the charge window, $g(u)<10^{-3}$, so the coefficient $C(u)$ of $\langle L\rangle$ in Lemma~\ref{lem:percharge} contains the large factor $g(u)^{-2}$.

\begin{lemma}[Double-occupancy lower bound on $L$]
\label{lem:occ}
Fix $u\in\mathcal I$, set $g(u) \mathrel{\coloneqq} 1-F(u) = \frac{1}{2}(1-u^{1/3})^2(2+u^{1/3}) > 0$, and for any configuration $X=(\x_1,\dots,\x_N)$ of distinct sites let $K(\y)=\sum_{i=1}^N\mathbf 1_{\{|\x_i-\y|<r_u(\y)\}}$. Then the overlap energy of $X$ satisfies
\begin{equation}
L(X) \ge \frac{g(u)^2}{6}\int q_u(\y)^4\,(K(\y)-1)_+\,\dd\nu(\y).
\label{eq:S2_occ}
\end{equation}
\end{lemma}
{\raggedright\noindent\emph{Lean:} \texttt{T2O.LO.occupancy}.\par}

\begin{proof}
We first bound the residual field of one electron inside the sphere, and then count the electrons with a cell that does not contain $\y$.

\emph{Step 1: The radial derivative of the residual potential.} Fix a point $\y$ away from the finitely many sites, and an occupied site $\x$ with $0<d=|\y-\x|<r_u(\y)$. Then $Q=Q(\y,d)<u<1$. The residual potential of the electron at $\x$ is $\phi_\x(\y)=[1-F(Q(\y,d))]/d$. We set $\mathbf e\coloneqq(\y-\x)/d$, the unit vector from $\x$ to $\y$. Differentiating $\phi_\x$ along $\mathbf e$, we obtain
\begin{equation}
\mathbf e\cdot\nabla_\y\phi_\x(\y)
= -\frac{1-F(Q)}{d^2} - \frac{f_0(Q)}{d}\big(\partial_t Q + \mathbf e\cdot\nabla_\y Q\big).
\label{eq:radial}
\end{equation}

\emph{Step 2: A lower bound on the field.} By Lemma~\ref{lem:decay}, $|\nabla_\y Q|\le\partial_t Q$, so the second term in Eq.~\eqref{eq:radial} is nonpositive. Since $F$ is increasing on $[0,1]$ and $Q<u$, we have $1-F(Q)\ge g(u)$. Since $d<r_u(\y)$, we have $d^{-2}>q_u(\y)^2$. Combining these three facts, we obtain
\begin{equation}
|\nabla_\y\phi_\x(\y)| \ge -\mathbf e\cdot\nabla_\y\phi_\x(\y) \ge \frac{g(u)}{d^2} \ge g(u)\,q_u(\y)^2.
\end{equation}

\emph{Step 3: Counting and integration.} At each $\y$, at most one of the $K(\y)$ sites inside $B(\y,r_u(\y))$ has $\y\in A_i$. So at least $(K(\y)-1)_+$ of these sites satisfy $\y\notin A_i$, and for each of them $|\nabla\phi_i(\y)|^2\ge g(u)^2q_u(\y)^4$ by Step~2. We drop the nonnegative $b\,\phi_i$ term in Eq.~\eqref{eq:LR_def} and integrate over $\y$. We obtain Eq.~\eqref{eq:S2_occ}.
\end{proof}

\subsection{Blichfeldt's quadratic weight and the local packing bound}
\label{sec:S2_blichfeldt}

We fix the charge window $\mathcal I = \big[(39/40)^3,\,(993/1000)^3\big]$ and the dimensionless parameters
\begin{equation}
\epsilon=\frac{1}{500},
\qquad
\beta=\frac{2\epsilon}{1-\epsilon}=\frac{2}{499},
\qquad
a=\frac{199}{200},
\qquad
\ell=\frac{9}{10000}.
\end{equation}
For each $u\in(0,1)$, we define two sets of observation centres at which the relative deviation of the radius satisfies the bounds below, $\mathcal G=\mathcal G(u)$ and $\mathcal H=\mathcal H(u)$, by
\begin{align}
\mathcal G &= \left\{\y\in\mathbb R^3 : \left|\frac{r_u(\z)}{r_u(\y)}-1\right|\le\epsilon \;\;\text{whenever }|\z-\y|\le 4r_u(\y)\right\}, \\
\mathcal H &= \left\{\y\in\mathbb R^3 : \left|\frac{r_u(\z)}{r_u(\y)}-1\right|\le\beta \;\;\text{whenever }|\z-\y|\le \frac{3}{2}r_u(\y)\right\}.
\end{align}
Both sets are closed. To see this, we write $\z=\y+r_u(\y)\mathbf v$ with $\mathbf v$ in a fixed closed sphere; since $r_u$ is continuous, for each fixed $\mathbf v$ each defining condition is a closed condition on $\y$, and the intersection of these closed sets is closed. Blichfeldt's quadratic weight~\cite[p.~606, \S\S2--4]{Blichfeldt1929} and its sum over the sites are
\begin{equation}
\Omega_\y(\x) \mathrel{\coloneqq} \left[1 - \frac{|\y-\x|^2}{2a^2 r_u(\y)^2}\right]_+,
\qquad
\Sigma(\y) \mathrel{\coloneqq} \sum_{i=1}^N \Omega_\y(\x_i).
\end{equation}

\emph{Idea.} If the electrons inside the support of the weight are at least a sphere diameter $2ar_u$ apart, then the weights add up to at most one at every point [Eq.~\eqref{eq:packing}]. Where the sum $\Sigma$ exceeds one, some pair of electrons is closer than $2ar_u$. Every point of a small sphere about the midpoint of such a pair has both electrons inside its sphere of charge $u$, so $K\ge2$ on that small sphere. Hence the excess of $\Sigma$ above one is at most a multiple of the integral of $(K-1)_+$ nearby.

\begin{lemma}[Blichfeldt weight and midpoint-sphere bound]
\label{lem:packing}
For every $u\in\mathcal I$ and every configuration $X=(\x_1,\dots,\x_N)$ of distinct sites,
\begin{equation}
\int_{\mathcal H} q_u^4\,\Sigma\,\dd\nu
\le \int_{\mathcal H} q_u^4\,\dd\nu
    + \frac{(3/2)^3(1+\beta)^7}{\ell^3(1-\beta)^3}\int q_u^4\,(K-1)_+\,\dd\nu.
\label{eq:Mbound}
\end{equation}
\end{lemma}
{\raggedright\noindent\emph{Lean:} \texttt{T2O.GEO.packing}.\par}

\begin{proof}
We prove the lemma in four steps. Steps~1--3 concern one observation point $\y$; in Step~4 we integrate over $\y$.

\emph{Step 1: Separated sites.} Consider any $n$ sites $\x_1,\dots,\x_n$ inside the support of $\Omega_\y$, which is the sphere of radius $\sqrt{2}\,a\,r_u(\y)$ about $\y$, and assume that the sites are mutually separated by at least $2a r_u(\y)$. We expand $|\x_i-\x_j|^2=|(\x_i-\y)-(\x_j-\y)|^2$ and sum over all ordered pairs $(i,j)$. The first inequality below holds by the separation, the equality is Lagrange's identity, and the second inequality holds because we drop a nonnegative term:
\begin{equation}
4a^2 r_u(\y)^2\,n(n-1)
\le \sum_{i,j=1}^n |\x_i-\x_j|^2
= 2n\sum_{i=1}^n |\x_i-\y|^2 - 2\left|\sum_{i=1}^n(\x_i-\y)\right|^2
\le 2n\sum_{i=1}^n |\x_i-\y|^2.
\label{eq:packing}
\end{equation}
For $n\ge 1$, we divide by $4a^2 r_u(\y)^2\,n$ and obtain $\sum_{i=1}^n \Omega_\y(\x_i)\le 1$. For $n=0$ the sum is zero.

\emph{Step 2: Reduction to close pairs.} Fix $\y\in\mathcal H$ and let $S=\{i:\Omega_\y(\x_i)>0\}$. We choose a maximal subset $S_0\subset S$ of sites mutually separated by at least $2a r_u(\y)$, and set $S_1=S\setminus S_0$. By Step~1, $\sum_{i\in S_0} \Omega_\y(\x_i)\le 1$. Since $\Omega_\y\le 1$, we obtain
\[
\Sigma(\y)-1\le\sum_{j\in S_1}\Omega_\y(\x_j)\le |S_1|.
\]
Since $S_0$ is maximal, each $j\in S_1$ has a partner $p(j)\in S_0$ with $|\x_j-\x_{p(j)}|<2a r_u(\y)$.

\emph{Step 3: Midpoint spheres.} For each $j\in S_1$, let $\mathbf m_j\coloneqq\frac{1}{2}(\x_j+\x_{p(j)})$ be the midpoint of the pair, and let $B_j \coloneqq B(\mathbf m_j,\ell r_u(\y))$. Every $\z\in B_j$ has the following two properties.
\begin{enumerate}
\item \emph{It lies near $\y$.} Both sites of the pair lie in the solid sphere $B(\y,\sqrt2\,a\,r_u(\y))$, on which $\Omega_\y>0$, and this solid sphere is convex, so $|\mathbf m_j-\y|<\sqrt2\,a\,r_u(\y)$. Hence $|\z-\y|\le |\mathbf m_j-\y|+\ell r_u(\y) < (\sqrt{2}\,a+\ell)r_u(\y) < \frac{3}{2}r_u(\y)$, since $\sqrt{2}\,a+\ell\simeq 1.4080<1.5$.
\item \emph{Its sphere of charge $u$ contains both sites of the pair:} $r_u(\z)\ge (1-\beta)r_u(\y)$ since $\y\in\mathcal H$, while $|\z-\x_j|\le|\z-\mathbf m_j|+\frac12|\x_j-\x_{p(j)}|<(a+\ell)r_u(\y)$, and in the same way $|\z-\x_{p(j)}|<(a+\ell)r_u(\y)$. Moreover, $(a+\ell)r_u(\y)<(1-\beta)r_u(\y)$, since $a+\ell=0.9959 < 497/499\simeq 0.99599$. So both $\x_j$ and $\x_{p(j)}$ lie inside $B(\z,r_u(\z))$.
\end{enumerate}
Suppose that a point $\z\in\mathbb R^3$ belongs to $k\ge 1$ midpoint spheres $B_{j_1},\dots,B_{j_k}$, with distinct $j_1,\dots,j_k\in S_1$. By property~2, the sphere $B(\z,r_u(\z))$ contains the $k$ distinct sites $\x_{j_1},\dots,\x_{j_k}\in S_1$ together with the partner $\x_{p(j_1)}\in S_0$. Since $S_0\cap S_1=\emptyset$, we have $K(\z)\ge k+1$. So
\[
\sum_{j\in S_1}\mathbf 1_{B_j}(\z)\le (K(\z)-1)_+
\qquad\text{for every }\z\in\mathbb R^3.
\]
Each midpoint sphere has $\nu(B_j)=(\ell r_u(\y))^3$, and by property~1 it lies in $B(\y,\frac{3}{2}r_u(\y))$. Integrating the last inequality over this sphere, we obtain
\begin{equation}
\Sigma(\y)-1 \le |S_1| \le \frac{1}{(\ell r_u(\y))^3}\int_{|\z-\y|<3r_u(\y)/2}(K(\z)-1)_+\,\dd\nu(\z).
\end{equation}
\emph{Step 4: Integration over $\y$.} We multiply by $q_u(\y)^4$, integrate over $\y\in\mathcal H$, and exchange the integrals by Tonelli's theorem. Whenever $\y\in\mathcal H$ and $|\z-\y|<\frac{3}{2}r_u(\y)$, we have $(1-\beta)r_u(\y)\le r_u(\z)\le (1+\beta)r_u(\y)$. Hence
\[
r_u(\y)^{-7}\le (1+\beta)^7 r_u(\z)^{-7}
\qquad\text{and}\qquad
|\y-\z|<\frac{3}{2}(1-\beta)^{-1}r_u(\z).
\]
For fixed $\z$, we integrate $\dd\nu(\y)$ over the solid sphere of volume $[\frac{3}{2}(1-\beta)^{-1}r_u(\z)]^3$ in the second inequality, and we obtain Eq.~\eqref{eq:Mbound}.
\end{proof}

\subsection{Comparing expected occupation on \texorpdfstring{$\mathcal G$}{G} with Blichfeldt's weight on \texorpdfstring{$\mathcal H$}{H}}
\label{sec:S2_expect}

The support of Blichfeldt's weight $\Omega_\y$ is the closed sphere of radius $\sqrt{2}\,a\,r_u(\y)$ about $\y$, which is larger than the sphere of radius $r_u(\y)$. At each fixed site $\x$, the integral of $q_u^4\Omega_\y(\x)$ over $\y\in\mathcal H$ is at least $27/25$ times the integral of $q_u^4\mathbf 1_{\{|\y-\x|<r_u(\y)\}}$ over $\y\in\mathcal G$ (Lemma~\ref{lem:weight}). In Lemma~\ref{lem:percharge} we use this factor in the packing factor $1-\frac{25}{27u}$. Since $(39/40)^3\simeq0.92686>25/27\simeq0.92593$, the packing factor is positive on $\mathcal I$.

\emph{Idea.} For a constant radius, an electron at $\x$ lies inside the spheres about the points $\y$ within $r_u$ of $\x$, a region of volume $r_u^3$, whereas the integral of $\Omega_\y(\x)$ over $\y$ is $\frac{4\sqrt2}{5}a^3r_u^3$. Where $r_u$ varies by at most the fraction $\epsilon$, the ratio of the two integrals is still above $27/25$.

\begin{lemma}[Weight-ratio inequality on $\mathcal G$ and $\mathcal H$]
\label{lem:weight}
For every $u\in\mathcal I$ and every $\x\in\mathbb R^3$,
\begin{equation}
\frac{27}{25}\int_{\mathcal G} q_u(\y)^4\,\mathbf 1_{\{|\y-\x|<r_u(\y)\}}\,\dd\nu(\y)
\le \int_{\mathcal H} q_u(\y)^4\,\Omega_\y(\x)\,\dd\nu(\y).
\label{eq:weight}
\end{equation}
\end{lemma}
{\raggedright\noindent\emph{Lean:} \texttt{T2O.GEO.weight}.\par}

\begin{proof}
Fix $\x\in\mathbb R^3$. We bound the left-hand side from above and the right-hand side from below by integrals over two spheres about $\x$.

\emph{Step 1: The empty case.} If no $\y\in\mathcal G$ satisfies $|\y-\x|<r_u(\y)$, then the left-hand side of Eq.~\eqref{eq:weight} vanishes, and the right-hand side is nonnegative. Otherwise we pick $\y_0\in\mathcal G$ with $|\y_0-\x|<r_u(\y_0)\eqqcolon R$.

\emph{Step 2: Radii on the left-hand side.} Let $\y\in\mathcal G$ with $|\y-\x|<r_u(\y)$. By the definition of $\mathcal G$ at $\y$ and at $\y_0$, we have $r_u(\x)\ge(1-\epsilon)r_u(\y)$ and $r_u(\x)\le(1+\epsilon)R$, so $r_u(\y)\le\frac{1+\epsilon}{1-\epsilon}R$. Hence
\[
|\y-\y_0|\le|\y-\x|+|\x-\y_0|<\Big(\frac{1+\epsilon}{1-\epsilon}+1\Big)R=\frac{2}{1-\epsilon}R<4R.
\]
Since $\y_0\in\mathcal G$, we obtain $(1-\epsilon)R\le r_u(\y)\le(1+\epsilon)R$, and so $|\y-\x|<(1+\epsilon)R$.

\emph{Step 3: A sphere about $\x$ inside $\mathcal H$.} We set $r_* \coloneqq \sqrt{2}\,a(1-\epsilon)R$. Every $\y\in B(\x,r_*)$ satisfies $|\y-\y_0|<(\sqrt{2}\,a(1-\epsilon)+1)R<4R$, so $(1-\epsilon)R\le r_u(\y)\le(1+\epsilon)R$ since $\y_0\in\mathcal G$. For every $\z$ with $|\z-\y|\le\frac{3}{2}r_u(\y)\le\frac{3}{2}(1+\epsilon)R$, we have
\begin{equation}
|\z-\y_0| < \left[\frac{3}{2}(1+\epsilon)+\sqrt{2}\,a(1-\epsilon)+1\right]R \simeq 3.907\,R < 4R,
\end{equation}
so $(1-\epsilon)R\le r_u(\z)\le(1+\epsilon)R$ as well. Hence
\[
1-\beta\le\frac{1-\epsilon}{1+\epsilon}\le \frac{r_u(\z)}{r_u(\y)}\le\frac{1+\epsilon}{1-\epsilon}=1+\beta,
\]
so $B(\x,r_*)\subset\mathcal H$. Moreover, $r_u(\y)\ge(1-\epsilon)R$ on $B(\x,r_*)$, and so $\Omega_\y(\x)\ge 1-|\y-\x|^2/r_*^2$ there.

\emph{Step 4: The two integrals.} By Step~2, the integrand on the left-hand side is at most $[(1-\epsilon)R]^{-4}$ and vanishes outside $B(\x,(1+\epsilon)R)$, a sphere of volume $[(1+\epsilon)R]^3$. By Step~3, the integrand on the right-hand side is at least $[(1+\epsilon)R]^{-4}(1-|\y-\x|^2/r_*^2)$ on $B(\x,r_*)\subset\mathcal H$. In spherical coordinates about $\x$, $\dd\nu=3t^2\,\dd t$ after the angular integration. We obtain
\begin{align}
\int_{\mathcal G} q_u(\y)^4\,\mathbf 1_{\{|\y-\x|<r_u(\y)\}}\,\dd\nu(\y)
&\le \frac{[(1+\epsilon)R]^3}{[(1-\epsilon)R]^4} = \frac{(1+\epsilon)^3}{(1-\epsilon)^4 R}, \\
\int_{\mathcal H} q_u(\y)^4\,\Omega_\y(\x)\,\dd\nu(\y)
&\ge \frac{1}{[(1+\epsilon)R]^4}\int_0^{r_*}\left(1-\frac{t^2}{r_*^2}\right)3t^2\,\dd t
= \frac{4\sqrt{2}\,a^3(1-\epsilon)^3}{5(1+\epsilon)^4 R}.
\end{align}
\emph{Step 5: The ratio.} The ratio of the two bounds is
\[
\kappa = \frac{4\sqrt{2}}{5}a^3\Big(\frac{1-\epsilon}{1+\epsilon}\Big)^7 \simeq 1.08371 > \frac{27}{25},
\]
so Eq.~\eqref{eq:weight} holds.
\end{proof}
\subsection{Smoothed clamp and radial-averaging bound on rapidly varying regions}
\label{sec:S2_var}

The occupation integral in Lemma~\ref{lem:weight} is restricted to $\mathcal G$, the set of observation centres at which the radius $r_u$ changes by at most the fraction $\epsilon=1/500$ within four radii. In this section we estimate the omitted integral $\int_{\mathcal G^c}q_u^4\,\dd\nu$ by the Dirichlet energy $\|\nabla q_u\|_2^2$, which is part of $\mathcal D_2$.

\emph{Idea.} At a point $\y\notin\mathcal G$, the function $q_u=1/r_u$ changes by at least $\epsilon/[(1+\epsilon)r_u]$ between $\y$ and some point within four radii. A bound on the change along a single path is not a bound in terms of $\|\nabla q_u\|_2$, so we average the change over rays and over spheres. For every $\y\notin\mathcal G$ we then prove a lower bound on the integral of $|\nabla q_u|^2$ over a solid sphere about $\y$, and the large constant in Eq.~\eqref{eq:S2_var} contains the factor $\epsilon^{-3}$.

\begin{lemma}[Radial-averaging radius-variation bound]
\label{lem:variation}
For every $u\in(0,1)$,
\begin{equation}
\int_{\y\notin\mathcal G} q_u^4\,\dd\nu \le 3.125\times 10^{11}\,\|\nabla q_u\|_2^2.
\label{eq:S2_var}
\end{equation}
\end{lemma}
{\raggedright\noindent\emph{Lean:} \texttt{T2O.GEO.variation}.\par}

\begin{proof}
We first prove a pointwise bound, Eq.~\eqref{eq:pointwise_var}: for every $\y\notin\mathcal G$, the Dirichlet energy of $q_u$ in a sphere of radius $\frac{23}{5}r_u(\y)$ about $\y$ is at least a fixed multiple of $r_u(\y)^{-1}$. We then integrate this bound over $\y\notin\mathcal G$. The proof has seven steps.

\emph{Step 1: A band of values of $q_u$.} Fix $\y\notin\mathcal G$ and put $R\coloneqq{}r_u(\y)$. By the definition of $\mathcal G$, there exists a point $\z\in\mathbb R^3$ with $|\z-\y|\le 4R$ and with either $r_u(\z)<(1-\epsilon)R$ or $r_u(\z)>(1+\epsilon)R$. We set $[a_0,b_0]\coloneqq[1/((1+\epsilon)R),\,1/R]$ if $r_u(\z)>(1+\epsilon)R$, and $[a_0,b_0]\coloneqq[1/R,\,1/((1-\epsilon)R)]$ otherwise. Then one of the two values $q_u(\y)=R^{-1}$ and $q_u(\z)$ is at most $a_0$ and the other is at least $b_0$, and
\begin{equation}
[a_0,b_0]\subset\Big[\frac{1}{(1+\epsilon)R},\,\frac{1}{(1-\epsilon)R}\Big],
\qquad
b_0-a_0\ge\frac{\epsilon}{(1+\epsilon)R}.
\label{eq:m_band}
\end{equation}

\emph{Step 2: A clamped version of $q_u$.} We replace $q_u$ by a function that is constant where $q_u\notin[a_0,b_0]$. Let $\eta_0\coloneqq{}(b_0-a_0)/1000$. We define the trapezoidal cutoff $\vartheta$, its primitive $\Theta$, the clamped function $\hat q$, and the cut-off gradient $\gamma$ by
\begin{equation}
\begin{gathered}
\vartheta(s)\coloneqq\max\Big(0,\min\Big(1,\frac{s-a_0}{\eta_0},\frac{b_0-s}{\eta_0}\Big)\Big),
\qquad
\Theta(s)\coloneqq\int_{a_0}^s\vartheta(t)\,\dd t,\\
\hat q\coloneqq\Theta\circ q_u,
\qquad
\gamma(\mathbf w)\coloneqq\vartheta(q_u(\mathbf w))\,|\nabla q_u(\mathbf w)|.
\end{gathered}
\label{eq:clamp_def}
\end{equation}
The function $\vartheta$ is continuous, supported in $[a_0,b_0]$, and equal to $1$ on $[a_0+\eta_0,b_0-\eta_0]$. Hence $\Theta\in C^1(\mathbb R)$ and $\hat q\in C^1(\mathbb R^3)$, and by the chain rule,
\begin{equation}
|\nabla\hat q|\le\gamma\le|\nabla q_u|.
\label{eq:m_clamp_grad}
\end{equation}
We record two further properties of $\gamma$.
\begin{enumerate}
\item The value $\vartheta(q_u(\mathbf w))$ vanishes unless $(1-\epsilon)R\le r_u(\mathbf w)\le(1+\epsilon)R$, so $\gamma$ vanishes outside this band of radii.
\item Since $|\nabla_\y Q|\le\partial_t Q$ (Lemma~\ref{lem:decay}), we have $|\nabla r_u|\le 1$, so $|\nabla q_u|=r_u^{-2}|\nabla r_u|\le r_u^{-2}$. Together with item~1, we obtain $\gamma\le\Lambda$ everywhere, with $\Lambda\coloneqq{}[(1-\epsilon)R]^{-2}$.
\end{enumerate}
The function $\Theta$ is constant on $(-\infty,a_0]$ and on $[b_0,\infty)$, and one of the values $q_u(\y)$ and $q_u(\z)$ is at most $a_0$ and the other is at least $b_0$. Since $\vartheta=1$ on $[a_0+\eta_0,b_0-\eta_0]$ and $\eta_0=(b_0-a_0)/1000$, and by Eq.~\eqref{eq:m_band}, we obtain
\begin{equation}
|\hat q(\z)-\hat q(\y)| = \Theta(b_0)-\Theta(a_0) \ge \int_{a_0+\eta_0}^{b_0-\eta_0} 1\,\dd s = \frac{499}{500}(b_0-a_0) \ge \frac{499}{500}\,\frac{\epsilon}{(1+\epsilon)R}.
\label{eq:clamp_jump}
\end{equation}

\emph{Step 3: Averaging radii and the local energy.} We set $r_0\coloneqq{}\epsilon R/6$ and $r_1\coloneqq{}\frac{3}{5}R$. For $\mathbf v\in\mathbb R^3$, the mean of $\hat q$ over the sphere of radius $r_1$ about $\mathbf v$ is
\begin{equation}
\bar q(\mathbf v)\coloneqq r_1^{-3}\int_{B(\mathbf v,r_1)}\hat q\,\dd\nu.
\label{eq:m_sphere_mean}
\end{equation}
The local energy of $\gamma$ near $\y$ and its normalized square root are
\begin{equation}
\Gamma_\y\coloneqq\int_{B(\y,23R/5)}\gamma^2\,\dd\nu,
\qquad
\Xi_\y\coloneqq\sqrt{\Gamma_\y/(\epsilon R)}.
\label{eq:local_energy}
\end{equation}
For every $s\in[0,1]$, the sphere $B(\y+s(\z-\y),r_1)$ lies in $B(\y,\frac{23}{5}R)$, since $s|\z-\y|+r_1\le4R+\frac35R$. In particular, $B(\y,r_1)$ and $B(\z,r_1)$ lie in $B(\y,\frac{23}{5}R)$.

\emph{Step 4: From point values to volume averages.} We bound $|\bar q(\mathbf v)-\hat q(\mathbf v)|$ for $\mathbf v\in\{\y,\z\}$. Fix a unit vector $\boldsymbol\omega\in S^2$ and $t\in[0,r_1]$, and integrate $\frac{\dd}{\dd s}\hat q(\mathbf v+s\boldsymbol\omega)$ from $0$ to $t$. We split the integral at $s=r_0$ if $t>r_0$.
\begin{itemize}
\item On the inner segment $[0,\min(t,r_0)]$, we have $|\nabla\hat q|\le\Lambda$ by Eq.~\eqref{eq:m_clamp_grad} and Step~2, so the integral over this segment is at most $r_0\Lambda$.
\item On $[r_0,t]$, we apply the Cauchy--Schwarz inequality with the weights $s^{-2}$ and $s^2$, and use $\int_{r_0}^t s^{-2}\,\dd s\le r_0^{-1}$.
\end{itemize}
Together, we obtain
\begin{equation}
|\hat q(\mathbf v+t\boldsymbol\omega)-\hat q(\mathbf v)|
\le r_0\Lambda + r_0^{-1/2}\left(\int_0^{r_1} s^2\,\gamma(\mathbf v+s\boldsymbol\omega)^2\,\dd s\right)^{1/2}.
\label{eq:ray_step}
\end{equation}
Let $\dd\sigma_1$ be the normalized surface measure on $S^2$. In the normalized volume element, $\dd\nu=3s^2\,\dd s\,\dd\sigma_1$, so by Step~3,
\begin{equation}
3\int_{S^2}\int_0^{r_1} s^2\,\gamma(\mathbf v+s\boldsymbol\omega)^2\,\dd s\,\dd\sigma_1(\boldsymbol\omega) = \int_{B(\mathbf v,r_1)}\gamma^2\,\dd\nu\le\Gamma_\y.
\label{eq:m_polar}
\end{equation}
We average Eq.~\eqref{eq:ray_step} over $\boldsymbol\omega$, apply the Cauchy--Schwarz inequality to the average of the square root, and use Eq.~\eqref{eq:m_polar}. Finally, we average against $3t^2\,\dd t/r_1^3$ over $t\in[0,r_1]$. By the triangle inequality, the volume mean of $|\hat q(\mathbf v+t\boldsymbol\omega)-\hat q(\mathbf v)|$ over the solid sphere is at least $|\bar q(\mathbf v)-\hat q(\mathbf v)|$. With $r_0=\epsilon R/6$, we obtain
\begin{equation}
|\bar q(\mathbf v)-\hat q(\mathbf v)| \le r_0\Lambda + \sqrt{\frac{\Gamma_\y}{3r_0}} = r_0\Lambda + \sqrt{2}\,\Xi_\y.
\label{eq:pt_avg_step}
\end{equation}

\emph{Step 5: Translating the averaging sphere from $\y$ to $\z$.} For $\mathbf h\in B(\mathbf 0,r_1)$ and $s\in[0,1]$, the point $\y+\mathbf h+s(\z-\y)$ lies in $B(\y,\frac{23}{5}R)$ by Step~3. By the definition~\eqref{eq:m_sphere_mean} and the fundamental theorem of calculus along $s\in[0,1]$, we obtain the first inequality below. The second follows from the Cauchy--Schwarz inequality on $B(\mathbf 0,r_1)\times[0,1]$, a set of measure $r_1^3$, and from Eq.~\eqref{eq:m_clamp_grad}. For the third, the spheres $B(\y+s(\z-\y),r_1)$ lie in $B(\y,\frac{23}{5}R)$ (Step~3), and we use the definition~\eqref{eq:local_energy} of $\Gamma_\y$. The fourth follows from $|\z-\y|\le4R$ and the definition of $\Xi_\y$. For the fifth, at $\epsilon=1/500$ and $r_1=\frac35R$,
\begin{equation}
(4R\sqrt{\epsilon R})^2=\frac{4}{125}R^3 < \frac{108}{3125}R^3 = \Big(\frac{2}{5}\Big)^2r_1^3.
\label{eq:m_trans_num}
\end{equation}
Hence
\begin{equation}
\begin{split}
|\bar q(\z)-\bar q(\y)|
&\le \frac{|\z-\y|}{r_1^3}\int_{B(\mathbf 0,r_1)}\int_0^1\big|\nabla\hat q\big(\y+\mathbf h+s(\z-\y)\big)\big|\,\dd s\,\dd\nu(\mathbf h)\\
&\le \frac{|\z-\y|}{r_1^{3/2}}\left(\int_0^1\int_{B(\y+s(\z-\y),r_1)}\gamma^2\,\dd\nu\,\dd s\right)^{1/2}
\le \frac{|\z-\y|}{r_1^{3/2}}\sqrt{\Gamma_\y}\\
&\le \frac{4R\sqrt{\epsilon R}}{r_1^{3/2}}\,\Xi_\y
\le \frac{2}{5}\,\Xi_\y.
\end{split}
\label{eq:trans_step}
\end{equation}

\emph{Step 6: Lower bound on the local energy.} By the triangle inequality,
\begin{equation}
|\hat q(\z)-\hat q(\y)|
\le |\hat q(\z)-\bar q(\z)| + |\bar q(\z)-\bar q(\y)| + |\bar q(\y)-\hat q(\y)|.
\label{eq:m_triangle}
\end{equation}
We bound the left-hand side from below by Eq.~\eqref{eq:clamp_jump}, the outer two terms on the right by Eq.~\eqref{eq:pt_avg_step}, and the middle term by Eq.~\eqref{eq:trans_step}. Since $\sqrt{2}\le 57/40$, we have $2\sqrt{2}+\frac{2}{5}\le\frac{13}{4}$. Using also $2r_0\Lambda=\epsilon/[3(1-\epsilon)^2R]$, we obtain
\begin{equation}
\frac{499}{500}\,\frac{\epsilon}{(1+\epsilon)R}
\le 2r_0\Lambda + \frac{13}{4}\,\Xi_\y
= \frac{\epsilon}{3(1-\epsilon)^2 R} + \frac{13}{4}\,\Xi_\y.
\label{eq:variation_comb}
\end{equation}
At $\epsilon=1/500$, in exact rational arithmetic,
\begin{equation}
\frac{499}{500(1+\epsilon)} - \frac{1}{3(1-\epsilon)^2} > \frac{33}{50}.
\label{eq:m_var_num}
\end{equation}
By Eqs.~\eqref{eq:variation_comb} and~\eqref{eq:m_var_num}, $\frac{33}{50}\,\epsilon/R\le\frac{13}{4}\,\Xi_\y$, so $\Xi_\y\ge\frac{1}{5}\,\epsilon/R$. Squaring and using the definition~\eqref{eq:local_energy} of $\Xi_\y$, we obtain $\Gamma_\y\ge\epsilon^3/(25R)$. Since $R=r_u(\y)$, this bound is equivalent to
\begin{equation}
r_u(\y)^{-4}\le 25\,\epsilon^{-3}\,r_u(\y)^{-3}\,\Gamma_\y\qquad\text{for every }\y\notin\mathcal G.
\label{eq:pointwise_var}
\end{equation}

\emph{Step 7: Integration over $\y\notin\mathcal G$.} We integrate Eq.~\eqref{eq:pointwise_var} over $\y\notin\mathcal G$. In $\Gamma_\y$ we bound $\gamma^2$ by $|\nabla q_u|^2$ times the indicator of the band $(1-\epsilon)R\le r_u\le(1+\epsilon)R$ (Step~2, item~1). The resulting integrand is a jointly measurable function of $\y\notin\mathcal G$ and $\mathbf w\in B(\y,23R/5)$, with $R=r_u(\y)$, so by Tonelli's theorem we may exchange the order of integration. Every pair $(\y,\mathbf w)$ with a nonzero contribution satisfies
\begin{equation}
(1-\epsilon)r_u(\y)\le r_u(\mathbf w)\le(1+\epsilon)r_u(\y),
\qquad
|\y-\mathbf w|\le\frac{23}{5}(1-\epsilon)^{-1}r_u(\mathbf w).
\label{eq:m_pairs}
\end{equation}
At fixed $\mathbf w$, by the first inequality $r_u(\y)^{-3}\le(1+\epsilon)^3r_u(\mathbf w)^{-3}$, and by the second inequality $\y$ lies in a solid sphere of volume $[\frac{23}{5}(1-\epsilon)^{-1}r_u(\mathbf w)]^3$. Hence the integral of $r_u(\y)^{-3}$ over the centres $\y$ that satisfy both conditions in the preceding display is at most
\begin{equation}
\Big[\frac{23}{5}\,\frac{1+\epsilon}{1-\epsilon}\Big]^3\simeq 98.51 < 100.
\label{eq:m_var_vol}
\end{equation}
Since $25\cdot 100\cdot\epsilon^{-3}=3.125\times 10^{11}$, we obtain Eq.~\eqref{eq:S2_var}.
\end{proof}

We now combine Lemmas~\ref{lem:occ}, \ref{lem:packing}, \ref{lem:weight}, and~\ref{lem:variation} into an inequality for each charge level in the window $\mathcal I$. In the proof of Proposition~\ref{prop:T2_smooth}, we use this inequality, Eq.~\eqref{eq:S2_pack}, and no other result of Sections~\ref{sec:S2_occ}--\ref{sec:S2_var}.

\emph{Idea.} For every position law $P$ as in the lemma below, with marginal $\rho$, the mean occupation $\langle K(\y)\rangle$ equals $u$ at every point $\y$. By Lemma~\ref{lem:weight}, the $q_u^4$-weighted integral of the mean Blichfeldt weight over $\mathcal H$ is at least $\frac{27}{25}$ times the $q_u^4$-weighted integral of the mean occupation over $\mathcal G$, and $\frac{27}{25}u>1$ on $\mathcal I$. By Lemmas~\ref{lem:packing} and~\ref{lem:occ}, the excess of the mean weight above one is bounded by a multiple of $\langle L\rangle$. By Lemma~\ref{lem:variation}, the integral over $\mathcal G^c$ is at most a multiple of $\|\nabla q_u\|_2^2$.

\begin{lemma}[Per-charge packing--overlap inequality]
\label{lem:percharge}
Let $P$ be a Borel probability measure on $(\mathbb R^3)^N$ ($N\ge 1$) with finite pair energy $V_{ee}[P]<\infty$ (so coincident configurations have probability zero) and strictly positive total one-particle marginal $\rho\in\mathcal S(\mathbb R^3)$. For every $u\in\mathcal I$, with $C(u) \mathrel{\coloneqq} 6(3/2)^3(1+\beta)^7/[\ell^3(1-\beta)^3 g(u)^2]$,
\begin{equation}
\left(1-\frac{25}{27u}\right)A_4(u) \le 3.125\times 10^{11}\,\|\nabla q_u\|_2^2 + C(u)\,\langle L\rangle.
\label{eq:S2_pack}
\end{equation}
\end{lemma}
{\raggedright\noindent\emph{Lean:} \texttt{T2O.LO.perCharge\_of}, \texttt{T2O.perCharge}.\par}

\begin{proof}
We bound the mean Blichfeldt weight on $\mathcal H$ from below in Step~1 and from above in Step~2, and compare the two bounds in Step~3.

\emph{Step 1: Lower bound from the mean occupation.} The total one-particle density of $P$ is $\rho$, so for every $\y$ the expected number of electrons in $B(\y,r_u(\y))$ is
\begin{equation}
\langle K(\y)\rangle=\int_{|\x-\y|<r_u(\y)}\rho(\x)\,\dd\nu(\x)=Q(\y,r_u(\y))=u,
\label{eq:m_meanK}
\end{equation}
and the mean Blichfeldt weight is $\langle\Sigma(\y)\rangle=\int\rho(\x)\Omega_\y(\x)\,\dd\nu(\x)$. We integrate Eq.~\eqref{eq:weight} against $\rho(\x)\,\dd\nu(\x)$, exchange the integrals by Tonelli's theorem, and use Eq.~\eqref{eq:m_meanK}. We obtain
\begin{equation}
\frac{27}{25}\,u\int_{\mathcal G}q_u^4\,\dd\nu\le\int_{\mathcal H}q_u^4\langle\Sigma\rangle\,\dd\nu.
\label{eq:m_pc_lower}
\end{equation}

\emph{Step 2: Upper bound from packing and overlap.} Since $V_{ee}[P]<\infty$, the sites are distinct $P$-almost surely, so Lemmas~\ref{lem:packing} and~\ref{lem:occ} hold for $P$-almost every configuration. By Lemma~\ref{lem:occ}, the last integral in Eq.~\eqref{eq:Mbound} is at most $6g(u)^{-2}L$. We insert this bound into Eq.~\eqref{eq:Mbound}, average over $P$, and use the definition of $C(u)$. Since $\int_{\mathcal H}q_u^4\,\dd\nu\le A_4(u)$, we obtain
\begin{equation}
\int_{\mathcal H}q_u^4\langle\Sigma\rangle\,\dd\nu\le\int_{\mathcal H}q_u^4\,\dd\nu+C(u)\langle L\rangle
\le A_4(u)+C(u)\langle L\rangle.
\label{eq:m_pc_upper}
\end{equation}

\emph{Step 3: Comparison.} The integral over $\mathcal G$ equals $A_4(u)$ minus the integral over the complement of $\mathcal G$. By Eqs.~\eqref{eq:m_pc_lower} and~\eqref{eq:m_pc_upper},
\begin{equation}
\frac{27}{25}\,u\left(A_4(u)-\int_{\y\notin\mathcal G}q_u^4\,\dd\nu\right) \le A_4(u) + C(u)\,\langle L\rangle.
\end{equation}
Since $\frac{27}{25}u > 1$ on $\mathcal I$, we divide by $\frac{27}{25}u$ and bound $C(u)/(\frac{27}{25}u)$ by $C(u)$. We obtain
\begin{equation}
\left(1-\frac{25}{27u}\right)A_4(u)\le\int_{\y\notin\mathcal G}q_u^4\,\dd\nu + C(u)\langle L\rangle.
\label{eq:m_pc_final}
\end{equation}
By Lemma~\ref{lem:variation}, the first term on the right is at most $3.125\times 10^{11}\,\|\nabla q_u\|_2^2$, and Eq.~\eqref{eq:S2_pack} follows.
\end{proof}

\subsection{Assembling the uniform gap for smooth densities}
\label{sec:S2_gap}

\emph{Idea.} If $J_E$ is not small, $\mathcal D_1$ alone is larger than the required gap. Otherwise $A_4(u)\ge0.99\,I$ in the window (Lemma~\ref{lem:A4}), and after multiplication of Eq.~\eqref{eq:S2_pack} by $W(u)$ and integration over the window we obtain $0.99\,m\,I\le4\times10^{14}(\mathcal D_2+\langle L\rangle)$. The decrement is small for two reasons: the window integral $m\simeq1.3\times10^{-8}$ is small, and the coefficient of $\mathcal D_2$ in Eq.~\eqref{eq:count}, about $3.8\times10^{14}$, is large. This coefficient contains the constant $3.125\times10^{11}$ of Lemma~\ref{lem:variation}. The coefficient of $\langle L\rangle$, which contains $g(u)^{-2}$, is at most $1.5\times10^{13}$. The common bound $4\times10^{14}$ on the two coefficients therefore exceeds the coefficient of $\mathcal D_2$ by about $6\%$ and exceeds the bound $1.5\times10^{13}$ on the coefficient of $\langle L\rangle$ by a factor of about $27$.

\begin{proposition}[Theorem~2 for smooth Schwartz densities]
\label{prop:T2_smooth}
Let $P$ be any Borel probability measure on $(\mathbb R^3)^N$ ($N\ge 1$) with $V_{ee}[P]<\infty$ and with a strictly positive total one-particle marginal $\rho\in\mathcal S(\mathbb R^3)$. In normalized coordinates,
\begin{equation}
\mathcal D_1 + \mathcal D_2 + \langle L\rangle \ge 3\times 10^{-23}I,
\qquad
D[\rho] - V_{ee} \le \left(\frac{9}{10} - 3\times 10^{-23}\right)I.
\end{equation}
In atomic units, $D[\rho_{\rm phys}] \le V_{ee}[P_{\rm phys}] + (C_0-\delta)\int\rho_{\rm phys}^{4/3}\,\dd^3 r_{\rm phys}$ with $\delta=3\times10^{-23}/c>\delta_{\rm F}=4835975862049408\times 10^{-38}$ (if $V_{ee}[P_{\rm phys}]=+\infty$, the right-hand side is $+\infty$ and the inequality holds in $[0,\infty]$).
\end{proposition}
{\raggedright\noindent\emph{Lean:} \texttt{T2O.LO.gain\_of}, \texttt{T2O.gain}, \texttt{T2.A.c\_lt\_cplus}, \texttt{T2O.smooth\_T2O\_raw\_of}, \texttt{T2O.oDelta\_lt}, \texttt{T2O.smooth\_T2O\_of}.\par}

\begin{proof}
We prove the first inequality by cases on the size of $J_E$, and then deduce the other two bounds.

\emph{Case 1: $J_E\ge 10^{-12}I$.} By Eq.~\eqref{eq:D12},
\begin{equation}
\mathcal D_1=\frac{J_E}{20000}\ge 5\times 10^{-17}I > 3\times 10^{-23}I.
\end{equation}

\emph{Case 2: $J_E < 10^{-12}I$.} We prove the bound in four steps.

\emph{Step (a): Integration over the window.} By Lemma~\ref{lem:A4}, $A_4(u)\ge 0.99\,I$ for every $u\in\mathcal I$. We define the window integral of the packing factor,
\begin{equation}
m\coloneqq\int_{\mathcal I}W(u)\left(1-\frac{25}{27u}\right)\dd u.
\label{eq:m_window}
\end{equation}
We multiply Eq.~\eqref{eq:S2_pack} by $W(u)\ge 0$, integrate over $u\in\mathcal I$, and bound $C(u)$ by its supremum over $\mathcal I$. We obtain
\begin{equation}
0.99\,m\,I \le 3.125\times 10^{11}\int_{\mathcal I}W(u)\|\nabla q_u\|_2^2\,\dd u
              + \left(\sup_{u\in\mathcal I}C(u)\right)\left(\int_{\mathcal I}W(u)\,\dd u\right)\langle L\rangle.
\label{eq:count}
\end{equation}

\emph{Step (b): The window integrals.} We substitute $z=u^{1/3}\in[z_-,z_+]=[39/40,\,993/1000]$ and integrate exactly in rational arithmetic. We obtain
\begin{equation}
m \simeq 1.2982\times 10^{-8} > 1.25\times 10^{-8},
\qquad
\int_{\mathcal I}W(u)\,\dd u \simeq 8.0965\times 10^{-7} < 10^{-6}.
\label{eq:m_window_num}
\end{equation}

\emph{Step (c): The two coefficients.} On $\mathcal I$, we have
\begin{equation}
g(u)=\frac{1}{2}(1-z)^2(2+z)\ge (1-z_+)^2=\Big(\frac{7}{1000}\Big)^2,
\qquad
\frac{(1+\beta)^7}{(1-\beta)^3}<\frac{6}{5}.
\label{eq:m_g_low}
\end{equation}
With the definition of $C(u)$ in Lemma~\ref{lem:percharge}, we obtain $\sup_{\mathcal I}C(u) < 1.39\times 10^{19} < 1.5\times 10^{19}$; the exact maximum is $\simeq 5.38\times 10^{18}$. By Eq.~\eqref{eq:D12}, and since $W\ge 0$ and $\mathcal I\subset(0,1)$,
\begin{equation}
\int_{\mathcal I}W\|\nabla q_u\|_2^2\,\dd u \le \frac{120000}{99}\,\mathcal D_2.
\label{eq:m_D2_window}
\end{equation}
By Eq.~\eqref{eq:m_D2_window}, the coefficient of $\mathcal D_2$ on the right-hand side of Eq.~\eqref{eq:count} is at most
\begin{equation}
3.125\times 10^{11}\cdot\frac{120000}{99}\simeq 3.788\times 10^{14} < 4\times 10^{14},
\end{equation}
and by the bound on $\int_{\mathcal I}W\,\dd u$ in Eq.~\eqref{eq:m_window_num}, the coefficient of $\langle L\rangle$ is at most
\begin{equation}
1.5\times 10^{19}\cdot 10^{-6}=1.5\times 10^{13} < 4\times 10^{14}.
\end{equation}

\emph{Step (d): Conclusion of Case 2.} We insert these two coefficient bounds and the lower bound on $m$ in Eq.~\eqref{eq:m_window_num} into Eq.~\eqref{eq:count}, and divide by $4\times10^{14}$. We obtain
\begin{equation}
\mathcal D_2 + \langle L\rangle \ge \frac{0.99\cdot 1.25\times 10^{-8}}{4\times 10^{14}}\,I = 3.09375\times 10^{-23}I > 3\times 10^{-23}I.
\end{equation}

\emph{The two remaining bounds.} In either case, $\mathcal D_1+\mathcal D_2+\langle L\rangle\ge 3\times 10^{-23}I$, since each of the three terms is nonnegative. By Eq.~\eqref{eq:S2_master}, $D[\rho]-V_{ee}\le (\frac{9}{10}-3\times 10^{-23})I$. We divide by $c=(3/4\pi)^{1/3}$ to convert to atomic units, and obtain the atomic-unit bound with the decrement $\delta=3\times 10^{-23}/c$.

In the formal statements we use the rational decrement $\delta_{\rm F}=4835975862049408\times 10^{-38}$. We verify $\delta_{\rm F}<\delta$ in exact rational arithmetic with the upper bound $c<0.620350490899400017$. We obtain this bound from an enclosure of $\pi$ by Machin's identity $\pi=16\arctan\frac{1}{5}-4\arctan\frac{1}{239}$.
\end{proof}
\subsection{Closure to general fixed-\texorpdfstring{$N$}{N} probability laws and quantum states}
\label{sec:S2_closure}

In this subsection we remove the smoothness and positivity hypotheses on the density. We establish Eq.~\eqref{eq:main}, and Theorem~1 (the case $\delta=0$), in additive form for every fixed-$N$ probability law and for every fixed-$N$ pure or mixed quantum state. These states may have infinite pair energy or infinite $\int\rho^{4/3}$.

We first prove two elementary bounds on the Hartree energy in Lemma~\ref{lem:hartree_cont}: the Hartree energy is finite on $L^1\cap L^{4/3}$, and it is continuous on $L^1\cap L^\infty$. We use Lemma~\ref{lem:hartree_cont} only in the proof of Theorem~\ref{thm:closure}.

\emph{Idea.} We extend the smooth-density results in two limits: we condition the state on configurations in a bounded region with bounded density ($n\to\infty$), and we displace each electron by an independent Gaussian vector ($\sigma\to0$). By Newton's shell theorem, the average pair energy after a Gaussian displacement is no larger than before, and the displaced density is a strictly positive Schwartz function. In both limits we use the bounds on $D$ of Lemma~\ref{lem:hartree_cont}.

\begin{lemma}[Elementary Hartree finiteness and capped $L^1\cap L^\infty$ continuity]
\label{lem:hartree_cont}
In normalized coordinates:
\begin{enumerate}
\item[(i)] For every nonnegative measurable $\rho\in L^1(\mathbb R^3,\dd\nu)\cap L^{4/3}(\mathbb R^3,\dd\nu)$ with $N=\int\rho\,\dd\nu$ and $I=\int\rho^{4/3}\,\dd\nu$, the Coulomb integrand $\rho(\x)\rho(\y)|\x-\y|^{-1}$ is integrable on $\mathbb R^3\times\mathbb R^3$, and
\begin{equation}
D[\rho] = \frac{1}{2}\iint \frac{\rho(\x)\rho(\y)}{|\x-\y|}\,\dd\nu(\x)\,\dd\nu(\y) \le \frac{1}{2}N^2 + \frac{1}{4}I^2 + \frac{3}{4}I < \infty.
\label{eq:hartree_fin}
\end{equation}
\item[(ii)] For any $f,g\in L^1(\mathbb R^3,\dd\nu)$ bounded almost everywhere with $|f+g|\le M_+$ almost everywhere ($M_+>0$),
\begin{equation}
\big|D[f]-D[g]\big| \le \frac{5}{4}\,M_+^{1/3}\,\|f+g\|_1^{2/3}\,\|f-g\|_1.
\label{eq:hartree_bound}
\end{equation}
\end{enumerate}
\end{lemma}
{\raggedright\noindent\emph{Lean:} \texttt{T2.A.l0b}.\par}

\begin{proof}
\emph{Part (i).} We bound the Coulomb integrand pointwise, separately for distant and for close pairs of points, and then integrate.

For $|\x-\y|>1$, the integrand satisfies $\rho(\x)\rho(\y)|\x-\y|^{-1}\le\rho(\x)\rho(\y)$.

For $0<|\x-\y|\le 1$, we define
\begin{equation*}
k_1\coloneqq\rho(\x)^{2/3}\rho(\y)^{2/3},\qquad
k_2\coloneqq\rho(\x)^{1/3}|\x-\y|^{-1/2},\qquad
k_3\coloneqq\rho(\y)^{1/3}|\x-\y|^{-1/2},
\end{equation*}
so the integrand equals $k_1k_2k_3$. We apply the inequality $xy\le\frac{1}{2}x^2+\frac{1}{2}y^2$ first with $x=k_1$ and $y=k_2k_3$, and then with $x=k_2^2$ and $y=k_3^2$. We obtain
\begin{equation}
\frac{\rho(\x)\rho(\y)}{|\x-\y|} = k_1k_2k_3 \le \frac{1}{2}k_1^2 + \frac{1}{4}k_2^4 + \frac{1}{4}k_3^4
= \frac{1}{2}\rho(\x)^{4/3}\rho(\y)^{4/3} + \frac{1}{4}\frac{\rho(\x)^{4/3}+\rho(\y)^{4/3}}{|\x-\y|^2}.
\end{equation}
The volume integral that we need for the last term is
\begin{equation*}
\int_{|\z|\le 1}\frac{\dd\nu(\z)}{|\z|^{2}} = \int_0^1 r^{-2}\, 3r^2\,\dd r = 3.
\end{equation*}
We integrate the two pointwise bounds over $\mathbb R^3\times\mathbb R^3$. The integral over the distant pairs is at most $N^2$. For the close pairs, the integral of the first term of the bound is at most $\frac{1}{2}I^2$, and, by the volume integral above, the integral of each of the two last terms is at most $\frac{3}{4}I$. Hence the integrand is integrable and
\begin{equation*}
2D[\rho] \le N^2 + \frac{1}{2}I^2 + \frac{3}{2}I.
\end{equation*}
Dividing by $2$, we obtain Eq.~\eqref{eq:hartree_fin}.

\emph{Part (ii).} If $\|f+g\|_1=0$, then $f+g=0$ almost everywhere, so $V_{f+g}=0$ and, by the identity of Eq.~\eqref{eq:m_hartree_diff} below, both sides of Eq.~\eqref{eq:hartree_bound} vanish. We therefore assume that $\|f+g\|_1>0$. We bound the potential $V_{f+g}$ uniformly and then use the identity
\begin{equation}
D[f]-D[g]=\frac{1}{2}\int(f-g)\,V_{f+g}\,\dd\nu,
\label{eq:m_hartree_diff}
\end{equation}
which holds because the Coulomb kernel is symmetric. We set $R\coloneqq(\|f+g\|_1/M_+)^{1/3}>0$ and split the integral for $V_{f+g}(\y)$ into the regions $|\z-\y|<R$ and $|\z-\y|\ge R$. In the first region we use $|f+g|\le M_+$ and the integral
\begin{equation*}
\int_{|\z-\y|<R}\frac{\dd\nu(\z)}{|\z-\y|}=\int_0^R r^{-1}\, 3r^2\,\dd r=\frac{3}{2}R^2;
\end{equation*}
in the second region we use $|\z-\y|^{-1}\le R^{-1}$. For every $\y\in\mathbb R^3$, we obtain
\begin{equation}
\big|V_{f+g}(\y)\big| \le M_+\int_{|\z-\y|<R}\frac{\dd\nu(\z)}{|\z-\y|} + \frac{1}{R}\int_{|\z-\y|\ge R}|f+g|\,\dd\nu
\le \frac{3}{2}M_+ R^2 + \frac{\|f+g\|_1}{R} = \frac{5}{2}\,M_+^{1/3}\|f+g\|_1^{2/3}.
\end{equation}
Inserting this bound into Eq.~\eqref{eq:m_hartree_diff}, we obtain Eq.~\eqref{eq:hartree_bound}.
\end{proof}

\emph{Definitions for Theorem~\ref{thm:closure}.} Below we state the definitions in atomic units. In the proof we use their normalized counterparts, with $\dd\nu$ and the rescaled distances. The integrals defining $D$ and $V_{ee}$ are then $c$ times their physical values, and $I$ is unchanged. Let $N\ge1$ and let $P$ be a Borel probability measure on $(\mathbb R^3)^N$. We use four quantities.
\begin{itemize}
\item The total one-particle marginal measure $\mu$ is defined by
\begin{equation*}
\int\phi\,\dd\mu \coloneqq \mathbb E_P\Big[\sum_{i=1}^N \phi(\x_i)\Big]\qquad\text{for every Borel }\phi\ge0.
\end{equation*}
\item The extended Hartree energy is
\begin{equation*}
D[\mu]\coloneqq\frac{1}{2}\iint\frac{\dd\mu(\x)\,\dd\mu(\y)}{|\x-\y|}\in[0,\infty],\qquad\text{with } |\mathbf 0|^{-1}\coloneqq+\infty.
\end{equation*}
\item The expected pair repulsion is
\begin{equation*}
V_{ee}[P]\coloneqq\mathbb E_P\Big[\sum_{1\le i<j\le N}\frac{1}{|\x_i-\x_j|}\Big]\in[0,\infty].
\end{equation*}
\item If $\mu=\rho\,\dd^3 r$ is absolutely continuous with respect to Lebesgue measure, we set $I[\mu]\coloneqq\int\rho(\rr)^{4/3}\,\dd^3 r$; otherwise we set $I[\mu]\coloneqq+\infty$.
\end{itemize}

\begin{theorem}[General fixed-$N$ probability laws and quantum states]
\label{thm:closure}
Let $N\ge 1$, let $P$ be a Borel probability measure on $(\mathbb R^3)^N$, and let $\mu$, $D[\mu]$, $V_{ee}[P]$ and $I[\mu]$ be as defined above. Let $a>0$, and suppose that, in normalized coordinates, $D[\mu']\le V_{ee}[P']+a\,I[\mu']$ for every law $P'$ with finite $V_{ee}[P']$ and with a marginal $\mu'$ that has a strictly positive Schwartz density. Then, in atomic units,
\begin{equation}
D[\mu] \le V_{ee}[P] + \frac{a}{c}\,I[\mu].
\label{eq:closure_main}
\end{equation}
In particular, from Proposition~\ref{prop:T1} ($a=9/10$) we obtain Theorem~1 ($C_0=9/(10c)$), and from Proposition~\ref{prop:T2_smooth} ($a=9/10-3\times 10^{-23}$, so $\delta=3\times10^{-23}/c$; in the formal statements we use $\delta_{\rm F}<\delta$) we obtain Theorem~2, Eq.~\eqref{eq:main}, for every fixed-$N$ probability law and every pure and mixed quantum state of fixed electron number $N$ and arbitrary spin, irrespective of particle statistics.
\end{theorem}
{\raggedright\noindent\emph{Lean:} \texttt{T2.A.l0a}, \texttt{T2.A.l0c}, \texttt{T2.A.l0d}, \texttt{T2.A.closure}, \texttt{LiebOxford.liebOxford\_C0}, \texttt{LiebOxford.liebOxford\_T2O}, and the exports of the two audit modules (Section~\ref{sec:S3}, difference~(d)).\par}

\begin{proof}
We work in normalized coordinates and prove
\begin{equation}
D[\mu]\le V_{ee}[P]+a\,I[\mu];
\label{eq:m_closure_norm}
\end{equation}
dividing by $c$, we then obtain Eq.~\eqref{eq:closure_main} in atomic units. The proof has three steps. In Step~1 we approximate $P$ by conditioned laws $P_n$ with marginals that are bounded and vanish outside a solid sphere. In Step~2 we displace the electrons of each $P_n$ by Gaussian vectors and apply the hypothesis of the theorem. In Step~3 we pass from quantum states to probability laws.

\emph{Reduction.} If $V_{ee}[P]=+\infty$ or $I[\mu]=+\infty$, then the right-hand side of Eq.~\eqref{eq:m_closure_norm} is $+\infty$, and the inequality holds in $[0,\infty]$. We may therefore assume that $V_{ee}[P]<\infty$ and that $\mu$ has a nonnegative Borel density $\rho\in L^1(\mathbb R^3,\dd\nu)\cap L^{4/3}(\mathbb R^3,\dd\nu)$ with $\int\rho\,\dd\nu=N$. By Lemma~\ref{lem:hartree_cont}(i), $D[\rho]<\infty$.

\emph{Step 1: Conditioning on bounded positions and bounded density ($n\to\infty$).} We choose a Borel representative of $\rho$ that is finite everywhere. For each integer $n\ge 0$, we define
\begin{equation*}
\begin{gathered}
S_n\coloneqq\{\x\in\mathbb R^3:|\x|<n+1 \text{ and } \rho(\x)\le n+1\},\\
E_n\coloneqq\{(\x_1,\dots,\x_N):\x_i\in S_n\text{ for all }i\},\qquad
p_n\coloneqq P(E_n).
\end{gathered}
\end{equation*}
Since $\rho$ is finite everywhere, $S_n$ increases to $\mathbb R^3$, so $E_n$ increases to $(\mathbb R^3)^N$ and $p_n\uparrow 1$. For every $n$ with $p_n>0$, we define the conditioned probability law
\begin{equation*}
P_n(A)\coloneqq P(A\cap E_n)/p_n .
\end{equation*}

\emph{Densities of the conditioned marginals.} Let $\tilde\mu_n$ be the total one-particle marginal of the finite measure $P(\cdot\cap E_n)$, so
\begin{equation*}
\int\phi\,\dd\tilde\mu_n=\mathbb E_P\Big[\mathbf 1_{E_n}\sum_i\phi(\x_i)\Big]\qquad\text{for every Borel }\phi\ge0.
\end{equation*}
Since $E_n\subset E_{n+1}$, we have $\tilde\mu_n\le\tilde\mu_{n+1}$. Since every site of a configuration in $E_n$ lies in $S_n$, we have $\tilde\mu_n\le\rho\mathbf 1_{S_n}\,\nu$. By the Radon--Nikodym theorem, each $\tilde\mu_n$ has a nonnegative Borel density, and for each $n$ these two inequalities hold for the densities outside a $\nu$-null set. We set the densities to $0$ on the union of these countably many null sets. We obtain Borel densities $\tilde\rho_n$ of $\tilde\mu_n$ that vanish outside the solid sphere $B(\mathbf 0,n+1)$ and satisfy, everywhere,
\begin{equation*}
\tilde\rho_n\le\tilde\rho_{n+1}\qquad\text{and}\qquad 0\le\tilde\rho_n\le\rho\mathbf 1_{S_n}\le\min(\rho,n+1).
\end{equation*}
The total charge of $\tilde\mu_n$ is $Np_n$, so
\begin{equation*}
\int(\rho-\tilde\rho_n)\,\dd\nu=N-\tilde\mu_n(\mathbb R^3)=N(1-p_n)\xrightarrow{n\to\infty}0 .
\end{equation*}
By monotone convergence, the increasing limit of $\tilde\rho_n$ therefore equals $\rho$ almost everywhere. The total one-particle marginal of $P_n$ has the density $\rho_n\coloneqq\tilde\rho_n/p_n$, which satisfies
\begin{equation*}
\operatorname{supp}(\rho_n)\subset\overline{B(\mathbf 0,n+1)}\qquad\text{and}\qquad \rho_n\le M_n\coloneqq(n+1)/p_n .
\end{equation*}

\emph{Convergence of the energies.} By Lemma~\ref{lem:hartree_cont}(i), the function $\rho(\x)\rho(\y)|\x-\y|^{-1}$ lies in $L^1(\dd\nu\otimes\dd\nu)$, and it is an upper bound on $\tilde\rho_n(\x)\tilde\rho_n(\y)|\x-\y|^{-1}$. By dominated convergence, $D[\tilde\rho_n]\to D[\rho]$, so
\begin{equation*}
D[\rho_n]=\frac{D[\tilde\rho_n]}{p_n^2}\xrightarrow{n\to\infty} D[\rho].
\end{equation*}
By monotone convergence, since $\tilde\rho_n$ and $\mathbf 1_{E_n}$ increase, we also have
\begin{equation}
I[\rho_n]=\frac{I[\tilde\rho_n]}{p_n^{4/3}}\xrightarrow{n\to\infty} I[\rho]\qquad\text{and}\qquad
V_{ee}[P_n] = \frac{1}{p_n}\mathbb E_P\!\left[\mathbf 1_{E_n}\sum_{i<j}\frac{1}{|\x_i-\x_j|}\right] \xrightarrow{n\to\infty} V_{ee}[P].
\end{equation}

\emph{Step 2: Independent Gaussian displacements ($\sigma\downarrow 0$).} We fix $n$ with $p_n>0$ and let $\sigma>0$. We define the normalized Gaussian density
\begin{equation*}
\gamma_\sigma(\rr) \coloneqq Z_\sigma^{-1}e^{-|\rr|^2/(2\sigma^2)},\qquad Z_\sigma \coloneqq \int e^{-|\rr|^2/(2\sigma^2)}\,\dd\nu(\rr).
\end{equation*}
Let $\boldsymbol{\xi}_1,\dots,\boldsymbol{\xi}_N$ be independent random vectors in $\mathbb R^3$ with density $\gamma_\sigma$, independent of $X\sim P_n$, and let $P_{n,\sigma}$ be the law of $(\x_1+\boldsymbol{\xi}_1,\dots,\x_N+\boldsymbol{\xi}_N)$. We prove three properties of $P_{n,\sigma}$.

\emph{(a) Smooth Schwartz marginal with a uniform bound.} The one-particle marginal of $P_{n,\sigma}$ is the convolution $\rho_{n,\sigma} = \rho_n * \gamma_\sigma$. The function $\rho_n$ is nonnegative, vanishes outside $\overline{B(\mathbf 0,n+1)}$, and satisfies $\int\rho_n\,\dd\nu=N\ge 1$; the function $\gamma_\sigma$ is smooth and positive with $\int\gamma_\sigma\,\dd\nu=1$. Hence $\rho_{n,\sigma}$ is $C^\infty$, strictly positive and rapidly decreasing, so $\rho_{n,\sigma}\in\mathcal S(\mathbb R^3)$. Since $\rho_n\le M_n$, also $0\le\rho_{n,\sigma}\le M_n$ everywhere.

\emph{(b) Pair-energy comparison after Gaussian displacement.} For each pair $i<j$, the relative displacement $\boldsymbol{\zeta}_{ij}\coloneqq\boldsymbol{\xi}_i-\boldsymbol{\xi}_j$ is an isotropic Gaussian vector in $\mathbb R^3$. The average of $|\x_i-\x_j+\boldsymbol{\zeta}_{ij}|^{-1}$ over $\boldsymbol{\zeta}_{ij}$ is the electrostatic potential at $\x_i-\x_j$ of a spherically symmetric unit charge distribution. We write this distribution as a superposition of uniform spherical shells about the origin. By Newton's shell theorem~\cite{Newton1687}, the potential of a unit spherical shell of radius $r$ is $\min(|\x_i-\x_j|^{-1},r^{-1})\le |\x_i-\x_j|^{-1}$ everywhere. Integrating over $r>0$, we obtain, for every $(\x_i,\x_j)$,
\begin{equation*}
\mathbb E_{\boldsymbol{\zeta}_{ij}}\big[|\x_i-\x_j+\boldsymbol{\zeta}_{ij}|^{-1}\big]\le |\x_i-\x_j|^{-1};
\end{equation*}
at $\x_i=\x_j$ the right-hand side is $+\infty$. Taking the expectation over $X\sim P_n$ and summing over the pairs, we obtain $V_{ee}[P_{n,\sigma}]\le V_{ee}[P_n]<\infty$.

\emph{(c) The limit $\sigma\downarrow 0$.} By~(a) and~(b), the law $P_{n,\sigma}$ satisfies the hypothesis of the theorem. Applying the hypothesis and then~(b), we obtain
\begin{equation}
D[\rho_{n,\sigma}] \le V_{ee}[P_n] + a\int\rho_{n,\sigma}^{4/3}\,\dd\nu.
\end{equation}
Since $(\gamma_\sigma)_{\sigma>0}$ is an approximation of the identity, $\|\rho_{n,\sigma}-\rho_n\|_1\to 0$ as $\sigma\downarrow 0$. We apply Lemma~\ref{lem:hartree_cont}(ii) with $f=\rho_{n,\sigma}$, $g=\rho_n$ and $M_+=2M_n$, which is allowed since $|\rho_{n,\sigma}+\rho_n|\le 2M_n$ and $\|\rho_{n,\sigma}+\rho_n\|_1=2N$. By the mean value theorem, since the derivative $\frac43t^{1/3}$ of $t^{4/3}$ is at most $\frac43M_n^{1/3}$ on $[0,M_n]$, we have $|t^{4/3}-s^{4/3}|\le\frac{4}{3}M_n^{1/3}|t-s|$ for all $s,t\in[0,M_n]$, and we also obtain a bound on the change of $I$. Together,
\begin{align*}
\big|D[\rho_{n,\sigma}]-D[\rho_n]\big| &\le \frac{5}{4}(2M_n)^{1/3}(2N)^{2/3}\,\|\rho_{n,\sigma}-\rho_n\|_1\xrightarrow{\sigma\downarrow0}0,\\
\big|I[\rho_{n,\sigma}]-I[\rho_n]\big| &\le \frac{4}{3}M_n^{1/3}\,\|\rho_{n,\sigma}-\rho_n\|_1\xrightarrow{\sigma\downarrow0}0.
\end{align*}
Letting $\sigma\downarrow 0$, we obtain $D[\rho_n]\le V_{ee}[P_n]+a\,I[\rho_n]$ for every $n$ with $p_n>0$. Letting $n\to\infty$ and using the three limits of Step~1, we obtain Eq.~\eqref{eq:m_closure_norm}, $D[\rho]\le V_{ee}[P]+a\,I[\rho]$.

\emph{Step 3: Fixed-$N$ quantum states.} We return to atomic units. Let $\Sigma$ be a finite spin set. We consider a normalized $N$-electron pure wave function $\Psi\in L^2((\mathbb R^3\times\Sigma)^N)$ or a fixed-$N$ mixed density operator $\Gamma=\sum_k w_k|\Psi_k\rangle\langle\Psi_k|$ with $w_k\ge 0$ and $\sum_k w_k=1$. From its spin-summed diagonal we define the position probability measure
\begin{equation}
P(\dd\x_1\cdots\dd\x_N) = \sum_{\sigma_1,\dots,\sigma_N}\sum_k w_k\,\big|\Psi_k(\x_1,\sigma_1,\dots,\x_N,\sigma_N)\big|^2\,\dd^3 x_1\cdots\dd^3 x_N .
\end{equation}
This measure is a Borel probability measure on $(\mathbb R^3)^N$. Its total one-particle marginal is the quantum electron density $\rho$, and its expected pair energy is the quantum Coulomb expectation value $V_{ee}$. Applying Eq.~\eqref{eq:closure_main} to $P$, we obtain both theorems for all pure and mixed fixed-$N$ quantum states. States with a fluctuating particle number are not included.
\end{proof}

\subsection{Overlap energy of the body-centred-cubic crystal}
\label{sec:S2_bcc}

In this subsection we use atomic units. We evaluate, per electron, the terms of the configuration identity, Eq.~\eqref{eq:config}, for the body-centred-cubic (bcc) lattice of electrons in a uniform neutralizing background of density $\rho=3/(4\pi r_s^3)$. This evaluation is not part of the proofs of Theorems~1 and~2.

We give the values per electron for the infinite periodic lattice. The indirect energy $V_{ee}-D$ per particle of the unmodified floating cube of the lattice has a strictly positive offset from the periodic value~\cite[Eq.~(13)]{Lewin2019}. In Secs.~III--IV of Ref.~\cite{Lewin2019}, Lewin, Lieb and Seiringer obtain a trial upper bound at the periodic value with a fluid layer around the floating lattice. At the end of this subsection we prove convergence of $U/N$ and $\langle L\rangle/N$ to their periodic values for our sequence of finite states.

For the periodic lattice we use the periodic counterpart of Lemma~\ref{lem:config}. In a fundamental cell we take the mean-zero periodic potential $V_\epsilon$ of the neutralized shells and the periodic maximum $p_\epsilon$, integrate by parts on the torus, where no outer surface term occurs, subtract the shell self-energies, and pass to the point-charge limit with the regular part of the periodic Green function. We obtain $E/N=E_1+(L+R)/N$, with $E/N$ the electrostatic energy per electron of the lattice in the background and with the same $\phi_i$ and $b$ as below.

\emph{Residual potential and one-electron energy.} For a uniform density, $Q(\y,t)=(t/r_s)^3$ in the bulk. Hence $r_u=u^{1/3}r_s$, $\nabla r_u=\mathbf 0$ and $S_u=\rho$, and the background is $b=\rho$. The screening potential $w_\x$ is then the potential of a unit charge spread uniformly over the sphere $B(\x,r_s)$, the ion sphere of the electron at $\x$. With $t\coloneqq|\y-\x_i|$, the residual potential of electron $i$ is
\begin{equation*}
\phi_i=\begin{cases} 1/t-3/(2r_s)+t^2/(2r_s^3), & t<r_s,\\ 0, & t\ge r_s.\end{cases}
\end{equation*}
The one-electron energy $E_1$ is the energy $-9/(10r_s)$ of an electron in its ion sphere. The electrostatic energy per electron of the bcc lattice in the background is $E/N\simeq-0.895929255682/r_s$~\cite[Sec.~3, Eq.~(3)]{Kozhberov2020}, with the ion-sphere radius $r_s$ of Ref.~\cite{Kozhberov2020}. Hence
\begin{equation*}
\frac{L+R}{N}=\frac EN+\frac{9}{10r_s}\simeq\frac{4.0707443\times10^{-3}}{r_s}.
\end{equation*}

\emph{Geometry of the cells.} Where $\phi_i>0$, the residual potential $\phi_i$ decreases with the distance from $\x_i$, so the cell $A_i$ coincides there with the Wigner--Seitz cell of $\x_i$. The cubic lattice constant is $a=(8\pi/3)^{1/3}r_s\simeq2.030983\,r_s$. The Wigner--Seitz cell is a truncated octahedron. It has eight hexagonal faces at the distance $hr_s$ from its centre, with
\begin{equation*}
h=\frac{\sqrt3\,a}{4r_s}\simeq0.8794413,
\end{equation*}
and six square faces at the distance $a/2\simeq1.015491\,r_s$, outside the ion sphere. The ion sphere therefore extends beyond the cell in eight caps, one beyond each hexagonal face. The base of each cap has the radius $(1-h^2)^{1/2}r_s\simeq0.4760074\,r_s$, which is smaller than the inradius $\sqrt6\,a/8\simeq0.6218589\,r_s$ of the hexagon, so each cap lies over its face. The caps are disjoint. The unit normals of two distinct hexagonal faces have scalar product $-1$ or $\pm1/3$. In the first case the two half-spaces beyond the faces are disjoint. In the second case every point beyond both planes has a distance of at least $h\sqrt{3/2}\,r_s\simeq1.0771\,r_s>r_s$ from the centre.

\emph{Overlap energy.} Beyond the plane of a hexagonal face, the spherical surface of radius $t\in[hr_s,r_s]$ about $\x_i$ has the area $2\pi t(t-hr_s)$. We set $x\coloneqq t/r_s$ and $\phi_i=\hat\phi(x)/r_s$, with
\begin{equation*}
\hat\phi(x)\coloneqq\frac1x-\frac32+\frac{x^2}{2}.
\end{equation*}
Summing the eight caps, we obtain the overlap energy per electron,
\begin{equation}
\begin{split}
\frac LN&=\frac{8}{r_s}\int_h^1(x-h)\,2\pi x\Big[\frac{3}{4\pi}\hat\phi(x)+\frac{\hat\phi'(x)^2}{8\pi}\Big]\dd x\\
&=\frac{8}{r_s}\int_h^1(x-h)\Big[1-\frac94x+x^3+\frac{1}{4x^3}\Big]\dd x
=\frac{(1-h)^4(5+8h+2h^2)}{5h\,r_s},
\end{split}
\label{eq:bcc_L}
\end{equation}
so $L/N\simeq6.525192\times10^{-4}/r_s$. Hence $R/N\simeq3.418225\times10^{-3}/r_s$, which is $84.0\%$ of $(L+R)/N$.

\emph{The terms of Eq.~\eqref{eq:split}.} In Eq.~\eqref{eq:split}, $D[\rho]-V_{ee}=U[\rho]-\langle L\rangle-\langle R\rangle$. For the periodic lattice, the three terms per electron that enter bounds without $\langle R\rangle$ are as follows:
\begin{itemize}
\item the trial energy per electron is $U/N=9/(10r_s)$, because $D[\rho-b]=0$;
\item the overlap energy per electron $L/N$ equals the right-hand side of Eq.~\eqref{eq:bcc_L};
\item the integral $I$ per electron is $I/N=\rho^{1/3}=c/r_s$.
\end{itemize}

\emph{Finite pieces.} The same limits hold for a sequence of finite states, which we now construct. We take the $N$ bcc sites in a large cube and translate all of them by one common shift, uniformly distributed over a Wigner--Seitz cell, of volume $1/\rho$. We then translate them by one common Gaussian shift $\boldsymbol\xi$ of standard deviation $\sigma$. All pair distances are unchanged. The marginal $\rho_\sigma$ is $\rho$ times the indicator function of the union of the cells, convolved with the Gaussian, so $\rho_\sigma$ is a strictly positive Schwartz function with integral $N$.

\emph{Cells for every density.} Fix an observation point $\y$, and let $t_i=|\y-\x_i|$. By Eq.~\eqref{eq:w_levels}, which has the same form in atomic units, $w_{\x_i}(\y)=F(Q(\y,t_i))/t_i$, so the residual potential of electron $i$ at $\y$ is
\begin{equation*}
\phi_i(\y)=\frac{1-F(Q(\y,t_i))}{t_i}.
\end{equation*}
The numerator is nonnegative and does not increase with $t_i$, so $\phi_i(\y)$ is a strictly decreasing function of $t_i$ wherever it is positive. Hence, at every point $\y$ with $p(\y)>0$, the largest residual potential is that of the site nearest to $\y$. On the set $\{p>0\}$, the cell $A_i$ therefore coincides with the Voronoi cell of $\x_i$, up to ties, for every density.

\emph{Interior sites.} We call a site interior if its position before the two shifts lies at a distance of at least $8r_s$ from the boundary of the union of the cells. The uniform shift moves a site by at most the circumradius $\sqrt5\,a/4<1.2\,r_s$ of the Wigner--Seitz cell, and the number of sites that are not interior is $O(N^{2/3})$. As $\sigma\to0$, the probability of the event $|\boldsymbol\xi|\ge r_s/2$ tends to $0$. On the set of points inside the union of the cells and at a distance of at least $2r_s$ from its boundary, $\rho_\sigma\to\rho$ uniformly together with its derivatives of each fixed order, by the decay of the Gaussian; on the analogous set outside the union the limit is zero. On the event $|\boldsymbol\xi|<r_s/2$, the solid sphere $B(\x_i,4r_s)$ about an interior site lies in the first set, for every value of the uniform shift. Let $\y$ be a point with $t=|\y-\x_i|\ge2r_s$, and let $\z$ be the point of the segment from $\x_i$ to $\y$ at the distance $2r_s$ from $\x_i$. The solid sphere $B(\z,2r_s)$ lies in both $B(\y,t)$ and $B(\x_i,4r_s)$, and the charge that it encloses converges to $\frac{4\pi}{3}(2r_s)^3\rho=8$. Hence, for small $\sigma$, $Q(\y,t)>1$, so $F(Q(\y,t))=1$ and $\phi_i(\y)=0$: the residual potential of an interior site vanishes beyond the distance $2r_s$, and there $w_{\x_i}=1/t$ exactly. For $|\y-\x_i|\le2r_s$ and $u\le1$, the sphere $B(\y,r_u(\y))$ lies in $B(\x_i,4r_s)$ for small $\sigma$. On that sphere $\rho_\sigma\to\rho$ uniformly with its derivatives, so $Q$ and $r_u$ converge to their periodic values. Since $\nabla_\y Q(\y,t)=\int_{\partial B(\y,t)}\rho_\sigma\,\mathbf n\,\dd\sigma$ and $\int_{\partial B}\mathbf n\,\dd\sigma=\mathbf 0$, also $\nabla r_u\to\mathbf 0$ and $S_u\to\rho$ uniformly, hence $b\to\rho$ on the support of $\phi_i$. We differentiate $F(Q)/t$ on the annulus $r_s/2\le t\le2r_s$ and use the smooth formula for $w_{\x_i}$ near the site from the proof of Lemma~\ref{lem:wave_identities}, and we obtain uniform convergence of $\nabla w_{\x_i}$ on $B(\x_i,2r_s)$. At every point $\y$ with $p(\y)>0$ the owner is the nearest site, and every competing site within the distance $2r_s$ of $\y$ lies within $4r_s$ of $\x_i$ and belongs to the cube. Hence, uniformly over the interior sites and over the shifts with $|\boldsymbol\xi|<r_s/2$, the integral $L_i$ defined below converges to the periodic cap integral of Eq.~\eqref{eq:bcc_L}, and $-E_1(\x_i)$ converges to $9/(10r_s)$.

\emph{Other sites and large shifts.} Write $L=\sum_iL_i$, with $L_i$ the integral in Eq.~\eqref{eq:LR_def} over the complement of $A_i$. Let $2d_0$ be the nearest-neighbour distance. At points outside $A_i$ with $\phi_i>0$, the site nearest to the point is not $\x_i$, so these points lie at a distance of at least $d_0$ from $\x_i$. On the set $\{\phi_i=0\}$, the gradient $\nabla\phi_i$ vanishes almost everywhere. On $\{\phi_i>0\}$ we have $|\nabla\phi_i|^2\le2|\x_i-\y|^{-4}+2|\nabla w_{\x_i}|^2$, and $\phi_i=|\x_i-\y|^{-1}-w_{\x_i}$. In atomic units the field energies carry the factor $1/(8\pi)$, and $2\int_{|\mathbf r|\ge d_0}|\mathbf r|^{-4}\,\dd^3r/(8\pi)=1/d_0$. With the definition of $E_1$ in Lemma~\ref{lem:config}, we obtain, for every shift,
\begin{equation*}
L_i\le2\big(-E_1(\x_i)\big)+\frac{1}{d_0}.
\end{equation*}
Moreover, $-E_1\ge0$ everywhere, and $\langle\sum_i(-E_1(\x_i))\rangle\le U[\rho_\sigma]$. In the normalized units of Section~\ref{sec:S1_trial}, $U\le\frac{9}{10}I$; in atomic units, $U_{\rm phys}\le9I/(10c)$. For a fixed cube, $I[\rho_\sigma]\to Nc/r_s$ as $\sigma\to0$ in atomic units, so the upper bound on $\langle\sum_i(-E_1(\x_i))\rangle$ converges to $9N/(10r_s)$. For each interior site, the integral of $-E_1(\x_i)$ over the event $|\boldsymbol\xi|<r_s/2$ tends to $9/(10r_s)$. Since $-E_1\ge0$, the sum of the remaining expectations, over the sites that are not interior and over the event $|\boldsymbol\xi|\ge r_s/2$, is $O(N^{2/3})$ in the limit $\sigma\to0$. By the bound on $L_i$, the same estimate holds for the corresponding overlap integrals. For each cube we choose $\sigma=\sigma_N$ so small that the interior estimates hold to within $1/N$ per site and the remaining expectations are $O(N^{2/3})$, and then we let $N\to\infty$. Since $U\ge\langle\sum_i(-E_1(\x_i))\rangle$, we obtain
\begin{equation*}
\frac UN\to\frac{9}{10r_s},\qquad \frac{\langle L\rangle}{N}\to\frac LN\ \text{of Eq.~\eqref{eq:bcc_L}},\qquad \frac IN\to\frac{c}{r_s}.
\end{equation*}

\emph{Consequence for bounds without $\langle R\rangle$.} Suppose that $U[\rho]-\langle L\rangle\le C'I$ for every fixed-$N$ position law, as in a bound obtained from Eq.~\eqref{eq:split} by dropping $\langle R\rangle$. Then, along this sequence of position laws, with $l=(1-h)^4(5+8h+2h^2)/(5h)$ the exact value of $r_sL/N$ in Eq.~\eqref{eq:bcc_L},
\begin{equation*}
C'\ge\frac{9/10-l}{c}=1.4497409\ldots>1.4497 .
\end{equation*}
For the periodic crystal itself, the neutralized indirect energy per particle divided by $I/N$ is $0.895929255682/c\simeq1.4442308$, the value of the trial states of Ref.~\cite[Secs.~III--IV]{Lewin2019}.

% ============================================================================
\section{Formal verification}
\label{sec:S3}
% ============================================================================

We verified the proofs of Theorem~1 and of Theorem~2 with the decrement $\delta_{\rm F}$ in one formal development, written in Lean~v4.36.0 (commit \texttt{611c117}) with Mathlib~v4.36.0. In this section we describe the development, the checks made on it, and the correspondence between the written and the formal proofs. The software versions and the replay instructions are in Section~\ref{sec:S4}.

\emph{Size of the development.} The verification archive contains 77 modules with 37{,}132 lines in total: two standalone statement files, 73 proof modules, and two audit wrappers. With \texttt{wc -l} we count 37{,}131 lines, because one file has no final newline.

\begin{sloppypar}\emph{Proof checkers and axioms.} We checked the formal development with four independent proof checkers: Lean's kernel~\cite{deMoura2021}, run with \texttt{leanchecker -{}-fresh}; \texttt{nanoda} 0.4.32~\cite{BaileyNanoda}; \texttt{lean4lean}~\cite{Carneiro2024}; and \texttt{con-leche} (\texttt{-{}-verified})~\cite{BreitnerConLeche}. The 14 proved exports depend only on the standard axioms \texttt{propext}, \texttt{Quot.sound}, and \texttt{Classical.choice}. With several checkers we test the implementation of type checking on one formal development; these checks are not independent mathematical derivations.\end{sloppypar}

\begin{sloppypar}\emph{Statement files.} The two standalone statement files are \texttt{Challenge\_C0.lean} and \texttt{Challenge\_T2O.lean}. These files contain the statements only, written against stock Mathlib alone, so that each statement can be read without our proof modules. Each statement is followed by \texttt{sorry}, the Lean keyword for an omitted proof, because the files are specifications. The proofs are in the 73 proof modules, none of which contains \texttt{sorry} or imports a statement file. The 14 specifications are the following.\end{sloppypar}
\begin{itemize}
\item The nine specifications in \texttt{Challenge\_C0.lean} are Theorem~1 in the four forms of Section~\ref{sec:S4}, the weaker bound with constant $4513/(5000c)$ in the same four forms, and one theorem containing both a nonvacuity witness and a converse.
\item The five specifications in \texttt{Challenge\_T2O.lean} are Theorem~2 in the four forms and the same theorem containing a nonvacuity witness and a converse.
\end{itemize}

\emph{Statement comparison.} With two independent statement comparators, \texttt{con-leche -{}-compare} and \texttt{lake comparator -{}-paranoid}, we compared the 14 proved theorem exports with the 14 specifications. With the two comparators we confirmed that each proved export has the same statement, with the same definitions, as its specification. For examples of discrepancies between printed and formal statements, see Ref.~\cite[Sec.~3]{Bastounis2026}.

\emph{Correspondence between the written and formal proofs.}
In Table~\ref{tab:lean_map} we list, for each principal step of Sections~\ref{sec:S1} and~\ref{sec:S2}, the corresponding Lean declaration or combination of declarations. We use the same principal estimates in the written and formal proofs, and in Table~\ref{tab:lean_map} we record the corresponding statements and the compositions used for combined results. There are two differences of route. In Lemma~\ref{lem:config} the written identity is exact at a fixed small shell radius, whereas in \texttt{LO\_T2\_B\_Config.lean} we cancel the shell self-energies and the trial-shell integrals and then let $\epsilon\downarrow0$ by dominated convergence for the background integrals and the regularized maximum. In the Gaussian step of Theorem~\ref{thm:closure} we use in the written proof the one-sided inequality for the expected pair energy, whereas in \texttt{LO\_T2\_A\_ClosureWire.lean} we prove and use its convergence. Up to the regularity class of the density, described below, the Lean statements agree with the written ones, with the following four differences.
\begin{enumerate}
\item[(a)] In Lemma~\ref{lem:JE}, the Lean statement \texttt{C0.Z.l16\_of} is formulated with the curvature $v$ set to zero above the charge one. At $u=2$ we use $1-t/2\ge1/2$ on $[0,1]$ to derive from this statement the bound $\int_0^1u^{1/3}v\,\dd u\le4I$ used later.
\item[(b)] The hypotheses of the Lean variance theorem \texttt{C0.l17}, which corresponds to Lemma~\ref{lem:var}, are a coordinate $T$ that is $C^1$ on the closed interval, a primitive of the field, and an integrable weighted derivative. The coordinate of Proposition~\ref{prop:T1} satisfies these hypotheses. The finite real-valued variance inequality in Lean assumes integrability of $\mathcal K\|Z'\|_2^2$, and with \texttt{C0.l12} we construct the field primitive; in the written lemma the integrals may be $+\infty$. Lemma~\ref{lem:var} also holds for coordinates such as $T(u)=\sqrt u$, which are not $C^1$ at $u=0$.
\item[(c)] The Lean versions of Propositions~\ref{prop:T1} and~\ref{prop:T2_smooth} have a smooth joint law (\texttt{SmoothLaw}) as a hypothesis, in the wrappers \texttt{LiebOxford.smooth\_C0\_raw} and \texttt{T2O.smooth\_T2O\_of}, whereas the written versions have a smooth marginal as a hypothesis. In the raw proofs underlying these wrappers the argument \texttt{SmoothLaw} is not used: in the law-level configuration and counting estimates we use the finite-energy law and its smooth marginal. At the Gaussian step of the formal closure we also prove joint smoothness.
\item[(d)] The closure exports are statements about classical laws with densities and about spinor wave functions (see below).
\end{enumerate}

\begin{sloppypar}\emph{Further remarks.} Part~(i) of Lemma~\ref{lem:wave_identities} consists of the two private lemmas \texttt{multiplier\_slab\_balance} and \texttt{wave\_slab\_flat\_identity} of \texttt{LO\_C0\_Y\_WaveSlab.lean}. In part~(iv) of Lemma~\ref{lem:wave_identities}, the self-energy integral of Eq.~\eqref{eq:self_H} for the profile $f_0$ is evaluated by direct angular cancellation in both proofs (\texttt{C0.Z.l14Bulk\_of}). In Lean we also prove statements for cutoff profiles $f_j\le f_0$. The cutoff energies form a nondecreasing sequence, and by dominated convergence we pass to the energy of the full profile. With \texttt{C0.Z.cutoff\_tail} we prove the large-distance estimate of Eq.~\eqref{eq:w_tail} for each cutoff, and in the private lemma \texttt{siteTrial\_tail\_and\_L2} of \texttt{LO\_T2\_A\_Trial.lean} we take the pointwise limit of the gradients for $f_0$. The evaluation for the bcc crystal in Section~\ref{sec:S2_bcc} is not part of the proofs of Theorems~1 and~2 and is not formalized.\end{sloppypar}

\emph{Regularity class of the density.} In the internal Lean class \texttt{PositiveDensity}, the density is of class $C^4$, and the density and its derivatives through order four decay as $(1+|\y|)^{-8}$. The Gaussian-smoothed density satisfies these conditions and the Schwartz assumptions of the written proof. In the formal finite-energy closure, the joint law at the Gaussian step is smooth. The classical exports of the closure have an absolutely continuous total marginal as a hypothesis. The treatment of singular marginals and the construction of the mixed-state position law in Theorem~\ref{thm:closure} are therefore deductions in the written proof only (Section~\ref{sec:S2_closure}).

\begin{table}[htp]
\centering
\caption{Proof steps in Sections~\ref{sec:S1} and~\ref{sec:S2} and the corresponding Lean declarations (prefix \texttt{LiebOxford.Blueprint.} omitted unless stated). The short names \texttt{C0.l7}, \texttt{C0.l9}, \texttt{C0.l10}, \texttt{C0.l11c}, \texttt{C0.l12}, \texttt{C0.l17}, \texttt{T2.A.trial} and \texttt{T2.A.reserves} are wrappers declared in \texttt{LO\_C0\_Final.lean}; the modules listed contain the proofs.}
\label{tab:lean_map}
\scriptsize
\setlength{\tabcolsep}{4pt}
\begin{tabular}{@{}p{4.8cm}p{4.3cm}p{6.7cm}@{}}
\toprule
\raggedright Result in Letter / Supplement& \raggedright Lean theorem(s)& \raggedright Primary proof / export module(s)\tabularnewline
\midrule
\raggedright Eq.~\eqref{eq:split}, Lemma~\ref{lem:config} (max-residual identity)& \raggedright \texttt{T2.B.l5Config\_of}, \texttt{T2.B.overlap\_of}& \raggedright \texttt{LO\_T2\_B\_Config.lean}, \texttt{LO\_T2\_B\_Overlap.lean}, \texttt{LO\_T2\_B\_Main.lean}\tabularnewline
\raggedright Lemma~\ref{lem:decay} (stopping radii, $|\nabla r_u|<1$, majorants)& \raggedright \texttt{C0.X.l3}, \texttt{C0.X.l4}, \texttt{C0.Y.l11a\_of}& \raggedright \texttt{LO\_C0\_X\_Ball.lean}, \texttt{LO\_C0\_X\_Stopping.lean}, \texttt{LO\_C0\_Y\_L11a.lean}\tabularnewline
\raggedright Lemma~\ref{lem:wave_identities}(i) (wave-equation slab identities)& \raggedright \texttt{multiplier\_slab\_balance}, \texttt{wave\_slab\_flat\_identity} (private)& \raggedright \texttt{LO\_C0\_Y\_WaveSlab.lean}\tabularnewline
\raggedright Lemma~\ref{lem:wave_identities}(ii)--(iii) ($\psi_u$, $B'$, and wave flux $H\le B$)& \raggedright \texttt{C0.X.l5}, \texttt{C0.X.l6}, \texttt{C0.l7}, \texttt{C0.l9}, \texttt{C0.l10}& \raggedright \texttt{LO\_C0\_X\_Green.lean}, \texttt{LO\_C0\_X\_Field.lean}, \texttt{LO\_C0\_Y\_L7.lean}, \texttt{LO\_C0\_Y\_WaveSlab.lean}\tabularnewline
\raggedright Lemma~\ref{lem:wave_identities}(iv) \& Eq.~\eqref{eq:U} (angular cancellation)& \raggedright \texttt{C0.Z.angular\_charge}, \texttt{C0.Z.l14Bulk\_of}, \texttt{T2.A.trial}, \texttt{C0.Z.cutoff\_tail}& \raggedright \texttt{LO\_C0\_Z\_AngularScalar.lean}, \texttt{LO\_C0\_Z\_Angular.lean}, \texttt{LO\_T2\_A\_Trial.lean}, \texttt{LO\_C0\_Z\_Tail.lean}\tabularnewline
\raggedright Lemma~\ref{lem:moments} (derivatives of $B$ \& moments)& \raggedright \texttt{C0.l7}, \texttt{C0.l9}, \texttt{C0.Y.l11\_of}, \texttt{C0.Y.l11a\_of}, \texttt{C0.Y.l11b\_of}, \texttt{C0.l12}& \raggedright \texttt{LO\_C0\_Y\_L7.lean}, \texttt{LO\_C0\_Y\_WaveSlab.lean}, \texttt{LO\_C0\_Y\_L11.lean}, \texttt{LO\_C0\_Y\_L11a.lean}, \texttt{LO\_C0\_Y\_L11bc.lean}, \texttt{LO\_C0\_Y\_L12.lean}\tabularnewline
\raggedright Lemma~\ref{lem:mono} (monotonicity of $v/u^{2/3}$)& \raggedright \texttt{C0.l11c}& \raggedright \texttt{LO\_C0\_Y\_L11bc.lean}\tabularnewline
\raggedright Lemma~\ref{lem:JE} (weighted lower bound on $J_E$; curvature cut off above charge one)& \raggedright \texttt{C0.Z.l16\_of}& \raggedright \texttt{LO\_C0\_Z\_Deficit.lean}\tabularnewline
\raggedright Lemma~\ref{lem:var} (single-reference variance bound; $C^1$ coordinate on the closed interval)& \raggedright \texttt{C0.l17}, \texttt{C0.l12}& \raggedright \texttt{LO\_C0\_Y\_L17.lean}, \texttt{LO\_C0\_Y\_L12.lean}\tabularnewline
\raggedright Proposition~\ref{prop:T1} ($\alpha=199/200$ concavity \& Thm.~1)& \raggedright \texttt{C0.Z.coordinateCert}, \texttt{T2.A.l2Certificate}, \texttt{T2.A.reserves}, \texttt{LiebOxford.smooth\_C0\_raw} (private)& \raggedright \texttt{LO\_C0\_Z\_Coordinate.lean}, \texttt{LO\_T2\_A\_ReservesCert.lean}, \texttt{LO\_T2\_A\_Reserves.lean}, \texttt{LO\_C0\_Final.lean}\tabularnewline
\bottomrule
\end{tabular}
\end{table}

\begin{table}[htp]
\centering
\addtocounter{table}{-1}
\caption{(Continued.)}
\scriptsize
\setlength{\tabcolsep}{4pt}
\begin{tabular}{@{}p{4.8cm}p{4.3cm}p{6.7cm}@{}}
\toprule
\raggedright Result in Letter / Supplement& \raggedright Lean theorem(s)& \raggedright Primary proof / export module(s)\tabularnewline
\midrule
\raggedright Section~\ref{sec:S2_split} (split into $\mathcal D_1$, $\mathcal D_2$; bound with $\langle L\rangle$)& \raggedright \texttt{T2O.oTwoSidedCost\_le}, \texttt{T2O.oLaw\_bound}& \raggedright \texttt{LO\_T2O\_Statement.lean}\tabularnewline
\raggedright Lemma~\ref{lem:A4} (global averaging test, $u\in\mathcal I$)& \raggedright \texttt{T2O.LO.globalTest}; the monotonicity of $\Delta/u^{2/3}$ is a step in its proof& \raggedright \texttt{LO\_T2O\_LO\_GlobalTest.lean}\tabularnewline
\raggedright Lemma~\ref{lem:occ} (occupancy bound on $L$, $u\in\mathcal I$)& \raggedright \texttt{T2O.LO.occupancy}& \raggedright \texttt{LO\_T2O\_LO\_Occupancy.lean}\tabularnewline
\raggedright Lemma~\ref{lem:packing} (Blichfeldt packing bound)& \raggedright \texttt{T2O.GEO.packing}& \raggedright \texttt{LO\_T2O\_GEO\_Packing.lean}, \texttt{LO\_T2O\_GEO\_Main.lean}\tabularnewline
\raggedright Lemma~\ref{lem:weight} (weight-ratio inequality)& \raggedright \texttt{T2O.GEO.weight}& \raggedright \texttt{LO\_T2O\_GEO\_Weight.lean}, \texttt{LO\_T2O\_GEO\_Main.lean}\tabularnewline
\raggedright Lemma~\ref{lem:variation} ($C^1$ clamp \& radial ray averages)& \raggedright \texttt{T2O.GEO.variation}& \raggedright \texttt{LO\_T2O\_GEO\_Clamp.lean}, \texttt{LO\_T2O\_GEO\_Lines.lean}, \texttt{LO\_T2O\_GEO\_Averages.lean}, \texttt{LO\_T2O\_GEO\_Variation.lean}, \texttt{LO\_T2O\_GEO\_Main.lean}\tabularnewline
\raggedright Lemma~\ref{lem:percharge} (per-charge inequality on $\mathcal I$)& \raggedright \texttt{T2O.LO.perCharge\_of}, \texttt{T2O.perCharge}& \raggedright \texttt{LO\_T2O\_LO\_PerCharge.lean}, \texttt{LO\_T2O\_Final.lean}\tabularnewline
\raggedright Proposition~\ref{prop:T2_smooth} (uniform gap \& Machin bound on $c$)& \raggedright \texttt{T2O.LO.gain\_of}, \texttt{T2O.gain}, \texttt{T2.A.c\_lt\_cplus}, \texttt{T2O.smooth\_T2O\_raw\_of}, \texttt{T2O.oDelta\_lt}, \texttt{T2O.smooth\_T2O\_of}& \raggedright \texttt{LO\_T2O\_LO\_Gain.lean}, \texttt{LO\_T2\_A\_Arith.lean}, \texttt{LO\_T2O\_Statement.lean}, \texttt{LO\_T2O\_Final.lean}\tabularnewline
\raggedright Lemma~\ref{lem:hartree_cont} \& Theorem~\ref{thm:closure} (finite-energy closure and extensions to classical laws with densities and pure spinors)& \raggedright \texttt{T2.A.l0a}--\texttt{l0d}, \texttt{T2.A.closure}, \texttt{LiebOxford.liebOxford\_C0}, \texttt{LiebOxford.liebOxford\_T2O}, and the corresponding exports& \raggedright \texttt{LO\_T2\_A\_L0a}--\texttt{L0d.lean} (including \texttt{LO\_T2\_A\_L0dGauss.lean}), \texttt{LO\_T2\_A\_Closure.lean}, \texttt{LO\_T2\_A\_ClosureWire.lean}, \texttt{LO\_C0\_Final.lean}, \texttt{LO\_T2O\_Final.lean}, \texttt{LO1486\_Quantum.lean}, \texttt{LO\_C0\_TextbookBridge.lean}, \texttt{VerificationAudit\_C0.lean}, \texttt{VerificationAudit\_T2O.lean}\tabularnewline
\bottomrule
\end{tabular}
\end{table}

% ============================================================================
\section{Versions, statements, and replay}
\label{sec:S4}
% ============================================================================

\emph{Software versions.} Lean~v4.36.0 (commit \texttt{611c117}) with Mathlib~v4.36.0; \texttt{leanchecker} as bundled with Lean; \texttt{nanoda} 0.4.32; \texttt{lean4lean} (\texttt{arena-v4.36.0}); \texttt{con-leche} (commit \texttt{cfa7cd1}) and \texttt{con-ron} in \texttt{-{}-verified} mode; \texttt{lake comparator -{}-paranoid} of Lake~5.0.0.

\emph{Certified theorems.} The three internal finite-energy bounds are
\begin{itemize}
\item \texttt{LiebOxford.liebOxford\_C0}, which is Theorem~1;
\item \texttt{LiebOxford.liebOxford\_1454984}, the weaker upper bound with constant $4513/(5000c)$, which we obtain from Theorem~1 by monotonicity;
\item \texttt{LiebOxford.liebOxford\_T2O}, which is Theorem~2 with the physical decrement $\delta_{\rm F}=4835975862049408\times10^{-38}$, that is, with the constant $9/(10c)-\delta_{\rm F}$.
\end{itemize}
In these three theorems the state has an absolutely continuous total marginal with density in $L^1\cap L^{4/3}$, integrable pair energy, and almost surely distinct positions. From them we prove the 14 exports of the two audit modules \texttt{VerificationAudit\_C0.lean} and \texttt{VerificationAudit\_T2O.lean}, which include the extended classical bound for density marginals and the pure-spinor bound. We compared these 14 exports with the stock-Mathlib specifications listed below. The standalone specifications \texttt{Challenge\_C0.lean} and \texttt{Challenge\_T2O.lean} import only stock Mathlib.

\emph{The four forms of each bound.} In the specification files, each bound is stated in four forms. In forms~(i)--(iii) the state is a normalized spinor wave function of $N$ electrons, for every fixed $N\ge1$. In form~(iv) the state is a probability law of $N$ classical positions, for every fixed $N\ge0$.
\begin{enumerate}
\item[(i)] The density lies in $L^{4/3}$, the repulsion is finite, and the energies are real numbers.
\item[(ii)] The density lies in $L^{4/3}$, and the repulsion is an integral in $[0,\infty]$. The pair kernel equals $+\infty$ at a coincident pair, so the repulsion need not be finite. The real Hartree and local terms are mapped into $[0,\infty]$ by \texttt{ENNReal.ofReal}.
\item[(iii)] There is no further hypothesis of energy integrability.
\item[(iv)] The total one-particle marginal of the law $P$ is absolutely continuous with respect to Lebesgue measure, with an integrable nonnegative density $\rho$, and the energies lie in $[0,\infty]$. In Lean we write this hypothesis as
\begin{equation*}
\sum_i P.\mathrm{map}(X\mapsto X_i)=\mathrm{volume.withDensity}(\mathrm{ofReal}\circ\rho).
\end{equation*}
\end{enumerate}

\emph{Finiteness hypotheses.} In Mathlib, the real-valued Lebesgue integral of a nonintegrable function is zero by definition. The finiteness hypotheses in forms~(i) and~(ii) are needed only for this reason. In forms~(iii) and~(iv) there is no finiteness hypothesis on $V_{ee}$ or on $\int\rho^{4/3}$.

\emph{Scope.} Every fixed-$N$ pure or mixed quantum state has an $L^1$ position density, so it falls within form~(iv). States with a fluctuating particle number are not part of the formal statements. In the paper, Theorem~\ref{thm:closure} also holds for classical probability laws with a one-particle marginal that is not absolutely continuous with respect to Lebesgue measure. For these laws we set $I[\mu]\coloneqq+\infty$, so Eq.~\eqref{eq:closure_main} holds automatically.

\emph{Nonvacuity and the converse.} In a fifth formal statement we exhibit an antisymmetric two-electron spin-$\frac{1}{2}$ state that satisfies all hypotheses and has $D[\rho]-V_{ee}\ge\frac{7}{10}$. In the same statement we prove, with a one-electron uniform sphere, that the inequality fails for the constant $967/1000$. The hypotheses of the formal statements are therefore satisfiable, and the coefficient $967/1000$ is excluded.

\emph{Replay.} In the accompanying verification archive~\cite{LeanArchive}, release v1.1, we include the following files.
\begin{sloppypar}
\begin{itemize}
\item the frozen 77-module source tree, with the standalone statement files \texttt{Challenge\_C0.lean} and \texttt{Challenge\_T2O.lean} separated from the 73 proof modules and 2 audit wrappers;
\item \texttt{SHA256SUMS} and \texttt{MODULE\_ORDER};
\item the portable clean replay script \texttt{lean/scripts/replay\_portable.sh}, with which we run \texttt{leanchecker}, and the certification script \texttt{lean/scripts/certify\_436.sh}, in which the exit code of each stage is recorded;
\item the comparator configurations in \texttt{lean/cert/comparator\_c0} and \texttt{lean/cert/comparator\_t2o}, the saved logs of the additional checkers and comparators, per-export axiom logs, stage summaries, and the hashes of the exports (the exports themselves are not included);
\item the exact-arithmetic script for the proof constants of Sections~\ref{sec:S1} and~\ref{sec:S2}.
\end{itemize}
\end{sloppypar}
The fresh serial replay on one core ran for 17m~15s in the certification of release v1.1 (29m~44s for release v1.0). In the certification runs of release v1.1, the running times per target were about 11~minutes for \texttt{leanchecker -{}-fresh}, about 13~seconds for \texttt{nanoda}, about 2.3~minutes for \texttt{lean4lean}, about 6~seconds for \texttt{con-leche -{}-verified}, about 9~seconds for \texttt{con-leche -{}-compare}, and about 9~minutes for \texttt{lake comparator -{}-paranoid}.

\end{document}